\pdfoutput=1
\documentclass{article}
\usepackage{iclr2027_conference,times}

\usepackage{amsmath,amssymb,amsthm}
\usepackage{booktabs}
\usepackage{enumitem}
\usepackage{mathtools}
\usepackage{thmtools}
\usepackage{thm-restate}
\usepackage{bm}
\usepackage{graphicx}
\usepackage{xcolor}
\usepackage{hyperref}
\usepackage{url}
\usepackage[capitalise]{cleveref}
\crefname{lemma}{Lemma}{Lemmas}
\usepackage{tikz}
\usetikzlibrary{calc,arrows.meta,positioning}

\definecolor[named]{green}{HTML}{076624}
\definecolor[named]{orange}{HTML}{FF9933}
\definecolor[named]{pink}{HTML}{D96AC3}
\definecolor[named]{dblue}{HTML}{2a2387}
\definecolor{dgporange}{HTML}{F15A22}
\definecolor{mechgreen}{HTML}{009739}

\newcommand{\iid}{\mathrel{\stackrel{\text{iid}}{\sim}}}
\newcommand{\R}{\mathbf{R}}

\DeclareMathOperator{\med}{med}
\newcommand{\norm}[1]{\left\lVert#1\right\rVert}
\newcommand{\Hc}{\mathcal{H}}
\newcommand{\Cc}{\mathcal{C}}
\newcommand{\Tc}{\mathcal{T}}

\declaretheorem[name=Corollary]{corollary}
\declaretheorem[name=Lemma]{lemma}
\declaretheorem[name=Proposition]{proposition}
\newenvironment{proofsketch}{\begin{proof}[Proof sketch]}{\end{proof}}
\theoremstyle{definition}
\newtheorem{definition}{Definition}
\newtheorem{remark}{Remark}

\title{Can Strategic Ideologues Agree on Quality? Incentives in Latent Factor Models}

\author{David Gamba, Seura Ha, Daniel M.\ Romero \& Grant Schoenebeck \\
University of Michigan \\
\texttt{\{gamba,seura,drom,schoeneb\}@umich.edu}}

\iclrfinalcopy
\begin{document}
\maketitle
\lhead{Preprint}

\begin{abstract}

Community Notes ranks fact-checking notes based on ratings from ideologically diverse raters. It fits a low-dimensional model that seeks, for each note, a quality shared by all raters, separate from each rater's ideological agreement with the note.  We analyze this and related models from a social choice perspective and show that every mechanism that fits such a model ranks the notes from the viewpoint of a single ideological position, its \emph{anchor}. We then ask which social objectives each anchor attains and which incentives it creates. Highlights of our results include: 1) the neutral viewpoint, from which the ranking is by objective quality, cannot be identified from the ratings alone, so no mechanism can recover objective quality on every instance; 2) privileging the perspective of the average rater maximizes social welfare, but is subject to simple manipulation strategies; 3) privileging the perspective of the median rater satisfies the Condorcet criterion, and is the only identifiable viewpoint strategyproof against the same manipulations, even by coalitions, and either viewpoint can be imposed on any fitted model; 4) more ideologically extreme agents have a larger incentive to participate.

\end{abstract}

\section{Introduction}
\label{sec:intro}

Machine learning and artificial intelligence are increasingly utilized to aggregate human preferences and opinions, making collective decisions in content moderation \citep{robertsScreenContentModeration2019}, hiring \citep{tambeArtificialIntelligenceHuman2019}, peer review \citep{noothigattuLossFunctionsAxioms2021}, and the training of reward models for language models \citep{siththaranjanDistributionalPreferenceLearning2024,conitzerSocialChoiceAI2024}.
Beyond traditional metrics of prediction performance, we must consider how these systems encode normative trade-offs and mediate between competing values and objectives.  

A prominent example, and the motivating object of our study, is X's Community Notes, which decides which fact-checking notes millions of people see beneath viral posts by aggregating the ratings of volunteer reviewers \citep{wojcikBirdwatchCrowdWisdom2022,allenBirdsFeatherDont2022}. The system is among the most visible instances of algorithmic governance at scale. It has been influential enough that other companies have followed suit; Meta has replaced professional fact-checkers in the US with a system built on the same algorithm \citep{metaTestingBeginsCommunity2025}. The algorithm, at its core, can be read as a voting mechanism: each rating is an implicit vote cast by an agent with its own beliefs and motivations. It follows that the algorithm is the rule that decides how those votes are counted.

The platform's stated aim is to rank notes by quality \citep{wojcikBirdwatchCrowdWisdom2022}. Yet the regularization of biased matrix factorization, the estimator at its core, privileges a position at a shrunk fraction of the mean rater ideology \citep{paper1}, so whether the ranking serves quality or the average rater is open. On the strategic side, coordinated manipulation has been documented in the wild \citep{mohammadiBirdwatchCommunityNotes2025} and demonstrated in simulation, where a small minority of coordinated raters suppresses targeted notes \citep{truongCommunityNotesVulnerable2025} and a few coordinated ratings lift low-quality notes above the display threshold \citep{selvamGamingConsensusCoordinated2026}. The algorithm has been modified to detect exactly this coordination \citep{NoteRankingAlgorithm}, motivating a more systematic study.

Several aspects differentiate the Community Notes mechanism from classical social choice: many decisions are made simultaneously, a parametric structure is imposed on the agents' preferences via latent representations, the parameters are learned from data, and each user rates only a fraction of the items (\cref{app:partial}). We provide a principled analysis of such mechanisms, bridging statistical learning and social choice. In particular, we address: 

\begin{description}
    \item[Social objectives:] Which social objective does the ranking serve, and can it serve the one the platform states, quality?
    \item[Strategic incentives:] Can agents gain influence over the outcome by misreporting their ratings, and what incentive does an agent have to rate at all?
\end{description}

Answering either requires a model of what a rating means.  While many of our results apply to more general classes of models (\cref{app:model}), here we model each rating as a utility $r_{ij}=q_j+u_i\,v_j$ derived from the note's quality $q_j$ plus the agreement between the rater's \emph{type} $u_i$ and the note's \emph{leaning} $v_j$ (each representing ideology), the form Community Notes fits to its data (up to intercepts). Our results concern this model, the core of the deployed system. The system adds further scorers and rules around it, yet on the public data $98\%$ of the notes the core rates helpful keep that status in the final output (\cref{app:cn-reanchor}). Two properties drive the results.  \emph{Strict crossing}: the agent types form a line, and any two notes of differing leaning split it at a single type, with raters on one side preferring one note and those on the other side the other. This is the structure under which median-voter and strategyproofness results hold in social choice \citep{gansMajorityVotingSinglecrossing1996,saporitiStrategyproofnessSinglecrossing2009}.   
\emph{Alignability}: the quality in the model is the evaluation of the notes from the viewpoint of a privileged type, typically called ``neutral''.

\paragraph{Contributions.} First, we set up a framework for studying Community Notes and other mechanisms whose utility model satisfies strict crossing and alignability (\cref{app:model}). Second, we show that any mechanism that performs social choice in this setting must pick an anchor, and that this choice is a choice of social objective. Third, we study the strategic properties of the anchor under misreporting and under turnout. We also extend the results from exact ratings to noisy and categorical ones (\cref{app:noise}) and measure the effect of moving the anchor on Community Notes data (\cref{app:cn-reanchor}).

\paragraph{Social objectives.}
We study a large class of mechanisms that fit the model's parameters to the ratings by minimizing error. When the ratings admit an exact fit, a \emph{zero-risk mechanism} ranks by the quality of some exactly fitting model (\cref{def:zerorisk-mech}). Because the model is not identified from the ratings, the reports, which contain only utilities, do not determine quality. The neutral position, which we call the \emph{anchor}, must be decided: every zero-risk mechanism ranks the notes from the viewpoint of some type (\cref{thm:zr-anchored}), the deployed estimator among them.  We focus on three possible anchors: the neutral ($0$) type, the mean type, and the median type.  We also look at three types of desiderata for social choice: recovering the true underlying quality, maximizing social welfare (the sum of utilities), and the Condorcet criterion, under which the ranking agrees with the pairwise majorities of the raters; each is attained from exactly one of the three anchors (\cref{prop:dictionary}). We establish that no mechanism can attain objective quality on every instance because the neutral anchor, which would achieve it, is not identifiable from the ratings (\cref{prop:recoverable}).
In contrast, the mean anchor, which maximizes social welfare, and the median anchor, which satisfies the Condorcet criterion, are both implementable: any fitted model can be re-anchored at either (\cref{thm:meta}).  

\paragraph{Misreporting by spoofing.} We model the only misreport a zero-risk fit cannot detect, \emph{ideological spoofing}, in which an agent rates as if it held an ideology other than its own (\cref{lem:spoof-only}).  Any other misreport leaves the ratings with no exact fit, so with exact ratings the platform can detect it and, if fewer than $(n-1)/2$ agents misreport, identify who did (\cref{lem:identify}). Community Notes already screens raters by their record and with reputation and diligence models \citep{NoteRankingAlgorithm}, and related screens have been proposed or deployed elsewhere: truth discovery \citep{liSurveyTruthDiscovery2016}, influence limiters \citep{resnickInfluenceLimiterProvably2007}, and consistency weighting~\citep{goyalQualitySensitiveMatrix2026,alimohammadiAuditingAuditorsDoes2026}. These methods are orthogonal and complementary to our analysis.   

Unlike those misreports, a spoofed report passes every such test, since it is the honest report of some other type.
Strategically, the mean and median anchors are opposites (\cref{sec:misreport}). A single spoofing agent can place the mean anchor anywhere. The median anchor is (uniquely) strategyproof: an agent can move the median by reporting across it, but never \emph{beneficially}. No coalition of spoofers can all profit either (\cref{thm:median-gsp}), and among identifiable anchors the median is the only anonymous, efficient, strategyproof one (\cref{thm:sp-quantile}). Moulin's characterization leaves a family of strategyproof generalized medians, which identifiability reduces to the median alone. Simulations on the deployed estimator show the contrast: constrained to the mean, it loses every objective as a coalition extremizes its reports; constrained to the median, it is unaffected (\cref{fig:extremization}).

\paragraph{Participation.}  The second strategic decision is whether to rate at all. We show agents farther from the anchor gain at least as much from rating as moderates on the same side (\cref{thm:participation-incentive}).  With a cost of rating, when the median is the anchor, agents far from the anchor always rate, so only a band of moderates can abstain (\cref{prop:turnout-median}); when the mean is the anchor, few agents rate at all (\cref{prop:turnout-mean}, \cref{app:experiments}). Community Notes data are consistent with this: on US-politics notes, the fifth of raters farthest from the median rate about $1.5$ times as much as the fifth nearest to it (\cref{app:cn}).

\paragraph{Related work.}

Our object of study, a mechanism defined by a model fit to reports from agents who care about its output, is shared with strategyproof estimation \citep{dekelIncentiveCompatibleRegression2010,chenStrategyproofLinearRegression2018}, strategic classification \citep{hardtStrategicClassification2016}, and performative prediction \citep{perdomoPerformativePrediction2020}. The strategyproofness results sit in the social choice tradition of restricted domains: the Gibbard--Satterthwaite theorem rules out non-dictatorial strategyproof rules on unrestricted preferences \citep{gibbardManipulationVotingSchemes1973}, Moulin characterized the strategyproof rules on single-peaked domains as generalized medians \citep{moulinStrategyproofnessSinglePeakedness1980}, and on single-crossing domains the median-voter and strategyproofness results we build on are due to \citet{gansMajorityVotingSinglecrossing1996} and \citet{saporitiStrategyproofnessSinglecrossing2009}. Our turnout analysis follows the costly-voting tradition of rational abstention \citep{ledyardPureTheoryLarge1984}. Community Notes' design belongs to bridging-based ranking \citep{ovadyaBridgingSystemsOpen2023}, and spoofing parallels shilling \citep{mehtaSurveyAttackResistantCollaborative2008} and data poisoning of recommender systems \citep{liDataPoisoningAttacks2016}.

\section{Utilities, Anchors and Mechanisms}
\label{sec:lfum}

Community Notes fits biased matrix factorization to its rating matrix and ranks notes by the fitted quality \citep{wojcikBirdwatchCrowdWisdom2022,paper1}. The fit decomposes each rating into the note's quality and the alignment between the rater's ideology and the note's leaning. Our starting point is to read this decomposition as a model of utility: the rater cares which note the platform displays, and a rating expresses how much the rater values the note. Spatial models of voting use the same two terms, a valence that all voters share and a position on a line \citep{stokesSpatialModelsParty1963,clintonStatisticalAnalysisRoll2004}. Consider $n$ agents and $m$ items, the notes proposed for one post. The results hold for a more general class of utility models, defined in \cref{app:model}. We work with the linear form, the simplest that satisfies the properties the proofs use.

\begin{definition}[Latent factor utility model, LFUM]
\label{def:lfum}
Each agent $i$ has a \emph{type} $u_i\in\R$, its position on the ideological line; each item $j$ has a quality $q_j\in\R$ and a leaning $v_j\in\R$ on the ideological line. The utility of agent $i$ for item $j$ is
\begin{equation}
  U(u_i,j) \;=\; q_j + u_i\,v_j .
  \label{eq:lfum}
\end{equation}
An \emph{instance} is $E=(u,q,v)$ with $u\in\R^n$ and $q,v\in\R^m$.
\end{definition}

A type profile $u$ is \emph{nondegenerate} if not all types are equal. Throughout, $u$ is nondegenerate and $v$ is nonzero, so two agents rate some item differently. Two instances with the same numbers of agents and items are \emph{utility-equivalent} if every agent has the same utility for every item in both, $U(u_i,j)=U(u'_i,j)$ for all $i$ and $j$.

Two properties of the model are immediate. Every agent shares the quality term, a common value of the item. And an agent of type $0$ values item $j$ at exactly $q_j$, so quality is the evaluation of the items from the viewpoint of one privileged type, the one declared neutral. More interesting is that this type can be changed: for any $\gamma\in\R$ the transformation
\begin{equation}
  E_\gamma \;=\; (u-\gamma,\; q+\gamma v,\; v)
  \label{eq:reparam}
\end{equation}
leaves every utility the same, since $(q_j+\gamma v_j)+(u_i-\gamma)v_j=q_j+u_iv_j$, while the neutral type is now $\gamma$: the qualities of $E_\gamma$ are the utilities of an agent at $\gamma$ in $E$. One set of utilities is therefore represented by a whole family of instances, one for each choice of neutral type, the gauge freedom of \citet{paper1}. We call the type declared neutral the \emph{anchor}.

\begin{figure}[t]
\centering
\begin{tikzpicture}[
    >=Stealth,
    every node/.style={font=\small},
    pref/.style={->, line width=0.6pt, shorten >=3pt, shorten <=2pt, opacity=0.5, dashed},
    axlabel/.style={font=\small, text=black!55},
    dot/.style={circle, fill, inner sep=0pt, minimum size=5pt}
]

\definecolor{leftblue}{RGB}{50,100,180}
\definecolor{rightred}{RGB}{190,60,50}
\definecolor{centergray}{RGB}{120,120,120}
\definecolor{noteA}{RGB}{50,100,180}
\definecolor{noteB}{RGB}{190,60,50}
\definecolor{noteC}{RGB}{140,120,50}

\draw[->, black!30, line width=0.5pt] (-4.5, 3.7) -- (4.5, 3.7);
\node[axlabel] at (-4.5, 4.05) {Left};
\node[axlabel] at (4.5, 4.05) {Right};
\node[axlabel, above=0.5cm, font=\small\itshape] at (0, 3.7) {Rater ideology};

\node[dot, fill=leftblue!70] (a1) at (-0.75, 3.7) {};
\node[above=0.05cm, font=\small\bfseries, text=leftblue!80] at (a1) {$-0.5$};

\node[dot, fill=centergray!70] (a2) at (0, 3.7) {};
\node[above=0.05cm, font=\small\bfseries, text=centergray!80] at (a2) {$0$};

\node[dot, fill=rightred!30!centergray] (a3) at (0.75, 3.7) {};
\node[above=0.05cm, font=\small\bfseries, text=rightred!40!centergray] at (a3) {$0.5$};

\node[dot, fill=rightred!60] (a4) at (2.25, 3.7) {};
\node[above=0.05cm, font=\small\bfseries, text=rightred!70] at (a4) {$1.5$};

\node[dot, fill=rightred!90] (a5) at (3.75, 3.7) {};
\node[above=0.05cm, font=\small\bfseries, text=rightred!90] at (a5) {$2.5$};

\draw[->, black!25, line width=0.5pt] (-4.5, 0.0) -- (4.5, 0.0);
\draw[->, black!25, line width=0.5pt] (-4.5, 0.0) -- (-4.5, 3.1);
\node[axlabel] at (4.5, -0.35) {Right-leaning};
\node[axlabel] at (-4.5, -0.35) {Left-leaning};
\node[axlabel, rotate=90, anchor=south] at (-4.55, 1.55) {Quality};
\node[axlabel, below=0.12cm, font=\small\itshape] at (0, 0.0) {Note framing};

\fill[noteA] (-2.8, 2.7) circle (2.8pt);
\node[font=\small\bfseries, text=noteA, anchor=south west]
    (nA) at (-2.6, 2.86) {Note A {\normalfont\footnotesize $(1.2,\,-1)$}};
\node[font=\footnotesize, text=noteA!80, anchor=north west, align=left]
    at ([yshift=1pt]nA.south west) {Well-sourced, thorough\\Left-framed};

\fill[noteC] (1.4, 1.85) circle (2.8pt);
\node[font=\small\bfseries, text=noteC, anchor=east]
    (nC) at (1.22, 1.75) {Note C {\normalfont\footnotesize $(0.9,\,0.5)$}};
\node[font=\footnotesize, text=noteC!80, anchor=north east, align=right]
    at ([yshift=1pt]nC.south east) {Solid sourcing\\Moderate framing};

\fill[noteB] (2.8, 1.0) circle (2.8pt);
\node[font=\small\bfseries, text=noteB, anchor=west]
    (nB) at (2.95, 1.02) {Note B {\normalfont\footnotesize $(0.6,\,1)$}};
\node[font=\footnotesize, text=noteB!80, anchor=north west, align=left]
    at ([yshift=1pt]nB.south west) {Less thorough\\Right-framed};

\draw[pref, leftblue]
    (a1.south) .. controls ++(-0.5,-0.35) and ++(-0.05,0.55) .. ([yshift=2pt]-2.8,2.7);
\draw[pref, leftblue]
    (a2.south) .. controls ++(-0.7,-0.4) and ++(0.15,0.6) .. ([yshift=2pt]-2.8,2.7);
\draw[pref, noteC]
    (a3.south) .. controls ++(0,-0.55) and ++(0,0.6) .. ([yshift=2pt]1.4,1.85);
\draw[pref, rightred]
    (a4.south) .. controls ++(0,-0.6) and ++(-0.3,0.7) .. ([shift={(-2pt,2pt)}]2.8,1.0);
\draw[pref, rightred]
    (a5.south) .. controls ++(0,-0.6) and ++(0.2,0.7) .. ([shift={(2pt,2pt)}]2.8,1.0);

\end{tikzpicture}
\caption{Running example: which note should the platform display? Five raters on the ideological line (top) and three candidate fact-check notes, placed by leaning $v_j$ against quality $q_j$ (bottom); parameters in \cref{tab:running}. A dashed arrow joins each rater to the note it values most.}
\label{fig:running}
\end{figure}
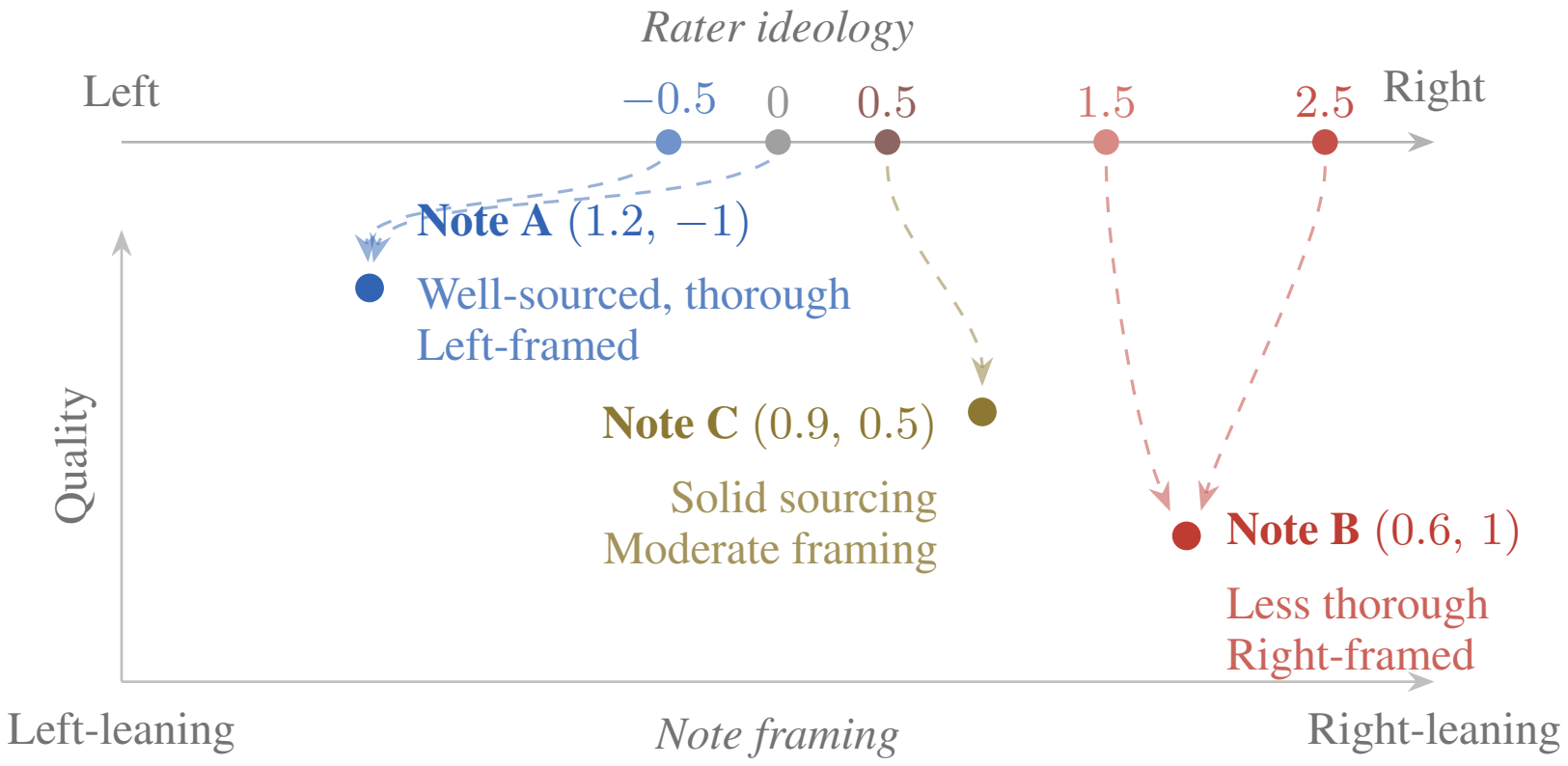

\paragraph{Running example.}
Five raters value three notes $A$, $B$, $C$; their utilities are listed in \cref{app:running}. These utilities have the form \eqref{eq:lfum} with types $u=(-0.5,\,0,\,0.5,\,1.5,\,2.5)$ and $(q_j,v_j)$ equal to $(1.2,-1)$, $(0.6,1)$ and $(0.9,0.5)$ (\cref{fig:running}). Note~A has the highest quality and leans left. Notes B and C lean right. The pool skews right, with mean $\bar u=0.8$ and median $\tilde u=0.5$.

\paragraph{Mechanisms and objectives.}
We now turn to how the ratings are aggregated into a single ranking of the items, which we call a social outcome. We view this aggregation as a mechanism. Each agent $i$ submits a \emph{report} $r_i\in\R^m$, one number per item; the \emph{report matrix} for all agents and items is thus $R=(r_{ij})$. A report is \emph{truthful} when it is the agent's \emph{utility row}, $r_{ij}=U(u_i,j)$ for every $j$. Until \cref{sec:misreport} reports are truthful and complete, every agent rating every item, so the instance determines the report matrix, written $R(E)$.

\begin{definition}[Mechanism]
\label{def:mechanism}
A \emph{mechanism} is a function $f$ from a report matrix $R\in\R^{n\times m}$ to a social outcome: a ranking of the $m$ items or, for a fixed selection size $k\ge1$, a set of $k$ of them.
\end{definition}

The mechanism has access only to the report matrix and nothing else. Ranking by quality is Community Notes' stated aim, a ground truth that exists independently of the raters, as in epistemic social choice \citep{listEpistemicDemocracyGeneralizing2001}. Nonetheless, recovering quality rankings need not be the only objective of a mechanism, and we define two others:

\begin{definition}[Social objectives]
\label{def:goals}
Fix an instance. A ranking of the items \emph{attains}:
\begin{description}[nosep]
\item[Objective Quality (OQ)] if it orders items by quality, $j$ above $j'$ whenever $q_j>q_{j'}$.
\item[Social Welfare (SW)] if it orders items by total utility, $j$ above $j'$ whenever $\sum_i U(u_i,j)>\sum_i U(u_i,j')$.
\item[Condorcet Criterion (CC)] if it orders items by majority, $j$ above $j'$ whenever $j$ beats $j'$, where $j$ beats $j'$ when $\big|\{i:U(u_i,j)\ge U(u_i,j')\}\big|>n/2$.
\end{description}
A set of $k$ items attains an objective if it is the top $k$ of a ranking that does, and a mechanism attains an objective on an instance if its output on $R(E)$ does.
\end{definition}

The three can disagree. For instance, in the running example, by quality the notes rank $A\succ C\succ B$. By total utility they rank $B\succ C\succ A$, most of $B$'s coming from the right-leaning majority. By majority they rank $C\succ B\succ A$, Note~C winning every pairwise comparison.

We study mechanisms whose output is the ranking from the perspective of one type. For a type $\gamma\in\R$, let $\pi_\gamma(E)$, the \emph{oracle ranking} from $\gamma$, be the ranking of the items by the utility $U(\gamma,j)$ of that type. Note that the ranking $\pi_\gamma$ may not be a realizable mechanism since it has access to the types and utilities of the instance, whereas a `regular' mechanism sees only reports.

\begin{definition}[Type-anchored mechanism]
\label{def:anchored-mech}
Let $\gamma\in\R$ be a type. A mechanism $f$ is \emph{anchored at $\gamma$} on an instance $E$ if its outcome on $R(E)$ agrees with $\pi_\gamma(E)$, as a ranking or as its top $k$, ties in utility broken by a fixed priority order on items. For a statistic $a:\R^n\to\R$ of the types, $f$ is \emph{$a$-anchored} if it is anchored at $a(u)$ on every instance.
\end{definition}

For instance, in the running example, a \emph{median-anchored} mechanism, $a(u)=\tilde u$, outputs $\pi_{0.5}(E): C\succ B\succ A$, the ranking of the median rater at $0.5$; a \emph{mean-anchored} one, $a(u)=\bar u$, outputs $\pi_{0.8}(E): B\succ C\succ A$, the ranking of a type no individual rater occupies; and a \emph{neutral-anchored} mechanism, the constant statistic $a\equiv0$, outputs $\pi_0(E)=A\succ C\succ B$.
We write $S(\gamma)$ for the top $k$ of $\pi_\gamma(E)$, the selection of a mechanism anchored at $\gamma$, and an agent of type $u_i$ values a selection $S$ at $\sum_{j\in S}U(u_i,j)$.

Each objective of \cref{def:goals} is attained by anchoring at a type read off the instance, the neutral type, the mean or the median. The choice of anchor is therefore a choice of objective. We say an instance has no ties if no two items have the same quality or the same total utility, and no two items each beat the other.

\begin{restatable}[Anchor--objective correspondence]{theorem}{propDictionary}
\label{prop:dictionary}
Let $E=(u,q,v)$ be an instance with no ties and let $f$ be a mechanism applied to $R(E)$. Then:
\begin{enumerate}[nosep,label=(\roman*)]
\item $f$ attains OQ on $E$ if and only if it is anchored at $0$ on $E$;
\item $f$ attains SW on $E$ if and only if it is anchored at $\bar u$ on $E$;
\item for odd $n$, $f$ attains CC on $E$ if and only if it is anchored at $\tilde u$ on $E$.
\end{enumerate}
\end{restatable}

\begin{proofsketch}
Quality is $U(0,\cdot)$ and total utility is $n\,U(\bar u,\cdot)$. For a pair $j,j'$ the difference $U(t,j)-U(t,j')$ is affine in $t$, so the agents preferring $j$ lie on one side of those preferring $j'$, and $j$ beats $j'$ exactly when the median agent prefers $j$. Without ties each attaining ranking is unique (proof in \cref{app:proofs-model}).
\end{proofsketch}

Majority comparisons order the items exactly as the median agent ranks them, without the cycles that majority voting can produce in general. The Condorcet criterion therefore carries over to a set of $k$ items, which satisfies it when each of its items beats every item outside it.

\section{Learning Anchors}
\label{sec:learning}

At its core, Community Notes reconstructs the parameters of \eqref{eq:lfum} from the rating matrix and ranks by the reconstructed quality. Every mechanism of this kind is type-anchored.

\begin{definition}[Zero-risk models as mechanisms]
\label{def:fit}
\label{def:zerorisk-mech}
Given a rating matrix $R\in\R^{n\times m}$, a \emph{model} of the family \eqref{eq:lfum} is a parameter set $\theta=(\hat u,\hat q,\hat v)\in\R^n\times\R^m\times\R^m$ with predicted ratings $\hat q_j+\hat u_i\hat v_j$, and its \emph{risk} is the squared error $\sum_{i,j}(r_{ij}-\hat q_j-\hat u_i\hat v_j)^2$. The \emph{zero-risk models} $\Theta(R)$ are those that reproduce every rating. A mechanism is \emph{zero-risk} if, for every instance $E$, its output on $R(E)$ is the ranking by $\hat q$ of some zero-risk model in $\Theta(R(E))$, or the top $k$ of that ranking, ties broken by the fixed priority order of \cref{def:anchored-mech}.
\end{definition}

Biased matrix factorization, the estimator Community Notes uses, fits a model by minimizing the risk plus an $L_2$ penalty on the parameters \citep{paper1}; the deployed version adds rater and global intercepts. It is a zero-risk mechanism (as the regularization weight tends to zero): it ranks by the reconstructed quality of a model that reproduces the ratings, and its regularization, a penalty added to the risk, selects which of the zero-risk models it is. The results of this section extend to stochastic reports, among them noisy and categorical ratings (\cref{app:noise}). Under a loss matched to the report model the population fit is a zero-risk model of the instance, whereas in sample the anchor is a type of the fitted instance. The deployed estimator applies squared loss to categorical ratings, which is not a matched fit; we examine this case in simulation (\cref{app:experiments:discrete}). Here we present the zero-risk case for simplicity and clarity. They also hold when agents rate only some of the items, provided every item has two raters of distinct type and the items overlap in pairs of such raters. Note that this is more than a connected rating graph (\cref{app:partial}).

\begin{restatable}[Zero-risk models, \citealp{paper1}]{lemma}{lemZeroRisk}
\label{prop:zerorisk}
Let $E=(u,q,v)$ be an instance. Then
\[
  \Theta(R(E)) \;=\; \big\{\,(c\,(u-\gamma),\; q+\gamma v,\; v/c) : \gamma, c\in\R,\ c\ne0\,\big\},
\]
and the reconstructed quality of the model with parameters $(\gamma,c)$ is the utility of type $\gamma$, $U(\gamma,\cdot)$. Equivalently, the zero-risk models are the instances utility-equivalent to $E$: the shifts $E_\gamma$ of \eqref{eq:reparam} combined with the scalings $(cu,\,q,\,v/c)$, which also preserve every utility.
\end{restatable}

\begin{restatable}[Zero-risk mechanisms are anchored]{theorem}{thmZRAnchored}
\label{thm:zr-anchored}
A mechanism $f$ is zero-risk if and only if for every instance $E$ there is a type $\gamma\in\R$ such that $f$ is anchored at $\gamma$ on $E$.
\end{restatable}

By \cref{prop:zerorisk} the zero-risk models of a rating matrix form one family, indexed by $\gamma$, so a zero-risk mechanism has to choose an anchor. In biased matrix factorization the regularization makes that choice, placing the anchor near the mean type of the raters \citep{paper1}. Not every mechanism is of this kind. Plurality, ranking notes by how many raters place them first, puts Note~C last in the running example, which no type does.

We focus on three anchors, the neutral type, the mean and the median, since by \cref{prop:dictionary} they attain the three objectives. The question is which of them a mechanism can be anchored at, given that it sees only the ratings. In the running example the model at $\gamma=1$ has qualities $q+v=(0.2,\,1.6,\,1.4)$, so its neutral type ranks $B\succ C\succ A$ where the truth ranks $A\succ C\succ B$, while the median rater ranks $C\succ B\succ A$ in both.

\begin{definition}[Identifiable anchor]
\label{def:recoverable}
A statistic $a$ of the types is \emph{identifiable} if the oracle ranking from it is the same on all utility-equivalent instances: $\pi_{a(u)}(E)=\pi_{a(u')}(E')$ whenever $E=(u,q,v)$ and $E'=(u',q',v')$ have the same utilities.
\end{definition}

\begin{restatable}[Identifiable anchor means implementable mechanism]{theorem}{lemImplementable}
\label{lem:implementable-body}
A statistic $a$ is identifiable if and only if some mechanism is $a$-anchored. The mechanism ranks any zero-risk model of $R(E)$ from $a$, that is, by $\hat q_j+a(\hat u)\,\hat v_j$.
\end{restatable}

By \cref{prop:zerorisk} the instances utility-equivalent to $E$ are the family $E_{\gamma,c}=(c(u-\gamma),\,q+\gamma v,\,v/c)$, so identifiability is constancy of $\pi_{a(u)}$ along that family. Identifiability is a property of the ranking from $a$: the value $a(u)$ itself changes along the family.

\begin{restatable}[Which anchors are identifiable]{proposition}{propIdentifiable}
\label{prop:recoverable}
\begin{enumerate}[nosep,label=(\alph*)]
\item The neutral anchor, the constant statistic $a\equiv0$, is not identifiable on instances in which two items differ in leaning: two utility-equivalent such instances order some pair of items strictly oppositely by quality, so no mechanism attains OQ on both.
\item A statistic $a$ of the types is identifiable if and only if $a(c\,u+b\mathbf 1)=c\,a(u)+b$ for all nondegenerate $u\in\R^n$, $b\in\R$ and $c\ne0$. The mean and, for odd $n$, the median are identifiable. Fixed types and order statistics other than the median are not.
\end{enumerate}
\end{restatable}

Intuitively, the ratings establish relative comparisons between agents, but not absolute types. An absolute type would require a point of reference, and \cref{prop:zerorisk} shows that the point of reference can be chosen arbitrarily.

\begin{corollary}[Objectives, anchors, and identifiability]
\label{cor:attainable}
Under the hypotheses of \cref{prop:dictionary}, by \cref{prop:dictionary,prop:recoverable,lem:implementable-body}:
\begin{enumerate}[nosep,label=(\roman*)]
\item OQ is attained only from the neutral anchor, which is not identifiable, so no mechanism attains OQ on every instance;
\item SW is attained only from the mean anchor, which is identifiable, so a mechanism attaining SW exists;
\item for odd $n$, CC is attained only from the median anchor, which is identifiable, so a mechanism attaining CC exists.
\end{enumerate}
\end{corollary}

Finally, we give the mechanism of \cref{lem:implementable-body} explicitly for the mean and the median.

\begin{restatable}[Re-anchoring]{theorem}{thmMeta}
\label{thm:meta}
Let $E$ be an instance, let $(\hat u,\hat q,\hat v)\in\Theta(R(E))$ be any zero-risk model, and let $a$ be the mean or, for odd $n$, the median. Then $\hat q_j+a(\hat u)\,\hat v_j=U(a(u),j)$ for every item $j$.  Thus, ranking by this \emph{re-anchored} quality attains SW, respectively CC, under the hypotheses of \cref{prop:dictionary}.
\end{restatable}

\begin{figure}[t]
\centering
\includegraphics{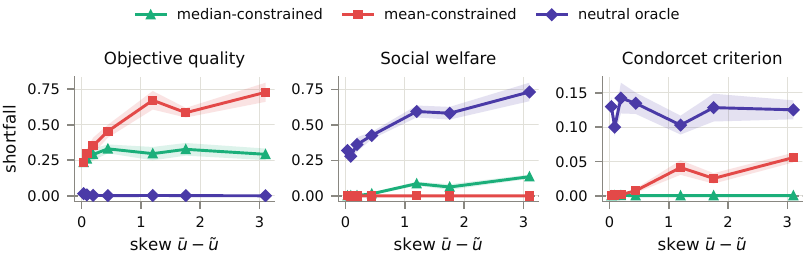}
\caption{Gap between the top-$10$ selection and the best attainable value of each objective (zero means attained; \cref{app:experiments:metrics}) as the population skews with its median fixed, for BMF on noisy ratings with its anchor constrained to the mean or the median. Each anchor attains its own objective; only the oracle attains quality, since the neutral type is not identifiable (\cref{prop:recoverable}).}
\label{fig:anchoring}
\end{figure}

For biased matrix factorization, re-anchoring amounts to a constraint on the reconstructed types: requiring their mean, or their median, to be zero places the anchor at the mean or the median of the types, since $\hat u=c(u-\gamma)$. The constraint can be imposed during the fit or after it (\cref{app:experiments}). With an $L_2$ penalty the two differ, because the value of the penalty depends on the anchor \citep{paper1}. We use a small regularization weight, under which the difference is small. \Cref{app:fitting:invariant} describes a modified penalty that removes the difference and gives the same qualitative results in our experiments. We compare the two anchors in simulation (\cref{app:experiments}). We draw $n=101$ agents and $m=100$ items from the model and add Gaussian noise to every rating. The types come from populations of increasing skew with the median held fixed, which separates the neutral type, the median and the mean. On these ratings, BMF constrained to the mean attains SW and BMF constrained to the median attains CC (\cref{fig:anchoring}).

How much would a change of anchor matter in Community Notes today? We ran the open-source core scorer on the public ratings of 23 September 2026 and moved its anchor after the fit (\cref{thm:meta}). Moving it to the median of the rater factors changes which note is shown on $17\%$ of the posts that show one, and moving it to the mean on $5\%$. The changes go in one direction. Of the notes that become helpful, $99.8\%$ are rated higher by the raters on the side toward which the anchor moved, as \cref{thm:meta} predicts. We should note, however, that these data do not come with the true quality of the notes or the true types of the raters. The comparison therefore tells us how many decisions depend on the anchor, and it cannot tell us which anchor selects better notes (\cref{app:cn-reanchor}).

\section{Strategic Incentives}
\label{sec:strategic}

We now turn to strategic incentives under anchored mechanisms. We examine two cases: an agent can change what it reports (\cref{sec:misreport}), and whether to report at all (\cref{sec:participation}).

\subsection{Misreporting by Spoofing}
\label{sec:misreport}

In spoofing, an agent reports as if it were of a different type. For instance, an agent on the left can rate as if it stood farther left, weighting its alignment with each note more heavily.

\begin{definition}[Spoofing]
\label{def:spoof}
A \emph{report profile} $w\in\R^n$ assigns each agent a reported type: agent $i$ reports the row $r_{ij}=q_j+w_i\,v_j$, truthfully when $w_i=u_i$, and \emph{spoofs} when $w_i\ne u_i$. The \emph{reported instance} is $E_w=(w,q,v)$. Report profiles are nondegenerate.
\end{definition}

Unlike an erratic or noisy misreport, which breaks the exact fit, a spoof is the truthful report of some other type, so the report matrix keeps a zero-risk model (\cref{lem:spoof-only}) and the mechanism cannot tell that anyone deviated. The mechanism sees only the report matrix, which under the profile $w$ is $R(E_w)$, the truthful matrix of the reported instance. An $a$-anchored mechanism is therefore anchored at $a(w)$ under $w$ and ranks the items by $U(a(w),\cdot)$. By \cref{cor:attainable} the mean-anchored mechanism attains social welfare and the median-anchored one the Condorcet criterion. Welfare does not survive spoofing, since one agent moves the mean anywhere.\footnote{With real-valued reports. On a bounded rating scale one account's effect is capped and a coalition's grows with its size (\cref{app:misreport}).} The Condorcet criterion does, even against coalitions.

\begin{restatable}[Mean-anchored mechanisms are manipulable]{proposition}{thmMeanManip}
\label{thm:mean-manipulable}
Let $f$ be mean-anchored and let the agents other than $i^\ast$ report truthfully. Then $i^\ast$ can move the anchor to any target $u^t\in\R$ by reporting as $w_{i^\ast}=n\,u^t-\sum_{i\ne i^\ast}u_i$. With target $u^t=u_{i^\ast}$ the selection is the top $k$ items under its own utility.
\end{restatable}

The incentive extends to biased matrix factorization. Its anchor is a fraction $s\in(0,1)$ of the mean of the reported types \citep{paper1}, so a spoof that shifts the reported mean shifts the anchor with it, and the spoofing agent benefits (\cref{lem:single-peaked}).

\begin{restatable}[Median-anchored mechanisms are group strategyproof]{theorem}{thmMedianGSP}
\label{thm:median-gsp}
\label{thm:median-sp}
Let $n$ be odd and let $f$ be median-anchored. Then:
\begin{enumerate}[nosep,label=(\alph*)]
\item truthful reporting is a weakly dominant strategy against spoofing: whatever the other agents report, no agent improves its selection by spoofing;
\item no coalition of agents can jointly spoof so that every member is strictly better off;
\item if no two items tie in utility for the truthful median type, no coalition can jointly spoof so that every member is weakly better off and at least one strictly.
\end{enumerate}
\end{restatable}

\begin{proofsketch}
A spoof moves the median only by reporting across it. Every change of selection this triggers is a swap of two items at a crossing on the far side of the deviating agent, and the item that enters is the one preferred beyond that crossing, which the deviator likes less than the item that leaves (\cref{lem:ties}). Moving the median forces some coalition member to report across it from the far side, so that member is harmed, strictly under the no-tie condition (proof in \cref{app:misreport}).
\end{proofsketch}

\begin{figure}[t]
\centering
\includegraphics{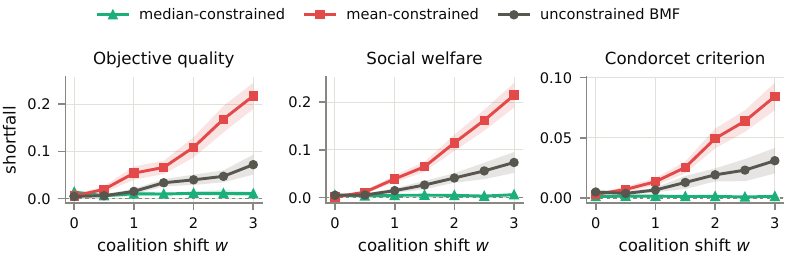}
\caption{Gap between the top-$10$ selection and the best attainable value of each objective (zero means attained; \cref{app:experiments:metrics}) as the top half of the agents with positive type report shifted outward by $w$, for biased matrix factorization constrained to the median, constrained to the mean, and unconstrained (\cref{app:experiments}). The mean-constrained fit loses all three objectives as the coalition moves its anchor. The median-constrained fit holds all three. Plain BMF lies between.}
\label{fig:extremization}
\end{figure}

An agent can move the median, by reporting across it, but every such move pushes the median away from its own type. The theorem covers biased matrix factorization re-anchored at the median (\cref{thm:meta}), whose re-anchored quality under $w$ is $U(\tilde w,\cdot)$. We test the contrast in the same simulation with a symmetric population, in which the mean and the median nearly coincide under truthful reports. A coalition of about a quarter of the agents, the top half of those with positive type, reports as if its types were shifted outward by $w$. As $w$ grows, the mean-constrained fit loses quality, welfare and the Condorcet criterion, while the median-constrained fit holds all three (\cref{fig:extremization}).

A mechanism is \emph{anonymous} if permuting the reports among the agents leaves its outcome unchanged, and \emph{efficient} if on every instance no other type's ranking is weakly better for every agent and strictly better for one, which holds when the anchor lies between the smallest and the largest type. Recall that the outcomes of a type-anchored mechanism are the rankings $\pi_\gamma$, $\gamma\in\R$. By \cref{lem:single-peaked} in \cref{app:misreport} each agent's utility over them is single-peaked in $\gamma$ with its peak at the agent's own type. On such a domain Moulin's median rules are strategyproof, and among the identifiable anchors only the median is:

\begin{restatable}[The median is the only identifiable strategyproof anchor]{theorem}{thmSPQuantile}
\label{thm:sp-quantile}
Let $n$ be odd and let $a$ be an identifiable statistic. If the $a$-anchored mechanism is strategyproof against spoofing, anonymous, and efficient, then $a$ is the median.
\end{restatable}

\begin{proofsketch}
By \cref{lem:single-peaked} the mechanism is a peaks-only voting rule on the line, so Moulin's characterization \citep{moulinStrategyproofnessSinglePeakedness1980} makes it a generalized median of the reports and $n-1$ fixed phantom positions. Identifiability requires $a(c\,w+b)=c\,a(w)+b$ (\cref{prop:recoverable}(b)), which a finite phantom fails under a shift of the reports and an order statistic other than the median fails under a reflection (proof in \cref{app:misreport}).
\end{proofsketch}

The guarantee is proved for exact ratings and extends to stochastic reports, among them the categorical ratings of the platform (\cref{app:noise}). It holds for the population fit. In sample it holds up to a small expected gain when no two items cross within the anchor's estimation error of the median (\cref{prop:spoof-kernel}), as \cref{fig:extremization} shows on noisy ratings. When the reports are binary or three-level codes of a noisy utility, a coalition still moves the mean anchor toward itself. The movement is smaller than on continuous reports, because coded reports saturate, but it grows with the size of the coalition. The median anchor, in contrast, is never pulled toward the coalition; under the deployed squared-loss fit it moves slightly away from it (\cref{app:experiments:discrete}).

\subsection{Participation}
\label{sec:participation}

Another strategic decision is whether to rate at all. We model this as a participation game, as in the calculus of costly voting \citep{ledyardPureTheoryLarge1984}: each agent decides whether to rate at a cost $c>0$, everyone, participant or not, receives the utility of the selected set, and the anchored mechanism is computed over the agents who rate, whom we denote as the rating pool. The median of a pool of even size is the midpoint of its two middle types, and a sole rater stays in the pool (\cref{app:turnout}). By participating, agent $i$ enters the pool and pulls the anchor toward $u_i$. A move of the anchor toward $u_i$ weakly improves $i$'s selection (by \cref{lem:single-peaked}), so participating never hurts. Write the benefit as

\begin{equation}
  B_i \;=\; \sum_{j\in S(\gamma')}U(u_i,j)\;-\;\sum_{j\in S(\gamma)}U(u_i,j),
  \label{eq:participation-benefit}
\end{equation}
the utility of the selection after $i$ joins, at anchor $\gamma'$, minus the utility before, at anchor $\gamma$.

\begin{restatable}[Participation gains grow with distance]{proposition}{thmParticipation}
\label{thm:participation-incentive}
Let $f$ be mean- or median-anchored, let $Q$ be a nonempty pool with anchor $\gamma=\gamma(Q)$, the mean or median of $Q$, and let $a,b\notin Q$ be agents with $u_a>u_b>\gamma$. Then $B_a\ge B_b\ge0$, where $B_i$ is \eqref{eq:participation-benefit} with $\gamma'=\gamma(Q\cup\{i\})$. The symmetric statement holds for $u_a<u_b<\gamma$.
\end{restatable}

\begin{proofsketch}
Under the median, a joining agent moves the anchor at most to a neighboring order statistic, however extreme the agent is. Each selection change induced by the move is a swap that promotes an item preferred by the joiner (\cref{lem:ties}). An agent farther from the anchor values each such swap at least as much, since utility differences are affine in the type. Under the mean, the farther agent also moves the anchor farther, which adds swaps it values (see \cref{app:participation} for proof).
\end{proofsketch}

Because the gain from rating grows with distance, a cost of rating filters out moderates: for any pool of raters, the agents outside it who would join at cost $c$ are those beyond a threshold on each side of the anchor (\cref{thm:participation-incentive}). The benefit depends on the anchor and the anchor on who participates, so turnout is a fixed point.

\begin{definition}[Turnout equilibrium]
\label{def:turnout}
Given an eligible population with types $\{u_i\}$ and a cost $c$, a set of participants $P$ is a \emph{turnout equilibrium} if every agent in $P$ has benefit at least $c$ from being counted and every agent outside $P$ has benefit below $c$ from joining, with the anchor $\gamma(P)$ the mean or median of $P$.
\end{definition}

In the examples of \cref{app:turnout} and in simulation, two kinds of turnout equilibrium recur. In the first, the raters are from the tails of the population, and the center abstains, up to a band at the boundary. In the second, a moderate agent rates, while a tail agent on the same side does not, since the moderate's rating holds the anchor across a change in selection, benefiting the tail agent. 

The anchor greatly influences how many rate: under the median, a rating moves the anchor across the empty center, regardless of the pool's size; thus, a rater's influence does not shrink as more agents rate. Agents far from the center always rate, so only a band of moderates around the anchor can abstain, and the band narrows as rating gets cheaper (\cref{prop:turnout-median}). Under the mean, a rating moves the anchor by the rater's distance divided by the number of raters; thus, a rater's influence shrinks as more agents rate. Few agents, therefore, rate in a pure equilibrium, when one exists, and lowering the cost or adding agents to the population does not enlarge the pool (\cref{app:experiments}). Which few rate depends on where the selection changes relative to the anchor (\cref{prop:turnout-mean}). Enumerating the equilibria in simulations confirms these patterns (\cref{app:turnout,app:experiments}). Among the tail equilibria that exist (\cref{fig:turnout}), the pool's median stays within $0.13$ of the population median at every cost, whereas in the skewed populations the pool's mean sits $1.2$ to $2.3$ into the heavier tail. The theory is also consistent with Community Notes data: on US-politics notes, the fifth of raters farthest from the median rate about $1.5$ times as much as the fifth nearest to it (\cref{app:cn}).

\section{Discussion, Limitations, and Conclusion}
\label{sec:discussion}

\paragraph{Implications for deployed systems.} Platforms like Community Notes and Meta's version currently choose an anchor implicitly, through $L_2$ regularization, which places it at a shrunk fraction of the mean rater ideology \citep{paper1,metaTestingBeginsCommunity2025}. We show that, as long as the ratings follow the latent factor model these platforms already fit, the anchor can be moved to the mean or to the median of the raters (\cref{thm:meta}), and that this choice trades social welfare against robustness to strategic raters. On the one hand, if raters are truthful, the mean anchor maximizes social welfare and the median yields less, by an amount that grows with the distance between the mean and the median rater (\cref{fig:trilemma}). However, raters need not be truthful. Under the mean, exaggerating one's leaning pulls the anchor toward oneself, and the raters farthest from the anchor gain most from rating (\cref{thm:mean-manipulable,prop:turnout-mean}), whereas under the median no coalition gains by misreporting and all but a band of moderates rate (\cref{thm:median-gsp,prop:turnout-median}). The welfare advantage of the mean therefore holds only for behavior that the mean gives raters reasons to abandon. For the deployed systems, whose anchor follows the mean, the consequence is that the raters with the strongest leanings have the most influence over the viewpoint from which notes are judged.

In practice, setting the anchor is more complicated than a mere median. As mentioned in the introduction, there are many proposals to adjust the weight of raters (e.g. downweighting low-quality responses).  Yet, a weighted factorization is still an anchored mechanism (\cref{rem:qsmf}); this means it still requires choosing a way to anchor. In the regime where not every agent rates every note, these weights can also provide additional incentives. A weight that grows with the number of ratings could encourage higher participation, whereas a weight fixed regardless of ratings might discourage it while making raters strategic about which notes to rate. Accuracy-based weights are similar to existing reliability weighting and to some processing steps of the deployed scorer \citep{goyalQualitySensitiveMatrix2026,NoteRankingAlgorithm}. Weighting by the variance of the leanings of the notes a rater rates could in turn be more effective for surfacing bridging notes. Ideas from bridging designs that act on the rating graph \citep{ovadyaBridgingSystemsOpen2023,wojcikBirdwatchCrowdWisdom2022} could also be incorporated.

\paragraph{Connections to other systems.}
Ideal-point estimation, widely used in political science, uses a model similar to the LFUM. The choice of scale parameter is usually treated as a technical identification; ideal points are constrained to mean zero and unit variance, or two legislators are fixed at chosen positions \citep{clintonStatisticalAnalysisRoll2004,bafumiPracticalIssuesImplementing2005}. From our framework's perspective, mean-zero normalization is the welfare anchor, and fixing two legislators anchors at their midpoint. In LLM reward models fitted to heterogeneous annotators, a similar choice arises: a single fitted reward aggregates the annotators implicitly, and best-of-$n$ selection ranks responses by it \citep{siththaranjanDistributionalPreferenceLearning2024}. When annotators differ along a latent axis, as in ideal-point reward models \citep{chenPALSampleEfficientPersonalized2025}, that reward is the utility of some annotator type. Extending the anchoring results to the pairwise comparisons such models are trained on is a promising direction.

\paragraph{Limitations.}
Turnout moves every anchor that ratings can identify, pure turnout equilibria need not exist, and moderates are the first to abstain (\cref{app:turnout}). Designing more stable conditions is an open mechanism-design problem. The results do not need the exact latent factor form, only the anchored utility models of \cref{app:model}: agents ordered on a line, quality as the evaluation of one type, and strict crossing, the valence assumption of spatial models of politics \citep{stokesSpatialModelsParty1963} together with the structure that underlies median-voter results. The requirement is substantive. When what counts as quality depends on the rater's type, no single type defines quality, so there is no anchor to choose. A second limit is dimensional: the model assumes a single shared axis, along which two communities disagree on a common scale. The incommensurable case, in which communities measure different things, lies outside it. With several shared axes, strategyproof rules act axis by axis when preferences separate across the axes and are dictatorial otherwise \citep{borderStraightforwardElectionsUnanimity1983}. The condition this places on fitted factor models is open. The analysis is also stated for exact ratings. Stochastic reports are covered at the population level, for every report model in which the expected report rises with utility (\cref{app:noise}). There the median anchor needs no knowledge of the report model, whereas the mean needs its link. A finite-sample bound on the estimation error under which the guarantee holds remains open, as does the bias of a penalized fit at a fixed regularization weight; the estimation results of \citet{paper1} cover only squared loss on continuous ratings. Under noise, moreover, a report that no type could produce can pass as noise, so strategyproofness must hold against a larger class of deviations. Among misreports we study the spoof alone, which leaves out an agent who also chooses which notes to rate or who adds a few targeted ratings to a spoof. The appendix treats partial ratings without noise, and with noise at the population level only (\cref{app:partial,app:noise}). The finite-sample combination, in which the fitted anchor depends on which ratings are observed, is an important direction for future work. Finally, the incentive results state what each anchor rewards. That raters respond to those rewards is an assumption we do not test; the participation gradient in Community Notes data is consistent with it but admits other explanations (\cref{app:cn}).

\paragraph{Conclusion.}
The anchor a system recovers, and how robust that anchor is, depend as much on who rates what as on the rule that aggregates the ratings. Weighted anchors offer a lever on that structure: a statistic of the reported types that favors raters who cover particular, many, or thinly rated items is still identifiable (\cref{prop:recoverable}). The anchor and the turnout it induces can therefore be designed together, which we leave to future work. 

\subsection*{Ethics statement}

This work analyzes a deployed rating-aggregation mechanism theoretically and in simulation, and checks one prediction on the public Community Notes data release. No human subjects were involved and no data was collected; the public release identifies raters only by pseudonymous identifiers. The normative implications of the choice of anchor, and of the incentives each choice creates, are discussed in \cref{sec:discussion}.

\subsection*{Reproducibility statement}

All theoretical claims are stated with their assumptions in the main text and proved in full in the appendix. The simulation setup behind every figure, including the data-generating process, the mechanisms compared, and the metrics, is described in \cref{app:experiments}, and the Community Notes analysis uses the public data release described in \cref{app:cn}; code to reproduce the figures will be released with the paper.

\subsection*{AI use statement}

In this work, we used generative AI tools, primarily Claude (Anthropic), for writing and editing (improving clarity, grammar, and flow; in some cases generated text was edited and incorporated), coding support (refactoring experiment code, adding evaluation metrics, and generating plotting utilities), proof assistance (checking intermediate steps and suggesting proof strategies), and ideation (brainstorming and exploratory discussion). All theoretical results were developed and verified by the authors, and all conclusions are the authors' own. We take responsibility for the final content of this work, including text, claims or artifacts produced with the aid of generative AI.

\bibliographystyle{iclr2027_conference}
\bibliography{ornithologists}

\begin{thebibliography}{58}
\providecommand{\natexlab}[1]{#1}
\providecommand{\url}[1]{\texttt{#1}}
\expandafter\ifx\csname urlstyle\endcsname\relax
  \providecommand{\doi}[1]{doi: #1}\else
  \providecommand{\doi}{doi: \begingroup \urlstyle{rm}\Url}\fi

\bibitem[Alimohammadi et~al.(2026)Alimohammadi, Huang, Borgs, and
  Chayes]{alimohammadiAuditingAuditorsDoes2026}
Yeganeh Alimohammadi, Karissa Huang, Christian Borgs, and Jennifer Chayes.
\newblock Auditing the auditors: Does community-based moderation get it right?
\newblock arXiv:2603.18053, March 2026.

\bibitem[Allen et~al.(2022)Allen, Martel, and Rand]{allenBirdsFeatherDont2022}
Jennifer Allen, Cameron Martel, and David~G Rand.
\newblock Birds of a feather don't fact-check each other: {{Partisanship}} and
  the evaluation of news in {{Twitter}}'s {{Birdwatch}} crowdsourced
  fact-checking program.
\newblock In \emph{Proceedings of the 2022 {{CHI Conference}} on {{Human
  Factors}} in {{Computing Systems}}}, {{CHI}} '22, pp.\  1--19, New York, NY,
  USA, April 2022. Association for Computing Machinery.
\newblock ISBN 978-1-4503-9157-3.
\newblock \doi{10.1145/3491102.3502040}.

\bibitem[Bafumi et~al.(2005)Bafumi, Gelman, Park, and
  Kaplan]{bafumiPracticalIssuesImplementing2005}
Joseph Bafumi, Andrew Gelman, David~K. Park, and Noah Kaplan.
\newblock Practical issues in implementing and understanding {B}ayesian ideal
  point estimation.
\newblock \emph{Political Analysis}, 13\penalty0 (2):\penalty0 171--187, 2005.
\newblock \doi{10.1093/pan/mpi010}.

\bibitem[Border \& Jordan(1983)Border and
  Jordan]{borderStraightforwardElectionsUnanimity1983}
Kim~C. Border and J.~S. Jordan.
\newblock Straightforward {{Elections}}, {{Unanimity}} and {{Phantom Voters}}.
\newblock \emph{The Review of Economic Studies}, 50\penalty0 (1):\penalty0
  153--170, 1983.

\bibitem[Boutilier et~al.(2015)Boutilier, Caragiannis, Haber, Lu, Procaccia,
  and Sheffet]{boutilierOptimalSocialChoice2015}
Craig Boutilier, Ioannis Caragiannis, Simi Haber, Tyler Lu, Ariel~D. Procaccia,
  and Or~Sheffet.
\newblock Optimal social choice functions: {{A}} utilitarian view.
\newblock \emph{Artificial Intelligence}, 227:\penalty0 190--213, October 2015.
\newblock ISSN 0004-3702.
\newblock \doi{10.1016/j.artint.2015.06.003}.

\bibitem[Brandt et~al.(2016)Brandt, Conitzer, Endriss, Lang, and
  Procaccia]{brandtIntroductionComputationalSocial2016}
Felix Brandt, Vincent Conitzer, Ulle Endriss, J{\'e}r{\^o}me Lang, and Ariel~D.
  Procaccia.
\newblock Introduction to {{Computational Social Choice}}.
\newblock In Felix Brandt, Vincent Conitzer, Ulle Endriss, J{\'e}r{\^o}me Lang,
  and Ariel~D. Procaccia (eds.), \emph{Handbook of {{Computational Social
  Choice}}}, pp.\  1--29. Cambridge University Press, 2016.
\newblock \doi{10.1017/CBO9781107446984}.

\bibitem[Brown et~al.(2014)Brown, Ha, and
  Hodge]{brownSinglepeakedPreferencesMultidimensional2014}
Lindsey Brown, Hoang Ha, and Jonathan~K. Hodge.
\newblock Single-peaked preferences over multidimensional binary alternatives.
\newblock \emph{Discrete Applied Mathematics}, 166:\penalty0 14--25, March
  2014.
\newblock ISSN 0166-218X.
\newblock \doi{10.1016/j.dam.2013.11.006}.

\bibitem[Cantone et~al.(2024)Cantone, Tomaselli, and
  Mazzeo]{cantoneReviewBombingIdeologydriven2024}
Giulio~Giacomo Cantone, Venera Tomaselli, and Valeria Mazzeo.
\newblock Review bombing: Ideology-driven polarisation in online ratings.
  {{The}} case study of {{The Last}} of {{Us}} (part {{II}}).
\newblock \emph{Quality \& Quantity}, September 2024.
\newblock ISSN 1573-7845.
\newblock \doi{10.1007/s11135-024-01981-z}.

\bibitem[Chen et~al.(2025)Chen, Chen, Rege, Wang, and
  Vinayak]{chenPALSampleEfficientPersonalized2025}
Daiwei Chen, Yi~Chen, Aniket Rege, Zhi Wang, and Ramya~Korlakai Vinayak.
\newblock {PAL}: Sample-efficient personalized reward modeling for pluralistic
  alignment.
\newblock In \emph{International Conference on Learning Representations
  (ICLR)}, 2025.

\bibitem[Chen et~al.(2018)Chen, Podimata, Procaccia, and
  Shah]{chenStrategyproofLinearRegression2018}
Yiling Chen, Chara Podimata, Ariel~D. Procaccia, and Nisarg Shah.
\newblock Strategyproof {{Linear Regression}} in {{High Dimensions}}.
\newblock In \emph{Proceedings of the 2018 {{ACM Conference}} on {{Economics}}
  and {{Computation}}}, {{EC}} '18, pp.\  9--26, New York, NY, USA, June 2018.
  Association for Computing Machinery.
\newblock ISBN 978-1-4503-5829-3.
\newblock \doi{10.1145/3219166.3219175}.

\bibitem[Chirita et~al.(2005)Chirita, Nejdl, and
  Zamfir]{chiritaPreventingShillingAttacks2005}
Paul-Alexandru Chirita, Wolfgang Nejdl, and Cristian Zamfir.
\newblock Preventing shilling attacks in online recommender systems.
\newblock In \emph{Proceedings of the 7th Annual {{ACM}} International Workshop
  on {{Web}} Information and Data Management}, {{WIDM}} '05, pp.\  67--74, New
  York, NY, USA, November 2005. Association for Computing Machinery.
\newblock ISBN 978-1-59593-194-8.
\newblock \doi{10.1145/1097047.1097061}.

\bibitem[Clinton et~al.(2004)Clinton, Jackman, and
  Rivers]{clintonStatisticalAnalysisRoll2004}
Joshua Clinton, Simon Jackman, and Douglas Rivers.
\newblock The {{Statistical Analysis}} of {{Roll Call Data}}.
\newblock \emph{American Political Science Review}, 98\penalty0 (2):\penalty0
  355--370, May 2004.
\newblock ISSN 0003-0554, 1537-5943.
\newblock \doi{10.1017/S0003055404001194}.

\bibitem[{Community Notes}(2026)]{NoteRankingAlgorithm}
{Community Notes}.
\newblock Note ranking algorithm.
\newblock https://communitynotes.x.com/guide/en/under-the-hood/ranking-notes,
  2026.

\bibitem[Conitzer et~al.(2024)Conitzer, Freedman, Heitzig, Holliday, Jacobs,
  Lambert, Moss{\'e}, Pacuit, Russell, Schoelkopf, Tewolde, and
  Zwicker]{conitzerSocialChoiceAI2024}
Vincent Conitzer, Rachel Freedman, Jobst Heitzig, Wesley~H. Holliday, Bob~M.
  Jacobs, Nathan Lambert, Milan Moss{\'e}, Eric Pacuit, Stuart Russell, Hailey
  Schoelkopf, Emanuel Tewolde, and William~S. Zwicker.
\newblock Position: Social choice should guide {{AI}} alignment in dealing with
  diverse human feedback.
\newblock In \emph{Proceedings of the 41st International Conference on Machine
  Learning}, volume 235 of \emph{Proceedings of Machine Learning Research},
  pp.\  9346--9360. PMLR, 2024.

\bibitem[Dekel et~al.(2010)Dekel, Fischer, and
  Procaccia]{dekelIncentiveCompatibleRegression2010}
Ofer Dekel, Felix Fischer, and Ariel~D. Procaccia.
\newblock Incentive compatible regression learning.
\newblock \emph{Journal of Computer and System Sciences}, 76\penalty0
  (8):\penalty0 759--777, 2010.

\bibitem[Deldjoo et~al.(2022)Deldjoo, Noia, and
  Merra]{deldjooSurveyAdversarialRecommender2022}
Yashar Deldjoo, Tommaso~Di Noia, and Felice~Antonio Merra.
\newblock A {{Survey}} on {{Adversarial Recommender Systems}}: {{From
  Attack}}/{{Defense Strategies}} to {{Generative Adversarial Networks}}.
\newblock \emph{ACM Computing Surveys}, 54\penalty0 (2):\penalty0 1--38, March
  2022.
\newblock ISSN 0360-0300, 1557-7341.
\newblock \doi{10.1145/3439729}.

\bibitem[Drolsbach \& Pr{\"o}llochs(2023)Drolsbach and
  Pr{\"o}llochs]{drolsbachDiffusionCommunityFactChecked2023}
Chiara~Patricia Drolsbach and Nicolas Pr{\"o}llochs.
\newblock Diffusion of {{Community Fact-Checked Misinformation}} on
  {{Twitter}}.
\newblock \emph{Proc. ACM Hum.-Comput. Interact.}, 7\penalty0 (CSCW2):\penalty0
  267:1--267:22, October 2023.
\newblock \doi{10.1145/3610058}.

\bibitem[Fish et~al.(2024)Fish, G{\"o}lz, Parkes, Procaccia, Rusak, Shapira,
  and W{\"u}thrich]{fishGenerativeSocialChoice2023}
Sara Fish, Paul G{\"o}lz, David~C. Parkes, Ariel~D. Procaccia, Gili Rusak, Itai
  Shapira, and Manuel W{\"u}thrich.
\newblock Generative social choice.
\newblock In \emph{Proceedings of the 25th {{ACM}} Conference on Economics and
  Computation ({{EC}} '24)}, pp.\  985. Association for Computing Machinery,
  2024.
\newblock \doi{10.1145/3670865.3673547}.

\bibitem[Gamba et~al.(2026)Gamba, Ha, Romero, and Schoenebeck]{paper1}
David Gamba, Seura Ha, Daniel~M. Romero, and Grant Schoenebeck.
\newblock Can ideologues agree on quality? {F}rom non-identifiable latent
  factors to collective outcomes.
\newblock In \emph{Advances in Neural Information Processing Systems
  (NeurIPS)}, 2026.
\newblock arXiv:2611.28615.

\bibitem[Gans \& Smart(1996)Gans and
  Smart]{gansMajorityVotingSinglecrossing1996}
Joshua~S. Gans and Michael Smart.
\newblock Majority voting with single-crossing preferences.
\newblock \emph{Journal of Public Economics}, 59\penalty0 (2):\penalty0
  219--237, 1996.
\newblock \doi{10.1016/0047-2727(95)01503-5}.

\bibitem[Gibbard(1973)]{gibbardManipulationVotingSchemes1973}
Allan Gibbard.
\newblock Manipulation of {{Voting Schemes}}: {{A General Result}}.
\newblock \emph{Econometrica}, 41\penalty0 (4):\penalty0 587--601, 1973.
\newblock ISSN 0012-9682.
\newblock \doi{10.2307/1914083}.

\bibitem[Godel et~al.(2021)Godel, Sanderson, Aslett, Nagler, Bonneau, Persily,
  and Tucker]{godelModeratingMobEvaluating2021}
William Godel, Zeve Sanderson, Kevin Aslett, Jonathan Nagler, Richard Bonneau,
  Nathaniel Persily, and Joshua~A. Tucker.
\newblock Moderating with the {{Mob}}: {{Evaluating}} the {{Efficacy}} of
  {{Real-Time Crowdsourced Fact-Checking}}.
\newblock \emph{Journal of Online Trust and Safety}, 1\penalty0 (1), October
  2021.
\newblock ISSN 2770-3142.
\newblock \doi{10.54501/jots.v1i1.15}.

\bibitem[Goyal et~al.(2026)Goyal, Arora, and
  Goel]{goyalQualitySensitiveMatrix2026}
Mohak Goyal, Nishka Arora, and Ashish Goel.
\newblock Quality-{{Sensitive Matrix Factorization}} for {{Community Notes}}:
  {{Towards Sample Efficiency}} and {{Manipulation Resistance}}.
\newblock arXiv:2604.11224, April 2026.

\bibitem[Gravin \& Jia(2025)Gravin and
  Jia]{gravinApproximationGuaranteesMedian2025}
Nick Gravin and Jianhao Jia.
\newblock Approximation guarantees of median mechanism in $\mathbb{R}^d$.
\newblock In \emph{Proceedings of the 57th Annual {{ACM}} Symposium on Theory
  of Computing ({{STOC}})}, pp.\  495--506. Association for Computing
  Machinery, 2025.
\newblock \doi{10.1145/3717823.3718156}.

\bibitem[Hardt et~al.(2016)Hardt, Megiddo, Papadimitriou, and
  Wootters]{hardtStrategicClassification2016}
Moritz Hardt, Nimrod Megiddo, Christos Papadimitriou, and Mary Wootters.
\newblock Strategic classification.
\newblock In \emph{Proceedings of the 2016 ACM Conference on Innovations in
  Theoretical Computer Science (ITCS)}, pp.\  111--122, 2016.
\newblock \doi{10.1145/2840728.2840730}.

\bibitem[Jia et~al.(2023)Jia, Liu, Hu, and Gong]{jiaPOREProvablyRobust2023}
Jinyuan Jia, Yupei Liu, Yuepeng Hu, and Neil~Zhenqiang Gong.
\newblock {{PORE}}: Provably robust recommender systems against data poisoning
  attacks.
\newblock In \emph{32nd {{USENIX}} Security Symposium ({{USENIX}} Security
  23)}, pp.\  1703--1720, Anaheim, CA, 2023. USENIX Association.

\bibitem[Keller et~al.(2020)Keller, Schoch, Stier, and
  Yang]{kellerPoliticalAstroturfingTwitter2020}
Franziska~B. Keller, David Schoch, Sebastian Stier, and JungHwan Yang.
\newblock Political {{Astroturfing}} on {{Twitter}}: {{How}} to {{Coordinate}}
  a {{Disinformation Campaign}}.
\newblock \emph{Political Communication}, 37\penalty0 (2):\penalty0 256--280,
  March 2020.
\newblock ISSN 1058-4609.
\newblock \doi{10.1080/10584609.2019.1661888}.

\bibitem[Kingma \& Ba(2015)Kingma and Ba]{kingmaAdamMethodStochastic2017}
Diederik~P. Kingma and Jimmy Ba.
\newblock Adam: A method for stochastic optimization.
\newblock In \emph{International Conference on Learning Representations
  (ICLR)}, 2015.

\bibitem[Ledyard(1984)]{ledyardPureTheoryLarge1984}
John~O. Ledyard.
\newblock The pure theory of large two-candidate elections.
\newblock \emph{Public Choice}, 44\penalty0 (1):\penalty0 7--41, January 1984.
\newblock ISSN 1573-7101.
\newblock \doi{10.1007/BF00124816}.

\bibitem[Li et~al.(2016{\natexlab{a}})Li, Wang, Singh, and
  Vorobeychik]{liDataPoisoningAttacks2016}
Bo~Li, Yining Wang, Aarti Singh, and Yevgeniy Vorobeychik.
\newblock Data poisoning attacks on factorization-based collaborative
  filtering.
\newblock In \emph{Advances in Neural Information Processing Systems},
  volume~29, pp.\  1885--1893, 2016{\natexlab{a}}.

\bibitem[Li et~al.(2016{\natexlab{b}})Li, Gao, Meng, Li, Su, Zhao, Fan, and
  Han]{liSurveyTruthDiscovery2016}
Yaliang Li, Jing Gao, Chuishi Meng, Qi~Li, Lu~Su, Bo~Zhao, Wei Fan, and Jiawei
  Han.
\newblock A {{Survey}} on {{Truth Discovery}}.
\newblock \emph{SIGKDD Explor. Newsl.}, 17\penalty0 (2):\penalty0 1--16,
  February 2016{\natexlab{b}}.
\newblock ISSN 1931-0145.
\newblock \doi{10.1145/2897350.2897352}.

\bibitem[List \& Goodin(2001)List and
  Goodin]{listEpistemicDemocracyGeneralizing2001}
Christian List and Robert~E. Goodin.
\newblock Epistemic democracy: Generalizing the {{Condorcet}} jury theorem.
\newblock \emph{Journal of Political Philosophy}, 9\penalty0 (3):\penalty0
  277--306, 2001.
\newblock \doi{10.1111/1467-9760.00128}.

\bibitem[Lubin \& Parkes(2009)Lubin and
  Parkes]{lubinQuantifyingStrategyproofnessMechanisms2009}
Benjamin Lubin and David~C. Parkes.
\newblock Quantifying the {{Strategyproofness}} of {{Mechanisms}} via
  {{Metrics}} on {{Payoff Distributions}}.
\newblock In \emph{Conference on {{Uncertainty}} in {{Artificial
  Intelligence}}}, June 2009.

\bibitem[Mayzlin et~al.(2014)Mayzlin, Dover, and
  Chevalier]{mayzlinPromotionalReviewsEmpirical2014}
Dina Mayzlin, Yaniv Dover, and Judith Chevalier.
\newblock Promotional {{Reviews}}: {{An Empirical Investigation}} of {{Online
  Review Manipulation}}.
\newblock \emph{American Economic Review}, 104\penalty0 (8):\penalty0
  2421--2455, August 2014.
\newblock ISSN 0002-8282.
\newblock \doi{10.1257/aer.104.8.2421}.

\bibitem[Mehta \& Hofmann(2008)Mehta and
  Hofmann]{mehtaSurveyAttackResistantCollaborative2008}
Bhaskar Mehta and Thomas Hofmann.
\newblock A survey of attack-resistant collaborative filtering algorithms.
\newblock \emph{IEEE Data Engineering Bulletin}, 31\penalty0 (2):\penalty0
  14--22, 2008.

\bibitem[Meta(2025)]{metaTestingBeginsCommunity2025}
Meta.
\newblock Testing begins for community notes on {{Facebook}}, {{Instagram}} and
  {{Threads}}.
\newblock Meta Newsroom,
  \url{https://about.fb.com/news/2025/03/testing-begins-community-notes-facebook-instagram-threads/},
  March 2025.

\bibitem[Mohammadi et~al.(2025)Mohammadi, Chinichian, Doyal, Bertani,
  Skutilova, Cui, {d'Errico}, Grayson, and
  Yasseri]{mohammadiBirdwatchCommunityNotes2025}
Saeedeh Mohammadi, Narges Chinichian, Hannah Doyal, Anna Bertani, Kristina
  Skutilova, Hao Cui, Michele {d'Errico}, Siobhan Grayson, and Taha Yasseri.
\newblock From birdwatch to community notes, from twitter to x: Four years of
  community-based content moderation.
\newblock arXiv:2510.09585, October 2025.

\bibitem[Moulin(1980)]{moulinStrategyproofnessSinglePeakedness1980}
Herv{\'e} Moulin.
\newblock On strategy-proofness and single peakedness.
\newblock \emph{Public Choice}, 35\penalty0 (4):\penalty0 437--455, 1980.
\newblock ISSN 0048-5829, 1573-7101.
\newblock \doi{10.1007/BF00128122}.

\bibitem[Noothigattu et~al.(2018)Noothigattu, Gaikwad, Awad, Dsouza, Rahwan,
  Ravikumar, and Procaccia]{noothigattuVotingBasedSystemEthical2018}
Ritesh Noothigattu, Snehalkumar 'Neil'~S. Gaikwad, Edmond Awad, Sohan Dsouza,
  Iyad Rahwan, Pradeep Ravikumar, and Ariel~D. Procaccia.
\newblock A {{Voting-Based System}} for {{Ethical Decision Making}}.
\newblock In \emph{Proceedings of the {{Thirty-Second AAAI Conference}} on
  {{Artificial Intelligence}}}, pp.\  1587--1594, Palo Alto, 2018. AAAI Press.
\newblock ISBN 978-1-57735-800-8.

\bibitem[Noothigattu et~al.(2021)Noothigattu, Shah, and
  Procaccia]{noothigattuLossFunctionsAxioms2021}
Ritesh Noothigattu, Nihar~B. Shah, and Ariel~D. Procaccia.
\newblock Loss functions, axioms, and peer review.
\newblock \emph{Journal of Artificial Intelligence Research}, 70:\penalty0
  1481--1515, 2021.

\bibitem[Ovadya \& Thorburn(2023)Ovadya and
  Thorburn]{ovadyaBridgingSystemsOpen2023}
Aviv Ovadya and Luke Thorburn.
\newblock Bridging {{Systems}}: {{Open Problems}} for {{Countering Destructive
  Divisiveness}} across {{Ranking}}, {{Recommenders}}, and {{Governance}}.
\newblock arXiv:2301.09976, July 2023.

\bibitem[Paszke et~al.(2019)Paszke, Gross, Massa, Lerer, Bradbury, Chanan,
  Killeen, Lin, Gimelshein, Antiga, Desmaison, K{\"o}pf, Yang, DeVito, Raison,
  Tejani, Chilamkurthy, Steiner, Fang, Bai, and
  Chintala]{paszkePyTorchImperativeStyle2019}
Adam Paszke, Sam Gross, Francisco Massa, Adam Lerer, James Bradbury, Gregory
  Chanan, Trevor Killeen, Zeming Lin, Natalia Gimelshein, Luca Antiga, Alban
  Desmaison, Andreas K{\"o}pf, Edward Yang, Zach DeVito, Martin Raison, Alykhan
  Tejani, Sasank Chilamkurthy, Benoit Steiner, Lu~Fang, Junjie Bai, and Soumith
  Chintala.
\newblock {{PyTorch}}: An imperative style, high-performance deep learning
  library.
\newblock In \emph{Proceedings of the 33rd {{International Conference}} on
  {{Neural Information Processing Systems}}}, pp.\  8026--8037, Red Hook, NY,
  USA, December 2019. Curran Associates Inc.

\bibitem[Paudel \& Bernstein(2019)Paudel and
  Bernstein]{paudelCrossCuttingPoliticalAwareness2019}
Bibek Paudel and Abraham Bernstein.
\newblock Cross-cutting political awareness through diverse news
  recommendations.
\newblock arXiv:1909.01495, September 2019.

\bibitem[Perdomo et~al.(2020)Perdomo, Zrnic, {Mendler-D{\"u}nner}, and
  Hardt]{perdomoPerformativePrediction2020}
Juan Perdomo, Tijana Zrnic, Celestine {Mendler-D{\"u}nner}, and Moritz Hardt.
\newblock Performative prediction.
\newblock In \emph{Proceedings of the 37th {{International Conference}} on
  {{Machine Learning}}}, volume 119 of \emph{Proceedings of {{Machine Learning
  Research}}}, pp.\  7599--7609. PMLR, 2020.

\bibitem[Peremans et~al.(1997)Peremans, Peters, {van der Stel}, and
  Storcken]{peremansStrategyproofnessEuclideanSpaces1997}
Walter Peremans, Hans Peters, Hans {van der Stel}, and Ton Storcken.
\newblock Strategy-proofness on {{Euclidean}} spaces.
\newblock \emph{Social Choice and Welfare}, 14\penalty0 (3):\penalty0 379--401,
  June 1997.
\newblock ISSN 1432-217X.
\newblock \doi{10.1007/s003550050074}.

\bibitem[Poole \& Rosenthal(1985)Poole and
  Rosenthal]{pooleSpatialModelLegislative1985}
Keith~T. Poole and Howard Rosenthal.
\newblock A {{Spatial Model}} for {{Legislative Roll Call Analysis}}.
\newblock \emph{American Journal of Political Science}, 29\penalty0
  (2):\penalty0 357--384, 1985.
\newblock ISSN 0092-5853.
\newblock \doi{10.2307/2111172}.

\bibitem[Pr{\"o}llochs(2022)]{prollochsCommunityBasedFactChecking2022}
Nicolas Pr{\"o}llochs.
\newblock Community-based fact-checking on {{Twitter}}'s {{Birdwatch}}
  platform.
\newblock \emph{Proceedings of the International AAAI Conference on Web and
  Social Media}, 16:\penalty0 794--805, 2022.
\newblock \doi{10.1609/icwsm.v16i1.19335}.

\bibitem[Qiu(2025)]{qiuRepresentativeSocialChoice2025}
Tianyi Qiu.
\newblock Representative {{Social Choice}}: {{From Learning Theory}} to {{AI
  Alignment}}.
\newblock arXiv:2410.23953, October 2025.

\bibitem[Resnick \& Sami(2007)Resnick and
  Sami]{resnickInfluenceLimiterProvably2007}
Paul Resnick and Rahul Sami.
\newblock The influence limiter: Provably manipulation-resistant recommender
  systems.
\newblock In \emph{Proceedings of the 2007 {{ACM}} Conference on
  {{Recommender}} Systems}, {{RecSys}} '07, pp.\  25--32, New York, NY, USA,
  October 2007. Association for Computing Machinery.
\newblock ISBN 978-1-59593-730-8.
\newblock \doi{10.1145/1297231.1297236}.

\bibitem[Roberts(2019)]{robertsScreenContentModeration2019}
Sarah~T. Roberts.
\newblock \emph{Behind the {{Screen}}: {{Content Moderation}} in the
  {{Shadows}} of {{Social Media}}}.
\newblock Yale University Press, 2019.
\newblock ISBN 978-0-300-23588-3.
\newblock \doi{10.2307/j.ctvhrcz0v}.

\bibitem[Saporiti(2009)]{saporitiStrategyproofnessSinglecrossing2009}
Alejandro Saporiti.
\newblock Strategy-proofness and single-crossing.
\newblock \emph{Theoretical Economics}, 4\penalty0 (2):\penalty0 127--163,
  2009.

\bibitem[Selvam et~al.(2026)Selvam, Baxter, Hilgard, Miller, Coleman, Vitercik,
  and Koyejo]{selvamGamingConsensusCoordinated2026}
Nikil~Roashan Selvam, Jay Baxter, Sophie Hilgard, Brad Miller, Keith Coleman,
  Ellen Vitercik, and Sanmi Koyejo.
\newblock Gaming {{Consensus}}: {{Coordinated Manipulation}} in {{Crowdsourced
  Fact-Checking}}.
\newblock arXiv:2607.01824, July 2026.
\newblock ICML 2026.

\bibitem[Siththaranjan et~al.(2024)Siththaranjan, Laidlaw, and
  {Hadfield-Menell}]{siththaranjanDistributionalPreferenceLearning2024}
Anand Siththaranjan, Cassidy Laidlaw, and Dylan {Hadfield-Menell}.
\newblock Distributional {{Preference Learning}}: {{Understanding}} and
  {{Accounting}} for {{Hidden Context}} in {{RLHF}}.
\newblock In \emph{International Conference on Learning Representations
  (ICLR)}, 2024.

\bibitem[Stokes(1963)]{stokesSpatialModelsParty1963}
Donald~E. Stokes.
\newblock Spatial models of party competition.
\newblock \emph{American Political Science Review}, 57\penalty0 (2):\penalty0
  368--377, 1963.
\newblock \doi{10.2307/1952828}.

\bibitem[Tambe et~al.(2019)Tambe, Cappelli, and
  Yakubovich]{tambeArtificialIntelligenceHuman2019}
Prasanna Tambe, Peter Cappelli, and Valery Yakubovich.
\newblock Artificial {{Intelligence}} in {{Human Resources Management}}:
  {{Challenges}} and a {{Path Forward}}.
\newblock \emph{California Management Review}, 61\penalty0 (4):\penalty0
  15--42, August 2019.
\newblock ISSN 0008-1256.
\newblock \doi{10.1177/0008125619867910}.

\bibitem[Truong et~al.(2025)Truong, Wu, Flammini, Menczer, and
  Stewart]{truongCommunityNotesVulnerable2025}
Bao~Tran Truong, Siqi Wu, Alessandro Flammini, Filippo Menczer, and
  Alexander~J. Stewart.
\newblock Community notes are vulnerable to rater bias and manipulation.
\newblock arXiv:2511.02615, November 2025.

\bibitem[Wang \& Lucas(2024)Wang and
  Lucas]{wangEfficiencyCommunityBasedContent2024}
Chenlong Wang and Pablo Lucas.
\newblock Efficiency of {{Community-Based Content Moderation Mechanisms}}: {{A
  Discussion Focused}} on {{Birdwatch}}.
\newblock \emph{Group Decision and Negotiation}, 33\penalty0 (3):\penalty0
  673--709, June 2024.
\newblock ISSN 1572-9907.
\newblock \doi{10.1007/s10726-024-09881-1}.

\bibitem[Wojcik et~al.(2022)Wojcik, Hilgard, Judd, Mocanu, Ragain, Hunzaker,
  Coleman, and Baxter]{wojcikBirdwatchCrowdWisdom2022}
Stefan Wojcik, Sophie Hilgard, Nick Judd, Delia Mocanu, Stephen Ragain,
  M.~B.~Fallin Hunzaker, Keith Coleman, and Jay Baxter.
\newblock Birdwatch: {{Crowd Wisdom}} and {{Bridging Algorithms}} can {{Inform
  Understanding}} and {{Reduce}} the {{Spread}} of {{Misinformation}}.
\newblock \emph{arXiv preprint arXiv:2210.15723}, 2022.
\newblock \doi{10.48550/ARXIV.2210.15723}.

\end{thebibliography}

\newpage
\appendix

\section{Notation Table}
\label{app:notation}

For convenience, we collect the paper-specific notation used across sections. Standard mathematical notation, and symbols defined at their only use site, are not listed. The model and its instances are defined in \cref{def:lfum}, mechanisms and anchoring in \cref{def:mechanism,def:anchored-mech}, zero-risk models in \cref{def:fit}, and the general class in \cref{def:vasc}.

\begin{center}
\footnotesize
\renewcommand{\arraystretch}{1.05}
\begin{tabular}{@{}l@{\hspace{1.2em}}p{0.70\linewidth}@{}}
\toprule
\textbf{Symbol} & \textbf{Meaning} \\
\midrule
\multicolumn{2}{@{}l}{\emph{Utility model (\cref{sec:lfum})}} \\
$n$, $m$ & Number of agents and of items. \\
$u_i$ & Type of agent $i$, its position on the ideological line; $u=(u_1,\dots,u_n)$. \\
$q_j$, $v_j$ & Quality and leaning of item $j$; $q,v\in\R^m$. \\
$U(t,j)$ & Utility $q_j+t\,v_j$ of type $t$ for item $j$ \eqref{eq:lfum}; $U(t,\cdot)$ its utility row. \\
$E=(u,q,v)$ & Instance. Throughout, two agents rate some item differently. \\
$E_\gamma$ & $(u-\gamma,\,q+\gamma v,\,v)$: declares type $\gamma$ neutral, same utilities as $E$ \eqref{eq:reparam}. \\
$E_{\gamma,c}$ & $(c(u-\gamma),\,q+\gamma v,\,v/c)$, $c\ne0$: the instances utility-equivalent to $E$ (\cref{prop:zerorisk}). \\
$\bar u$, $\tilde u$ & Mean and median of the types. \\
\midrule
\multicolumn{2}{@{}l}{\emph{Mechanisms and anchors (\cref{sec:lfum})}} \\
$r_i$, $R=(r_{ij})$ & Report of agent $i$ (one number per item) and the report matrix. \\
$R(E)$ & Report matrix under truthful, complete reporting, $r_{ij}=U(u_i,j)$. \\
$f$ & Mechanism: a function of $R$ to a ranking or a selection (\cref{def:mechanism}). \\
$k$ & Selection size; ties broken by a fixed priority order on items. \\
$\pi_\gamma(E)$ & Oracle ranking of the items by $U(\gamma,\cdot)$, computed from the instance. \\
$S(\gamma)$ & Top-$k$ selection at anchor $\gamma$. \\
$V_u(\gamma)$ & Utility $\sum_{j\in S(\gamma)}U(u,j)$ of type $u$ from the selection at anchor $\gamma$. \\
$a(u)$ & Statistic of the types; $f$ is $a$-anchored if anchored at $a(u)$ on every $E$. \\
OQ, SW, CC & Objective quality, social welfare, Condorcet criterion (\cref{def:goals}). \\
\midrule
\multicolumn{2}{@{}l}{\emph{Learning (\cref{sec:learning})}} \\
$\theta=(\hat q,\hat u,\hat v)$ & Model of the family \eqref{eq:lfum}; predicted ratings $\hat q_j+\hat u_i\hat v_j$. \\
$\Theta(R)$ & Zero-risk models of $R$, those that reproduce every rating (\cref{def:fit}). \\
$\kappa$, $\phi$ & Report kernel and its mean function (\cref{def:kernel}). \\
$E^\phi$, $M(E)$ & Instance with utilities $\phi\circ U$ and the expected report matrix $M(E)=R(E^\phi)$ (\cref{app:noise}). \\
$(\gamma,c)$ & Parameters of a zero-risk model, $\hat q=q+\gamma v$, $\hat u=c(u-\gamma)$, $\hat v=v/c$. \\
$\hat q_j+a(\hat u)\hat v_j$ & Re-anchored quality of a zero-risk model (\cref{thm:meta}). \\
\midrule
\multicolumn{2}{@{}l}{\emph{Strategic behavior (\cref{sec:strategic})}} \\
$w$ & Report profile: agent $i$ reports the row of type $w_i$; a spoof if $w_i\ne u_i$ (\cref{def:spoof}). \\
$E_w$, $\bar w$, $\tilde w$ & Reported instance $(w,q,v)$; mean and median of the reported types. \\
$g(t)$, $\gamma^\ast$ & Utility difference $U(t,j)-U(t,j')$ of two items, and the crossing where it vanishes. \\
$B_i$, $B_i(P)$ & Benefit of participating \eqref{eq:participation-benefit}, and its unified form \eqref{eq:benefit-unified}. \\
$c$ & Cost of rating in the participation game (\cref{sec:participation}). \\
$P$, $\gamma(P)$ & Pool of raters and its anchor, the mean or median of its types. \\
$W(\gamma)$ & Total leaning $\sum_{j\in S(\gamma)}v_j$ of the selection at $\gamma$ \eqref{eq:leaning-selected}. \\
\midrule
\multicolumn{2}{@{}l}{\emph{General class (\cref{app:model,app:general})}} \\
$\Tc$ & Ordered space of types. \\
$E=(A,X,U,q)$ & General instance: agents $A$, items $X$, utility $U$, quality $q$. \\
$E_t$ & Designation of type $t$ as neutral, $q:=U(t,\cdot)$. \\
$\Cc$, $\Hc$ & Class of anchored utility models (\cref{def:vasc}) and a subclass. \\
$\pi_t(E)$, $\alpha$ & Oracle ranking from type $t$; anchor rule assigning each instance a type. \\
\midrule
\multicolumn{2}{@{}l}{\emph{Experiments (\cref{app:experiments})}} \\
$\mu_u$ & Mean type of the population in the data-generating process. \\
$\Delta$ & Noise variance of the ratings; the theory treats noise through the report kernel (\cref{app:noise}). \\
$s\in(0,1)$ & Fraction of the mean type at which BMF's regularization anchors \citep{paper1}. \\
\bottomrule
\end{tabular}
\end{center}

\paragraph{Overloaded symbols.}
$c$ is the scale parameter of a zero-risk model in \cref{sec:learning} and the cost of rating in \cref{sec:participation}; the two never meet. $\gamma^\ast$ is the crossing of two items in the proofs of \cref{sec:strategic}; in \citet{paper1} it denotes the anchor selected by regularization.
\newpage

\section{Extended Related Work}
\label{app:relwork}

Our strategyproofness results sit in the social choice tradition of restricted domains. The Gibbard--Satterthwaite theorem rules out non-dictatorial strategyproof rules on unrestricted preferences \citep{gibbardManipulationVotingSchemes1973}. On single-peaked domains \citet{moulinStrategyproofnessSinglePeakedness1980} characterized the strategyproof rules as generalized medians, with extensions to Euclidean and multidimensional settings \citep{peremansStrategyproofnessEuclideanSpaces1997,brownSinglepeakedPreferencesMultidimensional2014}. On single-crossing domains, the median-voter and strategyproofness results of \citet{gansMajorityVotingSinglecrossing1996} and \citet{saporitiStrategyproofnessSinglecrossing2009} are the ones we build on. Quantitative treatments of these guarantees, approximation bounds for median mechanisms \citep{gravinApproximationGuaranteesMedian2025} and measures of manipulability \citep{lubinQuantifyingStrategyproofnessMechanisms2009}, are close in spirit to our comparison of the welfare the median gives up (\cref{app:misreport:posp}), and strategyproof estimation \citep{chenStrategyproofLinearRegression2018} shares our object of study, a mechanism defined by a model fit to reports. Our turnout equilibrium follows the costly-voting tradition of rational abstention \citep{ledyardPureTheoryLarge1984}. More broadly, the paper joins work in computational social choice \citep{brandtIntroductionComputationalSocial2016,boutilierOptimalSocialChoice2015} and the growing line treating learned systems as preference aggregators \citep{conitzerSocialChoiceAI2024,fishGenerativeSocialChoice2023,qiuRepresentativeSocialChoice2025,noothigattuVotingBasedSystemEthical2018}.

On the platform side, Community Notes has been studied empirically for its rating behavior, diffusion, and efficiency \citep{wojcikBirdwatchCrowdWisdom2022,allenBirdsFeatherDont2022,prollochsCommunityBasedFactChecking2022,drolsbachDiffusionCommunityFactChecked2023,wangEfficiencyCommunityBasedContent2024,godelModeratingMobEvaluating2021}, and its design belongs to the bridging-based ranking program \citep{ovadyaBridgingSystemsOpen2023,paudelCrossCuttingPoliticalAwareness2019}. The manipulations we model have documented counterparts: promotional reviewing \citep{mayzlinPromotionalReviewsEmpirical2014}, ideologically driven review bombing \citep{cantoneReviewBombingIdeologydriven2024}, political astroturfing \citep{kellerPoliticalAstroturfingTwitter2020}, and coordinated rating on Community Notes itself \citep{mohammadiBirdwatchCommunityNotes2025,truongCommunityNotesVulnerable2025,selvamGamingConsensusCoordinated2026}, the last of which \cref{app:misreport} relates to spoofing. They parallel shilling and data-poisoning attacks on recommender systems \citep{chiritaPreventingShillingAttacks2005,mehtaSurveyAttackResistantCollaborative2008,deldjooSurveyAdversarialRecommender2022,liDataPoisoningAttacks2016}, against which manipulation-resistant designs have been proposed \citep{resnickInfluenceLimiterProvably2007,jiaPOREProvablyRobust2023}. For Community Notes specifically, two recent designs re-weight raters within the factorization: by sensitivity to the learned quality \citep{goyalQualitySensitiveMatrix2026}, and by consistency rather than agreement, so a rater may disagree with the consensus and keep its influence \citep{alimohammadiAuditingAuditorsDoes2026}; both remain anchored mechanisms in our sense (\cref{sec:discussion}). The latent factor utility model itself descends from ideal-point and valence models in political science \citep{pooleSpatialModelLegislative1985,clintonStatisticalAnalysisRoll2004,stokesSpatialModelsParty1963}; what BMF recovers under it is the subject of \citet{paper1}.

\section{Running Example: Details}
\label{app:running}

A platform displays one fact-checking note beneath a viral post. Three notes have been proposed and five raters rate them, few enough that every quantity below can be checked by hand.

\paragraph{Agents.}
Five raters with types
\[
u_1 = -0.5,\quad u_2 = 0,\quad u_3 = 0.5,\quad u_4 = 1.5,\quad u_5 = 2.5.
\]
The population is right-skewed: mean $\bar{u} = 0.8$, median $\tilde{u} = 0.5$.

\paragraph{Alternatives.}
Three notes, one high-quality left-leaning and two moderate-quality right-leaning (\cref{tab:running}). Ordered by quality alone, $A \succ C \succ B$.

\begin{table}[ht]
\centering
\caption{Running example: three candidate fact-check notes.}
\label{tab:running}
\begin{tabular}{@{}cccl@{}}
\toprule
Note & $q_j$ & $v_j$ & Character \\
\midrule
A & $1.2$ & $-1.0$ & high quality, left-leaning \\
B & $0.6$ & $\phantom{-}1.0$ & moderate, right-leaning    \\
C & $0.9$ & $\phantom{-}0.5$ & good, mildly right-leaning \\
\bottomrule
\end{tabular}
\end{table}

\paragraph{Utilities.}
Applying $U(u_i,j) = q_j + u_i v_j$ (\cref{def:lfum}):

\begin{table}[ht]
\centering
\caption{Utilities $U(u_i,j)=q_j+u_i v_j$. Each agent's most-preferred note is \textbf{bold*}.}
\label{tab:example_utilities}
\begin{tabular}{lccc}
\toprule
& Note A & Note B & Note C \\
& $(q{=}1.2,\; v{=}{-}1)$ & $(q{=}0.6,\; v{=}1)$
& $(q{=}0.9,\; v{=}0.5)$ \\
\midrule
Agent 1 \;($u{=}{-}0.5$) & $\mathbf{1.70^*}$ & $0.10$ & $0.65$ \\
Agent 2 \;($u{=}0$)       & $\mathbf{1.20^*}$ & $0.60$ & $0.90$ \\
Agent 3 \;($u{=}0.5$)     & $0.70$ & $1.10$ & $\mathbf{1.15^*}$ \\
Agent 4 \;($u{=}1.5$)     & $-0.30$ & $\mathbf{2.10^*}$ & $1.65$ \\
Agent 5 \;($u{=}2.5$)     & $-1.30$ & $\mathbf{3.10^*}$ & $2.15$ \\
\bottomrule
\end{tabular}
\end{table}

Agent~1 strongly favors Note~A; Agents~4 and~5 strongly favor Note~B; Agent~3 (the median rater) slightly prefers Note~C.

\subsection{Three objectives, three different winners}
\label{app:running:goals}

\paragraph{Objective Quality.}
Ranking by $q_j$: $q_A = 1.2 > q_C = 0.9 > q_B = 0.6$. \textbf{Note~A is selected.}

\paragraph{Social Welfare.}
The average utility for note~$j$ is $q_j + \bar{u} v_j$ with $\bar{u}=0.8$:
\[
\text{A}:\; 0.40,\qquad \text{B}:\; 1.40,\qquad \text{C}:\; 1.30.
\]
\textbf{Note~B is selected.} The totals over the five agents are $2.00$, $7.00$ and $6.50$, five times the averages.

\paragraph{Condorcet Criterion.}
Pairwise comparisons using \cref{tab:example_utilities}:
\begin{itemize}
\item B vs.\@ A: Agents 3, 4, 5 prefer B. \textbf{B wins 3--2.}
\item C vs.\@ A: Agents 3, 4, 5 prefer C. \textbf{C wins 3--2.}
\item C vs.\@ B: Agents 1, 2, 3 prefer C. \textbf{C wins 3--2.}
\end{itemize}
Note~C is the Condorcet winner. Equivalently, Agent~3 ($u_3 = 0.5$, the median) ranks the notes $C \succ B \succ A$, confirming \cref{prop:dictionary}. \textbf{Note~C is selected.}

\paragraph{Three winners.}
The three objectives select three different notes. Note~A has the highest quality. Note~B has the most total utility, most of it from the right-leaning majority. Note~C wins every pairwise contest although only one rater ranks it first, against two each for~A and~B; it is the kind of note bridging-based ranking aims to surface \citep{ovadyaBridgingSystemsOpen2023}.

\subsection{Gauge symmetry: quality is ambiguous}
\label{app:running:gauge}

Apply the shift \eqref{eq:reparam} with $\gamma = 1$:
\begin{align*}
u_i' &= u_i - 1 = -1.5,\; -1,\; -0.5,\; 0.5,\; 1.5, \\
q_A' &= 1.2 + (1)(-1) = 0.2,\quad q_B' = 0.6 + (1)(1) = 1.6,\quad q_C' = 0.9 + (1)(0.5) = 1.4, \\
v_j' &= v_j \quad \text{(unchanged)}.
\end{align*}

Every utility is preserved, for instance $U'(u_1',A) = 0.2 + (-1.5)(-1) = 1.70$, but the quality ranking is now $B \succ C \succ A$, the complete reverse. The shift declares the type $1$, between Agents~3 and~4, neutral, and from that type's viewpoint Note~B is best.

\subsection{Anchoring determines the outcome}
\label{app:running:anchoring}

The utility of type $\gamma$ is $U(\gamma,j) = q_j + \gamma v_j$ (\cref{def:anchored-mech}). In our example:
\[
U(\gamma,A) = 1.2 - \gamma, \qquad
U(\gamma,B) = 0.6 + \gamma, \qquad
U(\gamma,C) = 0.9 + 0.5\gamma.
\]
Notes A and C tie at $\gamma=0.2$ and notes C and B at $\gamma=0.6$, so the selected note changes twice (\cref{tab:example_regimes}).

\begin{table}[ht]
\centering
\caption{Anchor regimes. Each regime selects a different note.}
\label{tab:example_regimes}
\begin{tabular}{cccl}
\toprule
Regime & Anchor range & Selected note & Corresponding objective \\
\midrule
I   & $\gamma < 0.2$           & A & Quality-oriented \\
II  & $0.2 < \gamma < 0.6$     & C & Condorcet / majority \\
III & $\gamma > 0.6$           & B & Welfare-oriented \\
\bottomrule
\end{tabular}
\end{table}

The neutral anchor ($\gamma=0$) falls in Regime~I, the median ($\gamma = 0.5$) in Regime~II, and the mean ($\gamma = 0.8$) in Regime~III.

\paragraph{What $L_2$ regularization selects.}
\citet{paper1} show that $L_2$-regularized BMF anchors implicitly at $\gamma^* = s\,\bar u$ for a shrinkage factor $s\in(0,1)$ set by the regularization weights; in this example, with equal weights and no intercepts, $\gamma^*\approx0.49$, which falls in Regime~II and selects Note~C. Penalizing quality more pushes $\gamma^*$ toward $0$ and Note~A; penalizing it less pushes toward $\bar u = 0.8$ and Note~B.

\paragraph{The anchor need not be any agent's type.}
The anchor $\gamma^*\approx0.49$ is not any agent's type. The mechanism evaluates quality \emph{as if} a hypothetical agent at type $0.49$ were the neutral observer, but no such agent exists in the population. The mean anchor, $0.8$, is not an agent's type either; for odd $n$ only the median anchor always is.

\subsection{Strategic manipulation}
\label{app:running:strategy}

\paragraph{The mean anchor is manipulable (\cref{thm:mean-manipulable}).}
Under the mean anchor ($\gamma = \bar{u} = 0.8$), Note~B is selected. Agent~1 ($u_1 = -0.5$) prefers Note~A (utility $1.70$ vs.\@ $0.10$ for~B). By reporting $u_1^{\mathrm{report}} = w$, the mean becomes
\[
\bar{u}' = \frac{4.5 + w}{5}.
\]
For Note~A to be selected we need $\bar{u}' < 0.2$ (Regime~I), i.e.\@ $w < -3.5$. A single agent, by exaggerating from $-0.5$ to below $-3.5$, moves the mean from $0.8$ to below $0.2$, switching the outcome across two regime boundaries.

\paragraph{The median anchor cannot be moved beneficially (\cref{thm:median-sp,thm:median-gsp}).}
Under the median anchor ($\gamma = \tilde u = 0.5$), Note~C is selected. The median is the third value in the sorted list $\{-0.5,\; 0,\; \mathbf{0.5},\; 1.5,\; 2.5\}$. Agent~1 can move the median, but only away from itself: any report at or below $0.5$ leaves the median at $0.5$, while a report above $0.5$ raises it to as much as $1.5$, moving the selection from Note~C toward Note~B, which Agent~1 values even less. The symmetric statement holds for Agent~5. No deviation is profitable, singly or in coalition.

\section{The Anchored Utility Model}
\label{app:model}
The body states every result for the latent factor utility model. This appendix defines the class of utility models on which the results hold, those that split utility into a shared valence term and a positional term as spatial models of politics do \citep{stokesSpatialModelsParty1963,pooleSpatialModelLegislative1985,clintonStatisticalAnalysisRoll2004}, and lists which result uses which property.

An \emph{instance} is $E=(A,X,U,q)$. The agents $A=(u_1,\dots,u_n)$ are points of an ordered space $\Tc$ of \emph{types}, two agents possibly at the same point. The items $X$ form a set of size $m$. The utility $U:\Tc\times X\to\R$ assigns utility to each type-item pair, and $q:X\to\R$ assigns quality to each item. For a type $t$ the \emph{designation} of $t$ as neutral is the instance $E_t:=(A,X,U,U(t,\cdot))$, the same agents, items and utility with $t$'s row as the quality. For a type $t$, $\pi_t(E)$ is the ranking of the items by $U(t,\cdot)$, ties broken by the fixed priority order, and a mechanism is \emph{anchored at $t$ on $E$} if its output on $R(E)$ is $\pi_t(E)$ or its top $k$, as in \cref{def:anchored-mech}.

\begin{definition}[Anchored utility model]
\label{def:vasc}
An instance $E=(A,X,U,q)$ is an \emph{anchored utility model} (AUM) if it satisfies:
\begin{description}[nosep]
\item[\textnormal{Alignability (AL).}] Quality is some type's utility row: a \emph{neutral type} $t_0\in\Tc$ has $U(t_0,j)=q_j$ for every item $j$.
\item[\textnormal{Strict crossing (SC).}] For any two items $j,j'$ with distinct utility profiles, the difference $g(t)=U(t,j)-U(t,j')$ vanishes at most at one type and $t\mapsto\operatorname{sgn}g(t)$ is monotone along $\Tc$.
\end{description}
Instances satisfying both axioms form the class $\Cc$, and such an instance is \emph{admitted}. Two further conditions are used by single results. An instance has \emph{monotone differences} if every difference $g$ is monotone in the type, and is \emph{cardinally linear} if $\Tc=\R$ and each $U(\cdot,j)$ is affine in the type.
\end{definition}

The neutral type need not be unique, since two types can share a row. For the same reason, the body's standing convention reads on the class as a condition on rows: two agents have different utility rows, which in the LFUM with $v\ne0$ means two distinct types. Cardinal linearity implies strict crossing and monotone differences, and it is exactly the form \eqref{eq:lfum} after recentering the types at a neutral type, so the latent factor utility model is an admitted instance with both further conditions. Monotone differences and strict crossing are independent. Neither axiom is verified by a mechanism; they delimit the instances over which a guarantee is stated. Strict crossing can be tested in part by checking whether the reported rows admit an order in which it holds. Alignability cannot be tested at all by the following closure property.

\begin{proposition}[Designation-closure]
\label{prop:closure}
For every $E\in\Cc$ and every type $t\in\Tc$, the designation $E_t$ is in $\Cc$, and it has the same agents and the same utility as $E$.
\end{proposition}

\begin{proof}
Strict crossing is a condition on the utility alone, which $E_t$ shares with $E$. Alignability holds in $E_t$ with $t$ as the neutral type.
\end{proof}

\begin{remark}[Strict and single crossing]
\label{rem:strict}
Strict crossing strengthens \emph{single crossing}, the condition that $g$ changes sign at most once. Single crossing suffices for \cref{prop:count}, \cref{lem:onesided}, \cref{prop:closure} and the general form of \cref{prop:recoverable}(a). Two examples show that strict crossing cannot be weakened to single crossing elsewhere. The rows $(0,0),(1,3),(2,1)$ on two items have pair differences $0,-2,1$; under single crossing both $(0,-2,1)$ and $(0,1,-2)$ are admissible type orders, and their median rows order the pair oppositely, so the median anchor is not identifiable. And two items whose difference is nonnegative everywhere and vanishes only at the truthful median, with the tie there broken toward the item preferred nowhere, give every agent below the median a profitable spoof: reporting far above moves the median off the tie and selects the item it strictly prefers, so the median is not strategyproof (\cref{app:misreport}).
\end{remark}

\begin{remark}[Instances beyond the linear model]
\label{rem:instances}
The spatial-voting literature supplies two further instances. The quadratic ideal-point model, standard in roll-call estimation \citep{clintonStatisticalAnalysisRoll2004}, gives a type at $t$ the utility $U(t,j)=q_j-(t-x_j)^2$ for an item at position $x_j$ with valence $q_j$. Expanding leaves a $-t^2$ term common to all items, which cancels from every comparison, so this model makes the same comparisons as the LFUM with quality $\tilde q_j=q_j-x_j^2$ and leaning $v_j=2x_j$; its ratings differ by the rater-specific constant $-t^2$, which a factorization with rater intercepts absorbs. The linear-loss variant, $U(t,j)=q_j-|t-x_j|$, is not cardinal-linear. It has monotone differences and, for generic parameters, strict crossing, so the median and participation results hold for it.
\end{remark}

\begin{proposition}[Size of the producible set]
\label{prop:count}
Let $E$ be an admitted instance with $m$ items, write $\Pi(E)=\{\pi_t(E):t\in\Tc\}$ for the rankings its types produce, and fix a selection size $k$. Then:
\begin{enumerate}
\item $\Pi(E)$ contains at most $\binom{m}{2}+1$ of the $m!$ strict rankings;
\item the anchors at which $U(\gamma,\cdot)$ selects a given $k$-set form an interval of $\mathcal{T}$, up to anchors where a selected and an unselected item tie.
\end{enumerate}
\end{proposition}

\begin{proof}
Traverse the anchors in the order of $\mathcal{T}$. For a pair $j,j'$, single crossing lets the strict order of $U(\gamma,j)$ and $U(\gamma,j')$ change at most once, so across anchors where no pair ties the ranking changes at most $\binom{m}{2}$ times, and at most $\binom{m}{2}+1$ strict rankings occur. If a set $S$ is selected at $\gamma_1$ and $\gamma_3$ but not at some $\gamma_2$ between them, then at $\gamma_2$ some $a\in S$ is unselected and some $c\notin S$ is selected. Then $a$ is above $c$ at $\gamma_1$ and $\gamma_3$ and below it at $\gamma_2$, two sign changes of one difference, against single crossing.
\end{proof}

The running example attains the bound: the crossings at $\gamma=0.2,0.3,0.6$ give four rankings, and $\binom{3}{2}+1=4$.

\begin{table}[ht]
\centering
\caption{Which property each result of the body uses on the general class. Results not listed use the linear form itself.}
\label{tab:conditions}
\begin{tabular}{@{}ll@{}}
\toprule
Result & Property used \\
\midrule
\Cref{prop:count}, \cref{lem:onesided}, \cref{prop:closure} & single crossing \\
\Cref{prop:dictionary} for OQ; \cref{prop:recoverable}(a), general form & alignability and closure \\
\Cref{prop:recoverable}, median case; \cref{prop:dictionary} for CC & strict crossing \\
\Cref{prop:dictionary} for SW; the mean anchor & cardinal linearity; a known link under stochastic reports \\
\Cref{thm:median-gsp}; the Moulin step of \cref{thm:sp-quantile} & strict crossing \\
\Cref{thm:participation-incentive} & monotone differences \\
\Cref{prop:zerorisk}, \cref{thm:meta}, phantom step of \cref{thm:sp-quantile} & linear form \\
\bottomrule
\end{tabular}
\end{table}

The general forms follow the linear results they extend. \Cref{app:proofs-model} states the correspondence of \cref{prop:dictionary} on the general class. \Cref{app:general} defines compatible mechanisms, the general form of zero-risk mechanisms, and states which anchors are identifiable on the class. The lemmas of \cref{app:misreport} are stated for admitted instances, so \cref{thm:median-gsp} and the characterization step of \cref{thm:sp-quantile} hold there. The proof of \cref{thm:participation-incentive} in \cref{app:participation} uses only monotone differences; the turnout results of \cref{app:turnout} use the linear form. \Cref{tab:conditions} lists the property each result uses.

\section{Proofs for Section~\ref{sec:lfum}}
\label{app:proofs-model}

\propDictionary*

\begin{proof}
\emph{Quality.} $U(0,j)=q_j$, so $\pi_0(E)$ orders items by quality and, with no ties in quality, is the only ranking that does. Hence $f$ attains OQ on $E$ if and only if $f(R(E))$ is $\pi_0(E)$ or its top $k$, which is anchoring at $0$.

\emph{Welfare.} $\sum_i U(u_i,j)=n\,q_j+\big(\sum_iu_i\big)v_j=n\,U(\bar u,j)$, so $\pi_{\bar u}(E)$ orders items by total utility and, with no ties, is the only ranking that does; likewise $f$ attains SW if and only if it is anchored at $\bar u$.

\emph{Condorcet.} List the agents by type. For a pair $j,j'$, $g(t)=U(t,j)-U(t,j')=(q_j-q_{j'})+t\,(v_j-v_{j'})$ is affine in $t$, so it is increasing, decreasing or constant, and the agents with $g>0$ lie on one side of those with $g<0$. If the median agent strictly prefers $j$, the agents strictly preferring $j'$ lie on one side of the median, number at most $(n-1)/2$, and more than $n/2$ agents weakly prefer $j$: $j$ beats $j'$. If the median agent is indifferent, $g$ vanishes at $\tilde u$, and by the same count more than $n/2$ agents weakly prefer $j$ and more than $n/2$ weakly prefer $j'$, so the two beat each other, which the hypothesis excludes. Hence $j$ beats $j'$ exactly when the median agent strictly prefers $j$, the majority relation is $\pi_{\tilde u}(E)$, it is the only ranking attaining CC, and likewise $f$ attains CC if and only if it is anchored at $\tilde u$.
\end{proof}

The correspondence holds on the general class in the following form.

\begin{lemma}[One-sided agreement]
\label{lem:onesided}
Let $E$ be an admitted instance and $j,j'$ two items. Then every type in $\{t\in\mathcal{T}: U(t,j)>U(t,j')\}$ lies below every type in $\{t\in\mathcal{T}: U(t,j)<U(t,j')\}$, or every type in the first set lies above every type in the second.
\end{lemma}

\begin{proof}
Write $g(t)=U(t,j)-U(t,j')$. Suppose some type with $g>0$ lies below some type with $g<0$ and some type with $g<0$ lies below some type with $g>0$, say $t_a<t_b$ with $g(t_a)>0>g(t_b)$ and $t_c<t_d$ with $g(t_c)<0<g(t_d)$. Then $t_a<t_b<t_d$ if $t_b<t_d$, and $t_c<t_d<t_b$ otherwise, three types whose signs of $g$ alternate, against single crossing. Hence every type with $g>0$ lies below every type with $g<0$, or every type with $g>0$ lies above every type with $g<0$.
\end{proof}

\begin{proposition}[Anchor--objective correspondence, general form]
\label{prop:dictionary-general}
Let $E=(A,X,U,q)$ be an admitted instance with neutral type $t_0$, and let $f$ be a mechanism applied to its report matrix $R(E)$ under truthful, complete reporting. Suppose no two items of $X$ tie in quality, in total utility $\sum_i U(u_i,j)$, or beat each other. Then:
\begin{enumerate}
\item $f$ attains OQ on $E$ if and only if it is anchored at $t_0$ on $E$;
\item if $E$ is cardinal-linear with mean type $\bar u$, $f$ attains SW on $E$ if and only if it is anchored at $\bar u$ on $E$;
\item if $n$ is odd, $f$ attains CC on $E$ if and only if it is anchored at the median type $\tilde u$ on $E$.
\end{enumerate}
\end{proposition}

\begin{proof}
\emph{Quality.} By alignability $U(t_0,j)=q_j$, so the ranking of $U(t_0,\cdot)$ orders items by quality and, with no ties in quality, is the only ranking that does; its top $k$ is then the only $k$-set attaining OQ. Hence $f$ attains OQ on $E$ if and only if its output is that ranking, or that top $k$, which is anchoring at $t_0$. This uses alignability alone.

\emph{Welfare.} In a cardinal-linear instance each $U(\cdot,j)$ is affine, so $\sum_i U(u_i,j)=n\,U(\bar u,j)$, so the ranking of $U(\bar u,\cdot)$ orders items by total utility and, with no ties, is the only ranking that does; the argument of the quality case gives the equivalence with anchoring at $\bar u$.

\emph{Condorcet.} Let $n$ be odd, and list the agents in the order of $\Tc$. For a pair $j,j'$, \cref{lem:onesided} places the agents strictly preferring $j$ on one side of those strictly preferring $j'$. If the median type strictly prefers $j$, the agents strictly preferring $j'$ all lie on one side of the median, so they number at most $(n-1)/2$ and more than $n/2$ agents weakly prefer $j$: $j$ beats $j'$. If the median type is indifferent, strict crossing makes the signs monotone along the roster, so the agents strictly preferring $j'$ again lie on one side of the median and number at most $(n-1)/2$; more than $n/2$ agents weakly prefer $j$, symmetrically more than $n/2$ weakly prefer $j'$, so $j$ and $j'$ beat each other, which the hypothesis excludes. Hence $j$ beats $j'$ exactly when the median type strictly prefers $j$, so the majority relation is the median type's order, a strict linear order. The ranking of $U(\tilde u,\cdot)$ is then the only ranking attaining CC, and the equivalence with anchoring at $\tilde u$ follows as in the quality case. This uses strict crossing and the order alone.
\end{proof}

\section{Proofs for Section~\ref{sec:learning}}
\label{app:learning}
\label{app:fitting}

\subsection{Zero-risk models and identifiable anchors}
\label{app:proofs-learning}

\lemZeroRisk*

\begin{proof}
Let agents $i,i'$ rate item $j_0$ differently, so $u_i\ne u_{i'}$ and $v_{j_0}\ne0$. Subtracting the zero-risk identities of $i$ and $i'$ at an arbitrary item $j$ gives $(\hat u_i-\hat u_{i'})\,\hat v_j=(u_i-u_{i'})\,v_j$. At $j_0$ the right-hand side is nonzero, so $\hat u_i\ne\hat u_{i'}$; setting $c=(\hat u_i-\hat u_{i'})/(u_i-u_{i'})\ne0$ yields $\hat v_j=v_j/c$ for every $j$. Zero risk at a pair $(k,j)$ then reads $\hat q_j=q_j+(u_k-\hat u_k/c)\,v_j$. Applied at $j_0$, it forces $u_k-\hat u_k/c=(\hat q_{j_0}-q_{j_0})/v_{j_0}$, a constant $\gamma$ independent of $k$; hence $\hat u_k=c\,(u_k-\gamma)$ for every agent and $\hat q_j=q_j+\gamma\,v_j=U(\gamma,j)$ for every item. Conversely, any $(\gamma,c)$ reproduces every rating, since $\hat q_j+\hat u_i\hat v_j=q_j+\gamma v_j+(u_i-\gamma)v_j=r_{ij}$.
\end{proof}

\thmZRAnchored*

\begin{proof}
Let $f$ be zero-risk and $E$ an instance. The output $f(R(E))$ is the ranking by $\hat q$ of some model in $\Theta(R(E))$, and by \cref{prop:zerorisk} that model is $(c(u-\gamma),\,q+\gamma v,\,v/c)$ for some $\gamma$ and $c\ne0$, with $\hat q=U(\gamma,\cdot)$. So $f(R(E))=\pi_\gamma(E)$, and $f$ is anchored at $\gamma$ on $E$. Conversely, let $f$ be anchored at $\gamma$ on $E$. Then $f(R(E))=\pi_\gamma(E)$ is the ranking by $U(\gamma,\cdot)$, which by \cref{prop:zerorisk} is the reconstructed quality $\hat q$ of every zero-risk model $(c(u-\gamma),\,q+\gamma v,\,v/c)$, $c\ne0$. So the output is the ranking by $\hat q$ of a zero-risk model, and $f$ is zero-risk.
\end{proof}

\lemImplementable*

\begin{proof}
Utility-equivalent instances have the same report matrix, so a mechanism outputs the same ranking on both. If some mechanism $f$ is $a$-anchored, then on utility-equivalent $E$ and $E'$ the common output $f(R(E))$ equals both $\pi_{a(u)}(E)$ and $\pi_{a(u')}(E')$, so the two oracle rankings agree and $a$ is identifiable. Conversely, let $a$ be identifiable. For a report matrix $R$ generated by some instance, define $f(R)$ as $\pi_{a(u')}(E')$ for any instance $E'=(u',q',v')$ with $R(E')=R$, and arbitrarily on other matrices. Instances with the same report matrix are utility-equivalent, so by identifiability the choice does not matter, and $f(R(E))=\pi_{a(u)}(E)$ on every instance. The instances generating $R$ are its zero-risk models, so $f$ ranks any zero-risk model $(\hat u,\hat q,\hat v)$ of $R$ by $\hat q_j+a(\hat u)\,\hat v_j$.
\end{proof}

\propIdentifiable*

\begin{proof}
(a) On the instance $E_{\gamma,c}$ the neutral type is $\gamma$ of $E$, so $\pi_0(E_{\gamma,c})=\pi_\gamma(E)$ ranks by $U(\gamma,\cdot)$. For items $j,j'$ with $v_j\ne v_{j'}$, $U(\gamma,j)-U(\gamma,j')=(q_j-q_{j'})+\gamma(v_j-v_{j'})$ takes both signs as $\gamma$ ranges over $\R$, so two instances of the family order the pair oppositely. Choosing $\gamma$ with the difference strictly positive in one instance and strictly negative in the other, the two instances order $j$ and $j'$ strictly oppositely by quality, so a mechanism, which gives one output on their common report matrix, attains OQ on at most one of them.

(b) On $E_{\gamma,c}$ the statistic is $a(c(u-\gamma))$ and the oracle ranks by $q_j+\gamma v_j+a(c(u-\gamma))\,v_j/c$. If $a(c(u-\gamma))=c\,(a(u)-\gamma)$, this equals $q_j+a(u)v_j=U(a(u),j)$ on the whole family, so $a$ is identifiable. Conversely, suppose $\gamma+a(c(u-\gamma))/c\ne a(u)$ for some nondegenerate $u$, some $\gamma$ and some $c\ne0$. The oracle ranks $E$ by $U(a(u),\cdot)$ and $E_{\gamma,c}$ by $U(\gamma',\cdot)$ with $\gamma'\ne a(u)$; take an instance with these agents and two items whose crossing $(q_{j'}-q_j)/(v_j-v_{j'})$ lies strictly between $\gamma'$ and $a(u)$, and the two order the pair oppositely. The mean commutes with $u\mapsto cu+b$; for odd $n$ so does the median, since a decreasing relabeling reverses the order of the reports and fixes the middle one. A constant fails at $b\ne0$. The $k$-th order statistic becomes the $(n{+}1{-}k)$-th under $c<0$, so it fails unless $k=(n{+}1)/2$.
\end{proof}

\thmMeta*

\begin{proof}
By \cref{prop:zerorisk}, $\hat q=q+\gamma v$, $\hat u=c\,(u-\gamma)$ and $\hat v=v/c$; by \cref{prop:recoverable}(b), $a(\hat u)=c\,(a(u)-\gamma)$; so $\hat q_j+a(\hat u)\hat v_j=q_j+\gamma v_j+(a(u)-\gamma)v_j=U(a(u),j)$, and \cref{prop:dictionary} gives the objective.
\end{proof}

\subsection{General forms}
\label{app:general}

On the general class there are no parameters to fit, and the condition that generalizes zero risk is stated on the output.

\begin{definition}[Compatible mechanism]
\label{def:compatible}
A mechanism is \emph{compatible} with a class $\Hc\subseteq\Cc$ if, for every $E\in\Hc$, its output on $R(E)$ is the quality ranking, or its top $k$, of some instance $E'\in\Hc$ with $R(E')=R(E)$.
\end{definition}

In the linear model a fit generates the ratings exactly when its risk is zero, so compatible and zero-risk coincide. The following statement is the general form of \cref{thm:zr-anchored}.

\begin{proposition}[Compatible and anchored mechanisms]
\label{prop:compatible-anchored}
Let $\Hc\subseteq\Cc$ be closed under designation.
\begin{enumerate}[nosep,label=(\roman*)]
\item A mechanism anchored at some type on every instance of $\Hc$ is compatible with $\Hc$.
\item Every mechanism compatible with $\Hc$ is anchored on every instance of $\Hc$ if and only if instances of $\Hc$ with the same reports have the same set of type rankings, $R(E)=R(E')\Rightarrow\{\pi_t(E):t\in\Tc\}=\{\pi_t(E'):t\in\Tc\}$.
\item The linear model satisfies the condition of (ii) at every report matrix in which two agents rate some item differently.
\item The class $\Cc$ does not, even with monotone differences.
\end{enumerate}
\end{proposition}

\begin{proof}
(i) If the output on $R(E)$ is $\pi_t(E)$, it is the quality ranking of the designation $E_t$, which lies in $\Hc$ and generates $R(E)$.

(ii) Suppose the condition holds and $f$ is compatible. On $E$ the output is the quality ranking of some $E'$ with $R(E')=R(E)$, which by alignability is $\pi_{t'}(E')$ for a neutral type $t'$ of $E'$, hence equals $\pi_t(E)$ for some $t$ by the condition. Suppose the condition fails: $R(E)=R(E')$ and some ranking $\rho=\pi_{t'}(E')$ is held by no type of $E$. The mechanism that outputs $\rho$ on this matrix, elsewhere the quality ranking of any instance generating the reports, and anything on matrices no instance generates, is compatible, since $\rho$ is the quality ranking of $E'_{t'}$, and it is not anchored on $E$.

(iii) By \cref{prop:zerorisk}, two linear instances with the same reports have utilities $U'(\varphi(t),j)=U(t,j)$ for the affine bijection $\varphi(t)=c\,(t-\gamma)$, so $\pi_{\varphi(t)}(E')=\pi_t(E)$ for every $t$.

(iv) Take $\Tc=[0,1]$, two agents at $0$ and $1$, and items $A,B,C$ with $U(t,A)=3-2t$ and $U(t,C)=1+2t$ in both instances. In $E$ let $U(t,B)$ be the piecewise linear function through $(0,2)$, $(\tfrac14,2.5)$, $(\tfrac34,2.5)$, $(1,2)$; in $E'$ let it pass through $(0,2)$, $(\tfrac14,1.5)$, $(\tfrac34,1.5)$, $(1,2)$. Both instances report the rows $(3,2,1)$ and $(1,2,3)$. In $E$ the differences $A-B$, $B-C$ and $A-C$ are each nonincreasing with one zero, at $\tfrac14$, $\tfrac34$ and $\tfrac12$, so the types of $E$ rank $ABC$, $BAC$, $BCA$, $CBA$ in turn. In $E'$ the zeros of $A-B$ and $B-C$ are exchanged and the types rank $ABC$, $ACB$, $CAB$, $CBA$. Both instances satisfy strict crossing and have monotone differences, and any row may be designated as quality. A mechanism that outputs $ACB$ on these reports is compatible, by (ii), and is not anchored when $E$ is the true instance.
\end{proof}

\begin{proposition}[Zero risk is undominated]
\label{prop:undominated}
Restrict to linear instances in which two agents rate some item differently and no two items tie in quality. No mechanism attains OQ on a strictly larger set of instances than $f$ if and only if, on every report matrix $R(E)$, $f$ outputs the quality ranking of a zero-risk model of $R(E)$ in which no two items tie in quality.
\end{proposition}

\begin{proof}
Write $S_f$ for the set of instances on which $f$ attains OQ; without ties, $f$ attains OQ on $E$ exactly when $f(R(E))$ is the quality ranking of $E$. Suppose $f$ has the stated property and $S_g\supsetneq S_f$. Take $E\in S_g\setminus S_f$ and $R=R(E)$. By hypothesis $f(R)$ is the quality ranking of some zero-risk model of $R$ without quality ties, which by \cref{prop:zerorisk} has the quality of $E_\gamma=(u-\gamma,\,q+\gamma v,\,v)$ for some $\gamma$; so $E_\gamma$ is in the domain, $R(E_\gamma)=R$, and $E_\gamma\in S_f\subseteq S_g$. Then $g(R)$ is the quality ranking of $E_\gamma$, so $g(R)=f(R)$ and $g$ attains OQ on $E$ exactly when $f$ does, a contradiction. Suppose that on some $R=R(E)$ the output is the quality ranking of no zero-risk model of $R$ without quality ties. Every instance of the domain generating $R$ has the quality of some $E_\gamma$ by \cref{prop:zerorisk}, with no ties, so $f$ attains OQ on none of them. Let $g$ agree with $f$ except on $R$, where it outputs the quality ranking of $E$; then $S_g\supseteq S_f\cup\{E\}$.
\end{proof}

On the general class an anchor is a map $\alpha$ from instances to types, such as the median of the agents or the neutral type, and it is \emph{identifiable} on $\Hc$ if $R(E)=R(E')$ implies $\pi_{\alpha(E)}(E)=\pi_{\alpha(E')}(E')$ for $E,E'\in\Hc$, as in \cref{def:recoverable}. The neutral anchor is not identifiable on any class closed under designation in which two types order some pair strictly oppositely: if $t$ reverses a pair relative to the neutral type $t_0$ of $E$, then $E$ and its designation $E_t$ have the same reports (\cref{prop:closure}) and order the pair oppositely by quality, so no mechanism attains OQ on both. The median is identifiable, and the following statements say what else is.

\begin{lemma}[Identifiable anchor means implementable mechanism, general form]
\label{lem:implementable-general}
Let $\Hc\subseteq\Cc$ and let $\alpha$ be an anchor. Then $\alpha$ is identifiable on $\Hc$ if and only if some mechanism is anchored at $\alpha(E)$ on every $E\in\Hc$.
\end{lemma}

\begin{proof}
Instances with the same report matrix give a mechanism the same input. If $f$ is anchored at $\alpha(E)$ on every $E\in\Hc$, then for $E,E'\in\Hc$ with $R(E)=R(E')$ the common output equals both $\pi_{\alpha(E)}(E)$ and $\pi_{\alpha(E')}(E')$, so $\alpha$ is identifiable. Conversely, let $\alpha$ be identifiable. For a report matrix $R$ generated by some instance of $\Hc$, define $f(R)$ as $\pi_{\alpha(E')}(E')$, or its top $k$, for any $E'\in\Hc$ with $R(E')=R$, and arbitrarily on other matrices. By identifiability the choice of $E'$ does not matter, so $f(R(E))=\pi_{\alpha(E)}(E)$ on every $E\in\Hc$.
\end{proof}

The mechanism of the proof is re-anchoring in general form: find any instance of the class that reproduces the reports and rank from the anchor computed in that instance. The next lemma computes it from the reports for the median and the mean.

\begin{lemma}[The median and mean anchors are identifiable]
\label{lem:implementable}
Let $R$ be a report matrix with $n$ rows, $n$ odd. (i) If an admitted instance generates $R$, every such instance gives its median type the same ranking, whose sign on each pair $j,j'$ is the median of the $n$ signs of $r_{ij}-r_{ij'}$. Hence the median oracle is implementable among admitted instances. (ii) If a cardinal-linear instance generates $R$, the column averages of $R$ are the mean type's utility row. Hence the mean oracle is implementable among cardinal-linear instances.
\end{lemma}

\begin{proof}
(i) Let $E$ be an admitted instance generating $R$: listing its agents' types in the order of $\Tc$ as $t_1\le\dots\le t_n$ and renumbering the rows accordingly, $r_{ij}=U(t_i,j)$. Fix items $j,j'$ and write $g_i=r_{ij}-r_{ij'}=U(t_i,j)-U(t_i,j')$. If the two items have identical utility profiles, every $g_i$ is zero; otherwise strict crossing makes the signs of $t\mapsto U(t,j)-U(t,j')$ monotone along $\mathcal{T}$, so the sequence $(\operatorname{sgn}g_1,\dots, \operatorname{sgn}g_n)$ is monotone, duplicate types included. A monotone sequence is a sorted arrangement of its values, so its middle element is the median of the multiset $\{\operatorname{sgn}(r_{ij}-r_{ij'})\}_{i}$, a quantity computed from $R$ alone. The median type of $E$ is $t_{(n+1)/2}$, and its sign on the pair is that middle element. Hence every admitted instance generating $R$ gives its median type the same sign on every pair; the signs are one utility row's, so they induce a ranking, and all such instances induce the same one: the median-anchored ranking is identifiable at $R$. The mechanism that outputs the ranking whose pair signs are the medians of the report signs is therefore well defined from the reports, and coincides with the median-anchored mechanism on every admitted instance. Strict crossing is not dispensable (\cref{rem:strict}). (ii) By cardinal linearity, $\frac1n\sum_i r_{ij}=\frac1n\sum_i U(u_i,j)=U(\bar u,j)$, so the column averages are the mean type's row and their ranking is the mean-anchored ranking.
\end{proof}

\begin{proposition}[Only the agents' own rankings are identifiable]
\label{prop:raters-only}
Let $\Hc$ be $\Cc$ or its subclass with monotone differences, and let $\alpha$ be identifiable on $\Hc$. Then on every $E\in\Hc$ in which no agent is indifferent between two items, $\pi_{\alpha(E)}(E)$ is the ranking of one of the agents.
\end{proposition}

\begin{proof}
Let $E=(A,X,U,q)\in\Hc$ have no agent indifferent between two items, with agents $u_{(1)}\le\dots\le u_{(n)}$. For $t\in\Tc$ let $\rho(t)$ be the largest agent type at or below $t$, and $\rho(t)=u_{(1)}$ when there is none. Let $E^s=(A,X,U^s,q^s)$ with $U^s(t,\cdot)=U(\rho(t),\cdot)$ and $q^s=U(u_{(1)},\cdot)$. Then $U^s(u_i,\cdot)=U(u_i,\cdot)$, so $R(E^s)=R(E)$. Since $\rho$ is nondecreasing, each difference $g^s=g\circ\rho$ runs through the values of $g$ at the agents in order, with repeats: it never vanishes, its signs are monotone, and it is monotone whenever $g$ is. So $E^s\in\Hc$. Identifiability gives $\pi_{\alpha(E)}(E)=\pi_{\alpha(E^s)}(E^s)$, and every type of $E^s$ ranks as the agent $\rho(\alpha(E^s))$ does.
\end{proof}

The linear form is what makes positions between the agents available: \cref{prop:recoverable}(b) admits the mean, which \cref{prop:raters-only} excludes on the general class.

\subsection{Mechanisms anchored by direct computation}
\label{app:anchored:aggregates}

\begin{proposition}[Per-item aggregates are anchored]
\label{prop:aggregates}
In the LFUM, under truthful complete reports: (i) a rule that scores item $j$ by an affine combination of its ratings, $\sum_i\lambda_i r_{ij}$ with $\sum_i\lambda_i=1$ and weights fixed across items, is anchored at $\gamma=\sum_i\lambda_i u_i$; (ii) for odd $n$, the per-item median is anchored at the median type $\tilde u$; (iii) conversely, provided two agents' types differ, every $\gamma\in\R$ arises as in (i).
\end{proposition}

\begin{proof}
(i) $\sum_i\lambda_i r_{ij}=\sum_i\lambda_i(q_j+u_iv_j)=q_j+\big(\sum_i\lambda_i u_i\big)v_j=U(\gamma,j)$. (ii) Per item, $u\mapsto q_j+uv_j$ is monotone in $u$, increasing, decreasing, or constant, and for odd $n$ a monotone map preserves the middle element, so $\med_i r_{ij}=q_j+\tilde u\,v_j=U(\tilde u,j)$. (iii) Any $\gamma$ is an affine combination of two distinct types.
\end{proof}

Not every per-item statistic qualifies: the per-item maximum tracks $\max_i u_i$ on items with $v_j>0$ but $\min_i u_i$ on items with $v_j<0$, so no single anchor reproduces it, and the same failure affects every quantile except the median.

\begin{remark}[Even $n$]
\label{rem:even-n}
For even $n$ the agents have two middle types, $u_{(n/2)}$ and $u_{(n/2+1)}$, writing $u_{(k)}$ for the $k$-th smallest. Either one is a generalized median in Moulin's sense \citep{moulinStrategyproofnessSinglePeakedness1980}, hence strategyproof in the sense of \cref{sec:misreport}. The Condorcet claim of \cref{prop:dictionary} weakens to weak Condorcet consistency: the favorite of the agent at $u_{(n/2)}$ beats or ties every other item, by one-sided agreement. \Cref{thm:meta} needs one more input, the orientation of the fitted axis. Under \cref{prop:zerorisk} with $c<0$ the fitted order reverses, $\hat u_{(k)}=c\,(u_{(n+1-k)}-\gamma)$, so a fixed order statistic of $\hat u$ is the mirror-image statistic of $u$. The central statistic $k=(n+1)/2$ is its own mirror image, so odd $n$ needs no sign condition in the proof of \cref{thm:meta}. With $n$ even, re-anchoring at $\hat u_{(n/2)}$ anchors at $u_{(n/2)}$ when $c>0$ and at $u_{(n/2+1)}$ when $c<0$. The ratings do not determine the sign of $c$, since the reflection $(\hat u,\hat v)\mapsto(-\hat u,-\hat v)$ of any zero-risk fit is a zero-risk fit; fixing the orientation takes information beyond the ratings. The midpoint of the two middle types is its own mirror image, so re-anchoring at it needs no orientation, but it is not a generalized median and is manipulable; for even $n$ identifiability and strategyproofness come apart.
\end{remark}

\begin{remark}[Modified factorizations]
\label{rem:qsmf}
The argument covers a functional form other than the LFUM's whenever it admits a rating-preserving shift of the neutral position. Quality-sensitive matrix factorization \citep{goyalQualitySensitiveMatrix2026} scales each rater's response to quality by a sensitivity $\rho_i\ge0$, predicting $\rho_i\hat q_j+\hat u_i\hat v_j$ up to intercepts. The shift $\hat u_i\mapsto\hat u_i-g\rho_i$, $\hat q_j\mapsto\hat q_j+g\hat v_j$ preserves every predicted rating for every $g\in\R$, so its quality is determined only up to an anchor. Its $L_2$ penalties select one, a shrunk sensitivity-weighted combination of the reported types (\cref{app:fitting:qsmf}). Re-anchoring at the mean (\cref{thm:meta}) applies to its fit, since the shift moves the mean fitted type by $g$ times the mean sensitivity, which the normalization sets to one; re-anchoring at the median does not, since the shift moves raters by different amounts.
\end{remark}

\subsection{Quality-sensitive factorization: gauge and anchor}
\label{app:fitting:qsmf}
Quality-sensitive matrix factorization \citep{goyalQualitySensitiveMatrix2026} predicts $\hat r_{ij}=\mu+\alpha_i+\rho_i\hat q_j+\hat u_i\hat v_j$ with $\rho_i\ge0$, and minimizes squared error plus $L_2$ penalties, among them $\lambda_u\sum_i\hat u_i^2$ and $\lambda_q\sum_j\hat q_j^2$, with $\rho$ penalized toward one and normalized to mean one after the fit. For every $g\in\R$ the map $\hat u_i\mapsto\hat u_i-g\rho_i$, $\hat q_j\mapsto\hat q_j+g\hat v_j$ leaves every $\hat r_{ij}$ unchanged, since $\rho_i(\hat q_j+g\hat v_j)+(\hat u_i-g\rho_i)\hat v_j=\rho_i\hat q_j+\hat u_i\hat v_j$, and leaves $\rho$, the intercepts, and the sign constraint unchanged as well. Along this orbit only two penalty terms vary, $\lambda_u\sum_i(\hat u_i-g\rho_i)^2+\lambda_q\sum_j(\hat q_j+g\hat v_j)^2$, whose minimizer is
\[
  g^\ast=\frac{\lambda_u\sum_i\rho_i\hat u_i-\lambda_q\sum_j\hat v_j\hat q_j}{\lambda_u\sum_i\rho_i^2+\lambda_q\sum_j\hat v_j^2}.
\]
In the regime analyzed by \citet{paper1}, where the regularized solution converges to the minimum-penalty point of the zero-risk orbit and item quality is uncorrelated with item leaning \citep{paper1}, the second term of the numerator vanishes at the true parameters, and at their scale
\[
  g^\ast = s\,\frac{\sum_i\rho_iu_i}{\sum_i\rho_i^2},\qquad s=\frac{\lambda_u\sum_i\rho_i^2}{\lambda_u\sum_i\rho_i^2+\lambda_q\sum_j v_j^2}\in(0,1),
\]
which has the form $s\,\bar u$ of \citet{paper1} when $\rho\equiv1$. The penalties also select the scale, through the rescalings $(\rho,\hat q)\mapsto(c\rho,\hat q/c)$ and $(\hat u,\hat v)\mapsto(c\hat u,\hat v/c)$, and their shrinkage factor accounts for both; in the running example the shift alone gives $0.57$ and the joint optimum $0.49$ (\cref{app:running}).

\subsection{Anchor-invariant penalties under noise}
\label{app:fitting:invariant}

A regularized fit minimizes $\ell(P(\theta),R)+\Omega(\theta)$, where $\ell$ depends on $\theta=(\hat u,\hat q,\hat v)$ only through the predicted matrix $P(\theta)$ and $\Omega$ is the penalty. For $\gamma\in\R$ write $\theta_\gamma=(\hat u-\gamma,\,\hat q+\gamma\hat v,\,\hat v)$, the shift of \cref{prop:zerorisk}, which has $P(\theta_\gamma)=P(\theta)$. We call $\Omega$ \emph{anchor-invariant} if $\Omega(\theta_\gamma)=\Omega(\theta)$ for every $\theta$ and $\gamma$. An example is $\lambda_u\sum_i(\hat u_i-\bar{\hat u})^2+\lambda_v\sum_j\hat v_j^2$, which penalizes the types about their own mean and leaves $\hat q$ unpenalized.

\begin{proposition}[Re-anchoring a regularized fit]
\label{prop:invariant}
Let $\Omega$ be anchor-invariant and let $\theta$ minimize $\ell(P(\theta),R)+\Omega(\theta)$. Then $\theta_\gamma$ is a minimizer with the same predictions for every $\gamma\in\R$. If $a$ is the mean or the median, the re-anchored quality $\hat q_j+a(\hat u)\,\hat v_j$ is the quality of the minimizer $\theta_{a(\hat u)}$, and it is the same for every minimizer $\theta_\gamma$ of this family.
\end{proposition}

\begin{proof}
The shift changes neither $P$ nor $\Omega$, and hence it changes neither term of the objective. For the second claim, $a(\hat u-\gamma)=a(\hat u)-\gamma$ gives $(\hat q_j+\gamma\hat v_j)+a(\hat u-\gamma)\,\hat v_j=\hat q_j+a(\hat u)\,\hat v_j$.
\end{proof}

The proposition concerns the fitted parameters under any loss and any noise, and it extends the re-anchoring step of \cref{thm:meta} from zero-risk models to regularized fits. The ordinary penalty $\lambda_u\sum_i\hat u_i^2+\lambda_q\sum_j\hat q_j^2$ is not anchor-invariant. Along the shift it has a single minimizer, which is the anchor the regularization selects \citep{paper1}, and a fit moved away from it is no longer a minimizer. In our simulations a constraint that holds the median of the types at zero under the ordinary penalty does not repair this, because the optimum misfits the row of the one rater at the median while the penalty pulls the others toward its own anchor. Repeating the experiments of \cref{fig:anchoring,fig:extremization} with the anchor-invariant penalty and the anchor set after the fit gives the same curves within sampling error.

\subsection{Stochastic reports}
\label{app:noise}

The body takes each report to be the agent's utility. Here a report is a random variable whose law depends on the utility. The ordinal results of the paper hold on the expected reports as stated, and the cardinal ones hold when the report model is known. Additive noise, a Bernoulli coin and the coded scale of Community Notes are instances.

\begin{definition}[Report kernel]
\label{def:kernel}
A \emph{report kernel} $\kappa$ assigns to each $x\in\R$ a probability distribution $\kappa(\cdot\mid x)$ on $\R$ with finite mean. Its \emph{mean function} is $\phi(x)=\int r\,\kappa(dr\mid x)$, and $\kappa$ is \emph{monotone} if $\phi$ is strictly increasing. A \emph{$\kappa$-observation} of an instance $E$ with agents $u$ is a random matrix $R$ with independent entries $r_{ij}\sim\kappa(\cdot\mid U(u_i,j))$. The \emph{population report matrix} of $E$ is $M(E)=\mathbb E\,R$, with entries $\phi(U(u_i,j))$, that is, $M(E)=\phi(R(E))$ entrywise.
\end{definition}

Under a kernel a mechanism $f$ receives one draw, a $\kappa$-observation $R$. Population statements evaluate $f$ at the expected input $M(E)$, and $f$ is \emph{anchored at $t$ on $E$ in population} if $f(M(E))=\pi_t(E)$. Sample statements concern $f(R)$ and are stated with high probability.

Three kernels recur. Under \emph{additive noise}, $r=x+\epsilon$ with $\mathbb E\,\epsilon=0$, and $\phi(x)=x$. Under a \emph{Bernoulli coin}, $r\in\{0,1\}$ with $P(r=1\mid x)=\mathbb E\,\sigma(x+\epsilon)$ for the logistic $\sigma$. Under a \emph{cut code} with cuts $c_1<\dots<c_K$, $r$ is the fraction of cuts below $x+\epsilon$ for a noise $\epsilon$ with positive density; the code $0,\tfrac12,1$ of Community Notes is $K=2$. The coded kernel is monotone because of the noise. A code of the exact utility gives two types in one cell the same report, and its $\phi$ is a step.

For a strictly increasing $\phi$ write $E^\phi$ for the instance with the same agents and items, utility $\phi\circ U$, and the neutral type of $E$ designated neutral, whose quality is then $\phi\circ q$. Only the utility is transformed.

\begin{lemma}[Monotone links preserve the ordinal structure]
\label{lem:link}
Let $\phi:\R\to\R$ be strictly increasing and $E=(A,X,U,q)$ an instance.
\begin{enumerate}[label=(\roman*),nosep]
\item $E^\phi$ is an anchored utility model if and only if $E$ is; the same holds for single crossing and for two items having distinct utility profiles.
\item $\pi_t(E^\phi)=\pi_t(E)$ for every type $t$.
\item If $E$ is cardinal-linear with some $v_j\ne0$, then $E^\phi$ is cardinal-linear if and only if $\phi$ is affine.
\item If $\phi$ is the mean function of a monotone kernel $\kappa$ and $E$ is an anchored utility model, then $M(E)=R(E^\phi)$ with $E^\phi$ an anchored utility model. A mechanism whose output on $M(E)$ is $\pi_t(E^\phi)$ is therefore anchored at $t$ on $E$, and the following hold on $M(E)$ with their existing proofs: \cref{prop:closure,prop:count,lem:onesided}; \cref{prop:dictionary-general} for OQ and CC; \cref{prop:compatible-anchored}; \cref{lem:implementable-general,prop:raters-only}; \cref{lem:implementable}(i); \cref{thm:median-gsp}; and Steps 1 and 2 of the proof of \cref{thm:sp-quantile}.
\end{enumerate}
\end{lemma}

\begin{proof}
We have $\operatorname{sgn}(\phi(a)-\phi(b))=\operatorname{sgn}(a-b)$ for all $a,b$. (i) For alignability, $\phi(U(t_0,j))=\phi(q_j)$ for all $j$ if and only if $U(t_0,j)=q_j$ for all $j$. Strict and single crossing are conditions on the zeros and the sign sequence of $g(t)=U(t,j)-U(t,j')$, and $g^\phi(t)=\phi(U(t,j))-\phi(U(t,j'))$ has the sign of $g(t)$ at every $t$. Distinct profiles are preserved by injectivity. (ii) The map $\phi$ preserves every strict comparison and every tie in $U(t,\cdot)$, and the same priority order breaks the ties. (iii) If $\phi$ is affine, so is $\phi\circ U(\cdot,j)$. If $E^\phi$ is cardinal-linear and $v_j\ne0$, then $t\mapsto\phi(q_j+tv_j)$ is affine and $t\mapsto q_j+tv_j$ is an affine bijection of $\R$, which makes $\phi$ affine. (iv) $M(E)=R(E^\phi)$ by definition, and (i), (ii) give the rest for every statement whose hypotheses are alignability and single or strict crossing and whose proof works on type orders and rankings. These are \cref{prop:closure,prop:count,lem:onesided}, \cref{prop:dictionary-general} (OQ by alignability, CC by strict crossing and counts of $U(u_i,j)\ge U(u_i,j')$, which $\phi$ preserves), \cref{lem:implementable}(i) (the sign medians of $M(E)$ are those of $R(E)$), and Steps 1 and 2 of \cref{thm:sp-quantile} (\cref{lem:single-peaked} and Moulin's characterization). \Cref{prop:compatible-anchored,lem:implementable-general,prop:raters-only} are statements about $f\circ\phi$ on $R(E)$ by the convention above, and $M(E)=M(E')$ if and only if $R(E)=R(E')$ by injectivity. \Cref{thm:median-gsp} uses the anchor and \cref{lem:ties} on $E$, whose utilities and payoffs are unchanged.
\end{proof}

Monotone differences of the utility need not transfer to $E^\phi$. They enter the paper only through the agents' payoffs, which are utilities of $E$, and \cref{thm:participation-incentive} therefore holds for the median anchor as well.

The cardinal statements do not transfer. Take types $(0,1,5)$, qualities $(0,1.5)$ and leanings $(1,0)$. The mean type $2$ ranks the first item above the second and the median type $1$ the other way. Under $\phi(x)=x$ for $x\le1$ and $\phi(x)=1+(x-1)/100$ above, $M(E)$ has columns $(0,1,1.04)$ and $(1.005,1.005,1.005)$, the exact reports of the linear instance with types $(0,1,1.04)$, qualities $(0,1.005)$ and leanings $(1,0)$, whose mean type $0.68$ puts the second item first. The median is defined by the order of the types, which every monotone kernel preserves, whereas the mean is defined by their scale, which the reports carry only through $\phi$. The mean anchor, the SW entry of \cref{prop:dictionary} and the mean case of \cref{thm:participation-incentive} need $\phi$ to be affine or known; when it is known, \cref{prop:minrisk} recovers the scale.

On the general class $\Cc$, which is closed under strictly increasing transforms of the utility by \cref{lem:link}(i), \cref{def:compatible} applies to $M(E)$ as it stands. The median anchor is then identifiable from the sign medians of $M(E)$ without knowledge of $\phi$, whereas the column averages of $M(E)$ equal $U(\bar u,\cdot)$ only for affine $\phi$, and the mean anchor needs the link. On the linear family, a nonaffine $\phi$ takes $M(E)$ outside the family except in degenerate cases; the condition is therefore stated on the fit.

A fit chooses a model by minimizing a loss. A loss $\ell(p,r)$ is \emph{strictly proper for the mean} on the kernel's family if for every law $Q$ in it, $\mathbb E_{r\sim Q}\,\ell(p,r)$ is finite for every $p$ in the range of $\phi$ and uniquely minimized at $p=\mathbb E_Q\,r$. Squared loss has this property under every kernel with finite second moment, and log loss has it on $(0,1)$. A model $\theta$ of the linear family has index $\eta(\theta)=\mathbf 1\hat q^\top+\hat u\hat v^\top$ and predicts the mean report $\phi(\eta(\theta))$; an instance $E'$ of a class $\Hc$ has index $R(E')$. The \emph{population risk} of an index $\eta$ under a $\kappa$-observation of $E$ is $L_E(\eta)=\sum_{ij}\mathbb E\,\ell(\phi(\eta_{ij}),r_{ij})$, and the \emph{sample risk} against a realized $R$ is $\ell_R(\eta)=\sum_{ij}\ell(\phi(\eta_{ij}),r_{ij})$. A fit is \emph{$\kappa$-compatible} with $\Hc$ if its population minimizers are exactly the instances $E'\in\Hc$ with $R(E')=R(E)$, which over the linear family are the zero-risk models $\Theta(R(E))$. This is the kernel form of zero risk (\cref{def:fit}) and the condition under which \cref{thm:zr-anchored} applies.

\begin{proposition}[Matched fits]
\label{prop:minrisk}
Let $\kappa$ be monotone with mean function $\phi$, let $\ell$ be strictly proper for the mean on its family, and let $E$ be an instance of a class $\Hc\subseteq\Cc$ or a linear instance.
\begin{enumerate}[label=(\roman*),nosep]
\item The minimizers of $L_E$ over $\Hc$ are exactly the $E'\in\Hc$ with $R(E')=R(E)$, and over the linear family exactly the zero-risk models $\Theta(R(E))$ of \cref{prop:zerorisk}. The fit is $\kappa$-compatible.
\item A mechanism that ranks by the fitted quality of a minimizer of $L_E$ over the linear family is anchored at some type of $E$ on $E$, and \cref{thm:zr-anchored,thm:meta} hold for it with the minimizers of $L_E$ in place of $\Theta(R(E))$.
\item If $\ell_R$ has a unique minimizing index $\hat\eta$ over the linear family, the minimizing models are $\Theta(\hat\eta)$. If two rows of $\hat\eta$ differ on some column, $\Theta(\hat\eta)$ is the family of \cref{prop:zerorisk} for an instance $E^\ast$ with $R(E^\ast)=\hat\eta$, and the ranking by fitted quality is anchored at a type of $E^\ast$.
\item Let $n$ be odd and $w$ a report profile (\cref{def:spoof}), under which agent $i$ draws its row from $\kappa(\cdot\mid U(w_i,\cdot))$. A mechanism that ranks by the quality of a minimizer of $L_{E_w}$ over the linear family, re-anchored at the median of its types, is anchored at $\med(w)$ on $E$, and \cref{thm:median-gsp} holds for it as stated.
\end{enumerate}
\end{proposition}

\begin{proof}
(i) Fix $(i,j)$. By strict propriety the term of $L_E$ at $(i,j)$ is finite and uniquely minimized at $\phi(\eta_{ij})=\phi(U(u_i,j))$, that is, at $\eta_{ij}=U(u_i,j)$ by injectivity. Hence $L_E$ is minimized exactly at the index $R(E)$, which the class contains since $E$ does, and the minimizers are the members with that index; over the linear family these are the models with zero risk against $R(E)$. (ii) By \cref{prop:zerorisk} the fitted quality of a member of $\Theta(R(E))$ is $U(\gamma,\cdot)$ for some $\gamma$, and the proofs of \cref{thm:zr-anchored,thm:meta} use $\Theta(R(E))$ only through that parametrization. (iii) $\ell_R$ depends on $\theta$ only through $\eta(\theta)$, and $\theta$ therefore minimizes it if and only if $\eta(\theta)=\hat\eta$, which is zero risk against $\hat\eta$; the rest is \cref{prop:zerorisk} applied to $\hat\eta$. (iv) The reported matrix is a $\kappa$-observation of $E_w$. By (i) the minimizers are $\Theta(R(E_w))$, with types $c\,(w-\gamma)$, and re-anchoring at their median gives the quality $U(\med(w),\cdot)$ by \cref{thm:meta}, since $E_w$ shares $q$ and $v$ with $E$. This is the median-anchored mechanism with reported types $w$, and the proof of \cref{thm:median-gsp} uses only that anchor and \cref{lem:ties} on $E$.
\end{proof}

Exact reports are the point-mass kernel and additive noise has $\phi(x)=x$. For both, squared loss is matched, part (i) gives the zero-risk family, and part (iii) is the minimum-risk statement for noisy ratings. Log loss on a coin and the ordered-probit likelihood on a cut code are the same proposition with another link, where matched means that the likelihood's cuts and noise law are the kernel's. Part (iv) is the form \cref{lem:spoof-only} takes under a kernel. A spoofed matrix is a $\kappa$-observation of the reported instance, exactly in law, which makes a spoof the honest report of another type under every test and adds no estimation error.

Part (iii) anchors at a type of the fitted instance $E^\ast$, which coincides with $E$ up to the transformations of \cref{prop:zerorisk} in the population only. For squared loss and the identity link, the distance between the two is the estimation question of \citet{paper1}. Neither paper gives a rate for a nonaffine link, the case of the deployed system's coded input, and a penalized fit at fixed weight $\lambda$ has its population minimizer at a distance of order $\lambda$ from the zero-risk family. On the general class we make no sample statement, since the sign-median mechanism on one observation is not consistent.

\begin{proposition}[Spoofing under stochastic reports, in sample]
\label{prop:spoof-kernel}
Let $n$ be odd, $\kappa$ monotone, $E=(u,q,v)$ an instance, and let the agents outside the deviating set report truthfully. Let $f$ be a mechanism and suppose there are $\rho\ge0$ and $p\in[0,1]$ such that, for every such report profile $w$, the output of $f$ on a $\kappa$-observation of $E_w$ is $\pi_\gamma(E)$ for some $\gamma$ with $|\gamma-\med(w)|\le\rho$, with probability at least $1-p$. Suppose no two items cross within $\rho$ of the truthful median $\med(u)$, and let $D$ be the largest difference in utility between two selections for any agent. Then no agent raises its expected utility by more than $pD$ by spoofing, and in every coalition some member's expected gain is at most $pD$.
\end{proposition}

\begin{proof}
Fix an agent $i$ and write $V_i$ for its utility of the selection at an anchor. With probability at least $1-p$ the truthful output is $S(\med(u))$, since $\med(u)$ is an agent's type and no crossing lies within $\rho$ of it. If $\med(w)=\med(u)$, with probability at least $1-p$ the spoofed output is $S(\gamma')$ with $|\gamma'-\med(u)|\le\rho$, hence $S(\gamma')=S(\med(u))$, and no member gains on that event. Otherwise orient the type line with $\med(w)>\med(u)$; Step 1 of the proof of \cref{thm:median-gsp} gives a deviator $i^\ast$ with $u_{i^\ast}\le\med(u)$. With probability at least $1-p$ the spoofed anchor satisfies $\gamma'\ge\med(w)-\rho\ge\med(u)-\rho$. If $\gamma'\ge\med(u)$ then $\gamma'\ge u_{i^\ast}$ and \cref{lem:single-peaked} gives $V_{i^\ast}(\gamma')\le V_{i^\ast}(\med(u))$. If $\med(u)-\rho\le\gamma'<\med(u)$, no crossing lies in that closed interval, and $S(\gamma')=S(\med(u))$. In every case, on an event of probability at least $1-p$ the spoofed utility of $i^\ast$ is at most $V^\ast=V_{i^\ast}(\med(u))$, and on an event of probability at least $1-p$ its truthful utility is $V^\ast$. Its expected spoofed utility is thus at most $V^\ast+p\,(\max V_{i^\ast}-V^\ast)$ and its expected truthful utility at least $V^\ast-p\,(V^\ast-\min V_{i^\ast})$, and the gain is at most $pD$. A single deviator is a coalition of one.
\end{proof}

For squared loss and the identity link the fitted median lies within $s\sqrt{2\log n}/\norm{v}$ of the true median with Gaussian-tail probability, to first order in the noise, a distance that shrinks like $s/\sqrt m$. The hypothesis of \cref{prop:spoof-kernel} is stronger than this bound, because the output must be a ranking of the true instance; we do not write out the constants. The margin cannot be dropped. With types $(-3,-2,0.5,2,3)$, items $(q_j,v_j)$ equal to $(1,0)$, $(0.9,0.1)$, $(1,-1)$, one selected item, and the median agent spoofing to $2.5$, the exact theory gives a loss of $0.05$, while the fit re-anchored at the median gives an expected gain of $+0.057$ at $s=0.5$. There the anchor's error reaches the distance from the median agent to the nearest crossing that changes the selection.

The same reasoning covers two further deviations. A deviation that keeps the mean of every report and changes only its law does not move a population minimizer of a loss strictly proper for the mean. A deviation whose mean row is $\phi(U(w,\cdot))$ for no $w$ lies at positive distance from the fitted family, and the residual of its row detects it with probability tending to one as $m$ grows, the statistical form of \cref{lem:identify}. Exact detection at finite $m$ is impossible under a kernel with full support.

The deployed estimator fits the linear family with squared loss and the identity link. On coded reports, whose $\phi$ is not affine, this fit is not matched and \cref{prop:minrisk} does not apply to it. \Cref{app:experiments:discrete} reports how its anchors move under a coalition.

Partial ratings enter the fit only through the rated pairs. Under a loss strictly proper for the mean the population risk over the rated pairs is minimized exactly at the zero-risk models of the observed entries, by the argument of \cref{prop:minrisk}(i). \Cref{lem:framed} and \cref{prop:partial-spoof} therefore hold at the population level under framed ratings with their existing proofs, and in sample under the uniqueness and margin conditions above.

\subsection{Partial ratings}
\label{app:partial}

Completeness of the ratings is used only for identification, in \cref{prop:zerorisk} and the results that rest on it. It matters in a different way for the mechanisms of \cref{prop:aggregates}. With raters $N_j$ of item $j$, the per-item average scores $j$ at $q_j+\bar u_{N_j}v_j$, a position that depends on the item, and no single anchor reproduces it unless every $N_j$ has the same mean type.

The condition that replaces completeness rests on one observation. For a non-neutral item, zero risk makes the reconstructed types of its raters one affine function of their true types. Two items that share two raters of distinct type share that function.

\begin{definition}[Framed ratings]
\label{def:framed}
Start from a non-neutral item with two raters of distinct type and call its raters \emph{framed}. Any non-neutral item with two framed raters of distinct type frames all of its raters. The ratings are \emph{framed} if this closure reaches every agent and every item has two framed raters with distinct types.
\end{definition}

\begin{lemma}[Zero-risk models under framed ratings]
\label{lem:framed}
Let $E=(u,q,v)$ be an instance whose agents rate only some items, and let the ratings be framed. Then the zero-risk models of the observed ratings are exactly the models $(c(u-\gamma),\,q+\gamma v,\,v/c)$ with $\gamma\in\R$ and $c\ne0$, as in \cref{prop:zerorisk}.
\end{lemma}

\begin{proof}
A model $(\hat u,\hat q,\hat v)$ has zero risk when $\hat q_j+\hat u_i\hat v_j=q_j+u_iv_j$ for every rated pair $(i,j)$. Let $j$ be a non-neutral item with raters $i,i'$ of distinct type. Subtracting their two conditions gives $(\hat u_i-\hat u_{i'})\hat v_j=(u_i-u_{i'})v_j\ne0$, so $\hat v_j\ne0$, and every rater $i$ of $j$ satisfies $\hat u_i=A_j(u_i)$ for the affine map $A_j(t)=\big(q_j-\hat q_j+tv_j\big)/\hat v_j$, whose slope $v_j/\hat v_j$ is nonzero. Let $A$ be the map of the item that starts the closure in \cref{def:framed}, so that every framed agent so far satisfies $\hat u_i=A(u_i)$. An item that frames its raters has two framed raters of distinct type, at which its map agrees with $A$; two affine maps that agree at two points are equal, so the item's map is $A$ and its raters satisfy $\hat u_i=A(u_i)$. Since the closure reaches every agent, $\hat u=A(u)$ for all agents. Write $A(t)=c(t-\gamma)$ with $c\ne0$. Every item $j$ has two raters of distinct type, and for its raters the zero-risk condition reads $\hat q_j+c(u_i-\gamma)\hat v_j=q_j+u_iv_j$. Both sides are affine in $u_i$ and agree at two distinct values, so $c\hat v_j=v_j$ and $\hat q_j-c\gamma\hat v_j=q_j$, that is, $\hat v_j=v_j/c$ and $\hat q_j=q_j+\gamma v_j$. Conversely, every such model reproduces every rating, observed or not (\cref{prop:zerorisk}).
\end{proof}

By \cref{lem:framed}, \cref{thm:zr-anchored} and \cref{thm:meta} hold under framed ratings with the same proofs. The zero-risk conditions over the rated pairs leave exactly the two free parameters $\gamma$ and $c$. Framed ratings therefore need at least $n+2m-2$ ratings, against $nm$ for complete ratings. The count is attained when two agents of distinct type rate every item and every other agent rates one non-neutral item.

Connectivity of the rating graph is not enough. Suppose item $j$ is rated by agents $1$ and $2$, and item $j'$ by agents $2$ and $3$. The graph is connected, but $\hat u_3$ is free and $\hat q_{j'}-q_{j'}=u_2v_{j'}\big(1-\tfrac{u_3-u_2}{\hat u_3-u_2}\big)$ can take any value, so the zero-risk model is not anchored. The same failure occurs when two blocks of raters overlap only on neutral items, or when the raters of an item all share one type.

\begin{proposition}[Spoofing under partial ratings]
\label{prop:partial-spoof}
Let $n$ be odd, let the ratings be framed, and let them remain framed when the agents of a coalition $K$ are removed. If the members of $K$ spoof on the items they rate and the other agents report truthfully, a mechanism that re-anchors a zero-risk model of the observed reports at the median ranks the items by $U(\med(w),\cdot)$. The three statements of \cref{thm:median-gsp} then hold for $K$. Under a monotone report kernel the same holds for the population minimizers over the rated pairs.
\end{proposition}

\begin{proof}
The spoofed reports are the truthful partial reports of the reported instance $E_w$. Each member of $K$ rates a non-neutral item, since the closure of \cref{def:framed} reaches it. That item has two framed raters of distinct type outside $K$, whose types the spoof does not change. The ratings of $E_w$ are therefore framed. By \cref{lem:framed} the zero-risk models of the observed reports are the family of \cref{prop:zerorisk} for $E_w$. Re-anchoring at the median therefore anchors the mechanism at $\med(w)$ (\cref{thm:meta}). The proof of \cref{thm:median-gsp} uses the reports only through this anchor. The kernel form follows from the closing paragraph of \cref{app:noise}.
\end{proof}

The hypothesis rules out items rated only by the coalition, on which the median offers no guarantee.

Under partial ratings the per-item aggregates are not anchored, so the mean and the median are reached only through a zero-risk model followed by re-anchoring, which gives factorization a role even without noise. A truthful agent is placed at its type no matter which items it rates, as long as the ratings stay framed. Choosing which items to rate therefore moves the anchor only when it breaks the framing condition.

\section{Proofs for Section~\ref{sec:misreport}}
\label{app:misreport}

The median anchor is not a dictatorship: no single agent's report determines the outcome. On unrestricted preferences the Gibbard--Satterthwaite theorem states that a strategyproof rule with at least three possible outcomes must be a dictatorship \citep{gibbardManipulationVotingSchemes1973}, so a non-dictatorial strategyproof rule can survive only on a restricted domain. Strict crossing is that restriction: it makes each agent's stake in the anchor single-peaked (\cref{lem:single-peaked}), the loophole Gibbard--Satterthwaite leaves open.

Single-peakedness makes the spoofing game tractable: an agent's only interest is to pull the anchor toward its own type, and an anchor rule is strategyproof exactly when no agent can do so by misreporting. Moulin's characterization of strategyproof rules on single-peaked domains, combined with the gauge freedom the ratings leave open (\cref{prop:recoverable}), then determines which identifiable anchors are strategyproof (\cref{thm:sp-quantile}).

Throughout, a \emph{tie-breaking rule} is a fixed strict priority order on items, applied whenever scores tie.

\begin{lemma}[Exchanged items cross exactly once]
\label{lem:ties}
In an anchored utility model, fix the items, the selection size $k$, and a tie-breaking rule. Let $\gamma<\gamma'$ be anchors and let $j'\in S(\gamma)\setminus S(\gamma')$ and $j\in S(\gamma')\setminus S(\gamma)$ be any pair exchanged between the selections. Then $g(t)=U(t,j)-U(t,j')$ is not identically zero, satisfies $g(t)<0$ for every $t<\gamma$ and $g(t)>0$ for every $t>\gamma'$, and vanishes at no more than one type, a crossing $\gamma^\ast\in[\gamma,\gamma']$, with $\gamma^\ast=\gamma$ when $g$ has no zero; in the LFUM, $g$ is affine and nonconstant with unique zero $\gamma^\ast$. In particular an agent with $u_i\le \gamma$ weakly prefers the leaving item $j'$ to the entering item $j$, strictly if $u_i<\gamma^\ast$; the statement for $u_i\ge \gamma'$ is the mirror image.
\end{lemma}

\begin{proof}
At anchor $\gamma$ the item $j'$ is selected and $j$ is not, so the tie-broken ranking places $j'$ above $j$: either $g(\gamma)<0$, or $g(\gamma)=0$ and the priority order favors $j'$. At $\gamma'$ the ranking places $j$ above $j'$: either $g(\gamma')>0$, or $g(\gamma')=0$ and the priority order favors $j$. If $g$ were identically zero, the pair would be ordered by the fixed priority alone, identically at both anchors, contradicting the flip; by strict crossing, $g$ has at most one zero and its signs are monotone along the type order. The signs are nondecreasing: $g(\gamma)\le0\le g(\gamma')$, and not both are zero, since that would be two zeros and the one priority order cannot favor $j'$ at $\gamma$ and $j$ at $\gamma'$. Monotone signs with a single zero give $g<0$ strictly below the zero and $g>0$ strictly above it, and place the zero in $[\gamma,\gamma']$; set $\gamma^\ast$ to the zero if one exists, and $\gamma^\ast=\gamma$ otherwise, so that in every case $g<0$ strictly below $\gamma$ and $g>0$ strictly above $\gamma'$. For $u_i\le \gamma\le\gamma^\ast$ this gives $g(u_i)\le0$, so $U(u_i,j')\ge U(u_i,j)$, strictly when $u_i<\gamma^\ast$.
\end{proof}

\begin{lemma}[Single-peakedness over the anchor]
\label{lem:single-peaked}
Let $E$ be an admitted instance (\cref{def:vasc}), fix a selection size $k$ and a tie-breaking rule, and for an agent of type $u_i$ let $V_i(\gamma)=\sum_{j\in S(\gamma)}U(u_i,j)$ be its utility from the selection $S(\gamma)$ at anchor $\gamma$. Then $V_i$ is single-peaked in $\gamma$ with peak at $\gamma=u_i$: weakly increasing for $\gamma\le u_i$ and weakly decreasing for $\gamma\ge u_i$. The same holds under monotone differences in place of strict crossing.
\end{lemma}

\begin{proof}
Let $u_i\le\gamma<\gamma'$. The sets $S(\gamma)\setminus S(\gamma')$ and $S(\gamma')\setminus S(\gamma)$ have the same size; pair them by any bijection. By \cref{lem:ties} agent $i$ weakly prefers each leaving item to its partner, so $V_i(\gamma)\ge V_i(\gamma')$. The case $\gamma<\gamma'\le u_i$ is the mirror image. Under monotone differences each pair's difference $g=U(\cdot,j)-U(\cdot,j')$ is nondecreasing with $g(\gamma)\le0$ (\cref{lem:swap_ideology}), so $g(u_i)\le0$ and the same comparison holds.
\end{proof}

Parts (a) and (b) of \cref{thm:median-gsp} use only these weak comparisons and need no tie hypothesis.\footnote{Strict crossing cannot be relaxed to single crossing. Take two items whose difference $g(t)=U(t,j)-U(t,j')$ is nonnegative for every type and vanishes only at the truthful median $\tilde u$, with the tie there broken toward $j'$: truthfully $j'$ is selected, yet every agent below $\tilde u$ strictly prefers $j$ and secures it by reporting far above, moving the median off the tie. Median strategyproofness then fails, so \cref{thm:median-sp} needs the strict crossing of \cref{def:vasc}; in the LFUM, where differences are affine, no such touching-without-crossing difference exists.}

\begin{lemma}[Spoofs are the undetectable deviations]
\label{lem:spoof-only}
Let the agents other than $i^\ast$ report truthfully, with two of them of distinct type and some $v_{j_0}\ne0$. The reported matrix admits a zero-risk fit if and only if $i^\ast$'s row is $q_j+w\,v_j$ for some $w\in\R$. The same holds for a coalition when the agents outside it include two distinct types.
\end{lemma}

\begin{proof}
Restrict a zero-risk fit to the rows $i\ne i^\ast$. It is a zero-risk fit of a truthful complete instance, so by \cref{prop:zerorisk} $\hat q_j=q_j+\gamma v_j$ and $\hat v_j=v_j/c$. Zero risk on row $i^\ast$ reads $r'_j=\hat q_j+\hat u_{i^\ast}\hat v_j=q_j+(\gamma+\hat u_{i^\ast}/c)v_j$, the row of $w=\gamma+\hat u_{i^\ast}/c$. Conversely a spoof of $w$ is the truthful matrix of the instance with $u_{i^\ast}$ replaced by $w$.
\end{proof}

\begin{lemma}[Detecting and identifying misreports]
\label{lem:identify}
Let the agents have distinct types and $v\ne0$, and let a set $K$ of $k$ agents report rows that are not the row of any type, the other $n-k\ge2$ agents reporting truthfully. Then:
\begin{enumerate}[nosep,label=(\alph*)]
\item the reported matrix has no zero-risk model;
\item if $k<(n-1)/2$, the truthful agents form the unique largest set of agents whose rows have a zero-risk model.
\end{enumerate}
The bound in (b) is tight.
\end{lemma}

\begin{proof}
A set of rows has a zero-risk model exactly when the rows lie on one line $\{\hat q+t\hat v:t\in\R\}$ of $\R^m$. The truthful rows are distinct points of the line $L=\{q+tv\}$, since the types are distinct and $v\ne0$, and the misreported rows lie off $L$. (a) Two truthful rows determine $L$, so no line contains every row. (b) The truthful agents have a zero-risk model, the instance itself. Let $G$ be a set of agents whose rows lie on a line $L'$. If $L'=L$, then $G$ contains no misreporter. Otherwise $L'$ meets $L$ in at most one point, so $G$ contains at most one truthful agent and $|G|\le k+1<n-k$. Hence every set of size at least $n-k$ with a zero-risk model lies on $L$ and consists of truthful agents only, and the truthful agents are the unique largest such set. For tightness, at $k=(n-1)/2$ the misreporters can place their rows on a line through one truthful row, which gives a second set of size $k+1=n-k$ with a zero-risk model.
\end{proof}

The attack of \citet{selvamGamingConsensusCoordinated2026} has both kinds of deviation. Its accounts first rate as agents of chosen types would, which is a spoof in the sense of \cref{lem:spoof-only}. They then all rate one target note as helpful, a report that no single type would give and so a deviation of the kind \cref{lem:identify} addresses. That attack changes one note's score, whereas a spoof moves the anchor and with it every note's.

\thmMeanManip*

\begin{proof}
The anchor is the reported mean $\bar w=\frac1n\big(\sum_{i\ne i^\ast}u_i+w_{i^\ast}\big)=u^t$, and $U(u_{i^\ast},\cdot)$ is the agent's own utility. The gain over truthful reporting is strict whenever $i^\ast$ values the selections at $\bar u$ and at $u_{i^\ast}$ differently, for instance with $k=1$ and two items whose utilities cross strictly between $\bar u$ and $u_{i^\ast}$.
\end{proof}

\Cref{thm:mean-manipulable} lets the reported type be any real number. In deployed systems, however, ratings come from a bounded scale, say $[a,b]$, which limits what one account can do. Consider the mechanism that scores item $j$ by its average report $\frac1n\sum_i r_{ij}$, which is mean-anchored under truthful reports (\cref{prop:aggregates}). If a set $C$ of agents changes its reports, the score of item $j$ changes by $\frac1n\sum_{i\in C}(r'_{ij}-r_{ij})$, which is at most $|C|\,(b-a)/n$ in absolute value. One account thus moves each score by at most $(b-a)/n$, and the reach of a coalition grows in proportion to its size. A model fitted by squared loss behaves in the same way. With the item parameters held fixed, the fitted type of an agent is $\sum_j\hat v_j(r_{ij}-\hat q_j)/\sum_j\hat v_j^2$; this means one account moves the mean fitted type by at most $(b-a)\,\|\hat v\|_1/(n\,\|\hat v\|_2^2)$, up to the movement of the item parameters.

\thmMedianGSP*

\begin{proof}
The anchor is the median of the reported types. Fix the reports of the agents outside the deviating group: arbitrary types in (a), truthful in (b) and (c). Write $\tilde u$ for the median of the reported types when the deviators report truthfully and $\tilde u'$ for the median after the deviation; by symmetry we may assume $\tilde u'\ge\tilde u$.

\emph{Step 1: who moved the median.} Before the deviation at most $(n{-}1)/2$ reports exceed $\tilde u$. If $\tilde u'>\tilde u$ then at least $(n{+}1)/2$ reports are now at or above $\tilde u'$, so some deviator $i^\ast$ with $u_{i^\ast}\le\tilde u$ now reports above $\tilde u$. In every case $u_{i^\ast}\le\tilde u\le\tilde u'$.

\emph{Step 2: what the move changes.} If $\tilde u'=\tilde u$ the selection is unchanged. Otherwise the selections at $\tilde u$ and at $\tilde u'$ differ by exchanged pairs, an item $j'$ that leaves and an item $j$ that enters. By \cref{lem:ties} the utility difference $U(t,j)-U(t,j')$ is negative for every type $t<\tilde u$ and positive for every $t>\tilde u'$, with its crossing $\gamma^\ast\in[\tilde u,\tilde u']$.

\emph{Step 3: the mover is harmed.} Since $u_{i^\ast}\le\tilde u\le\gamma^\ast$, agent $i^\ast$ weakly prefers every leaving item to the entering one, so the deviation weakly lowers its utility. This is (a) for a single deviator and (b) for a coalition, since $i^\ast$ is a member that does not strictly gain. For (c), if $u_{i^\ast}<\tilde u$ the preference is strict by \cref{lem:ties}; if $u_{i^\ast}=\tilde u$ it is strict because no exchanged pair ties in utility at $\tilde u$. A strict gain by any member requires at least one exchange, which then strictly harms $i^\ast$. The discussion after this proof shows the no-tie condition cannot be dropped.
\end{proof}

The no-tie condition of (c) cannot be dropped. Suppose two items tie in score exactly at $\tilde u$, the priority order favors the item preferred below $\tilde u$, and $k=1$. The median agent and any agent above $\tilde u$ form a coalition: the median agent reports far above its type, the median moves up to the next report, the selection flips to the item preferred above $\tilde u$, the upper member strictly gains, and the median agent, indifferent between the tied items, is exactly as well off. Every member is weakly better off and one strictly, so (c) fails at the tie; (b) survives, since the median agent does not strictly gain.

{\renewcommand{\footnote}[1]{}\thmSPQuantile*}

\begin{proof}

\emph{Step 1: the mechanism is a voting rule on peaks.} By \cref{lem:single-peaked} each agent's utility over the anchor is single-peaked with its peak at the agent's type, and a spoof declares exactly a peak. So the statistic $a$ is a voting rule that maps reported peaks to a point on the line, and we show that strategyproofness against spoofing is equivalent to the strategyproofness of $a$ on the single-peaked domain. A move of the anchor away from the deviator never profits, by single-peakedness. Suppose instead that an agent at $u_i<\gamma$ can move the anchor from $\gamma$ to some $\gamma'<\gamma$. Take an instance with these types and two items whose crossing $\gamma^\ast$ lies in $(\max(\gamma',u_i),\gamma)$: at $\gamma$ the mechanism selects the item preferred above $\gamma^\ast$, at $\gamma'$ the item preferred below, and the deviator, below $\gamma^\ast$, strictly gains. The case $u_i>\gamma$ is symmetric. Hence the mechanism is strategyproof against spoofing on every instance exactly when no agent can move $a$ from $\gamma$ to another point on the same side of $\gamma$ as its type, which is strategyproofness in Moulin's sense.

\emph{Step 2: Moulin's characterization.} The mechanism's anonymity and efficiency on every instance are the same properties of $a$: if $a(w)\ne a(\sigma w)$ for a permutation $\sigma$, an instance with two items crossing between the two values makes the outputs differ, and if $a(w)>\max_i w_i$, two items crossing between $\max_i w_i$ and $a(w)$ make $\max_i w_i$ strictly better for every agent (symmetrically below). Setting $a(t,\dots,t)=t$ on profiles with all reports equal, which spoofing never produces, keeps $a$ strategyproof, anonymous and efficient: from such a profile a deviator already obtains its own type, and a deviation into one yields the others' common type $t$, while by efficiency the truthful outcome lies between the deviator's type and $t$. \citet{moulinStrategyproofnessSinglePeakedness1980} shows that the strategyproof, anonymous, and efficient voting rules on peaks are the \emph{generalized medians}, $a(w)=\med(w_1,\dots,w_n,y_1,\dots,y_{n-1})$ for fixed \emph{phantom} positions $y_1\le\dots\le y_{n-1}$ in $[-\infty,\infty]$ counted alongside the reports. The mean is not of this form; \cref{thm:mean-manipulable} shows it is manipulable.

\emph{Step 3: identifiability leaves the median.} By \cref{prop:recoverable}(b), $a(c\,w+b)=c\,a(w)+b$ for all nondegenerate $w$, all $b$ and all $c\ne0$. Suppose $f\ge1$ phantoms are finite, with $l$ at $-\infty$ and $n-1-l-f$ at $+\infty$. On a profile of distinct reports all below the finite phantoms the rule returns the $(n-l)$-th smallest report; on the same profile shifted above them it returns the $(n-l-f)$-th smallest. The two differ, so a shift ($c=1$) breaks the identity. With no finite phantom the rule is an order statistic, the $k$-th smallest report for some $k$. Order statistics commute with every shift and every $c>0$, but a reflection $c<0$ exchanges the $k$-th for the $(n{+}1{-}k)$-th, so the identity forces $k=(n{+}1)/2$, the median. Only this step uses the linear form; Steps 1 and 2 need only strict crossing.
\end{proof}

\begin{remark}[Rankings]
\label{rem:rankings}
The results of \cref{sec:strategic} are stated for a selected set. They hold for a ranking under any utility that weights the item in position $r$ by $\alpha_r$ with $\alpha_1\ge\alpha_2\ge\dots\ge\alpha_m\ge0$, since such a utility equals $\sum_{k=1}^{m}(\alpha_k-\alpha_{k+1})$ times the utility of the top-$k$ set, with $\alpha_{m+1}=0$, a nonnegative combination of the set utilities. A deviation that weakly lowers every top-$k$ utility weakly lowers the ranking utility (\cref{thm:median-gsp}), and a benefit that is larger for every $k$ is larger for the ranking (\cref{thm:participation-incentive}).
\end{remark}

\subsection{The welfare the median gives up}
\label{app:misreport:posp}

\begin{figure}[t]
\centering
\includegraphics{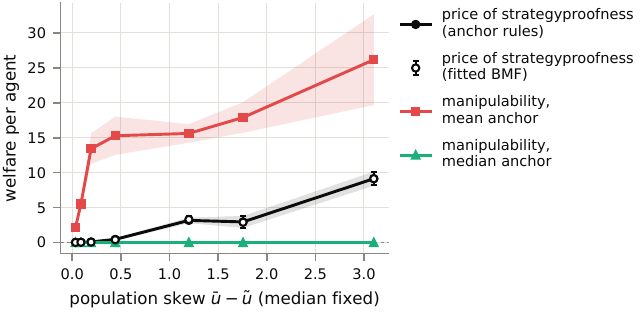}
\caption{The price of strategyproofness against population skew $\bar u-\tilde u$, median held fixed. PoSP and manipulability are computed exactly on the anchored selections $S(\gamma)$, in per-agent utility units; the open markers report the same welfare difference for the fitted mean- and median-constrained factorizations. At $\bar u=\tilde u$ the anchors coincide and the PoSP is zero; as the mean pulls away the PoSP grows, while the median anchor's manipulability, the largest benefit a single spoofer can achieve, is exactly zero throughout (\cref{thm:median-sp}) and the mean anchor's is positive throughout (\cref{thm:mean-manipulable}).}
\label{fig:trilemma}
\end{figure}

Choosing the median over the mean gives up welfare whenever the two selections differ, and the difference can be measured as
\[
  \mathrm{PoSP}\;=\;\mathrm{SW}(S(\bar u))-\mathrm{SW}(S(\tilde u)),
  \qquad \mathrm{SW}(S)=\sum_{i}\sum_{j\in S}U(u_i,j),
\]
the welfare lost when the median anchor's selection $S(\tilde u)$ replaces the welfare-optimal mean anchor's $S(\bar u)$; it is nonnegative, and zero when the two selections agree (\cref{fig:trilemma} reports it per agent, dividing by $n$). The quantity is in the spirit of the price of anarchy and of quantitative measures of manipulability \citep{lubinQuantifyingStrategyproofnessMechanisms2009}. \Cref{fig:trilemma} traces the price against population skew: as the mean pulls away from the fixed median the PoSP grows, while the median's manipulability stays exactly at zero. The median's protection covers spoofing only: the anchor is still exposed through who reports at all (\cref{sec:participation}).

\section{Proofs for Section~\ref{sec:participation}}
\label{app:participation}

\subsection{Characterizing selection changes}

We first establish which items enter and exit the selection when the anchor shifts.

\begin{lemma}[Exchanged items under monotone differences]
\label{lem:swap_ideology}
In an anchored utility model with monotone differences (\cref{def:vasc}), suppose the anchor shifts from $\gamma$ to $\gamma' > \gamma$ and items $j$ and $j'$ swap positions in the ranking, with item $j$ moving up and item $j'$ moving down. Then $g(t)=U(t,j)-U(t,j')$ is nondecreasing, nonpositive for $t\le\gamma$, and nonnegative for $t\ge\gamma'$: the entering item is the one preferred by high types. In the LFUM this is $v_j > v_{j'}$.
\end{lemma}

\begin{proof}
Ranking $j'$ above $j$ at $\gamma$ means $g(\gamma)\le0$, ties decided by the fixed priority, and ranking $j$ above $j'$ at $\gamma'$ means $g(\gamma')\ge0$; since a fixed priority cannot flip a tie on its own, at least one inequality is strict. By monotone differences $g$ is monotone, and a nonincreasing $g$ with $g(\gamma)\le0\le g(\gamma')$ would force the excluded double tie $g(\gamma)=g(\gamma')=0$; so $g$ is nondecreasing, whence $g\le0$ below $\gamma$ and $g\ge0$ above $\gamma'$. In the LFUM $g$ is affine, and a constant $g$ would make both inequalities equalities, so its slope $v_j-v_{j'}$ is positive.
\end{proof}

\subsection{Participation gains grow with distance}

\thmParticipation*

\begin{proof}
We give the proof for the mean anchor in four steps; the median case follows it.

\paragraph{Step 1: Anchor movements.}
When agent $i$ joins a mean-anchored mechanism with the pool $Q$, the anchor shifts by
\begin{equation}
\Delta\gamma_i = \frac{u_i - \gamma}{|Q|+1}.
\label{eq:anchor_shift_mean}
\end{equation}
Since $u_a > u_b > \gamma$,
\begin{equation}
\Delta\gamma_a = \frac{u_a - \gamma}{|Q|+1} > \frac{u_b - \gamma}{|Q|+1} = \Delta\gamma_b > 0.
\label{eq:anchor_comparison}
\end{equation}
Both anchors shift rightward, but agent $a$ induces a strictly larger shift: $\gamma_a = \gamma + \Delta\gamma_a > \gamma_b = \gamma + \Delta\gamma_b > \gamma$. Since $\Delta\gamma_a<u_a-\gamma$ and $\Delta\gamma_b<u_b-\gamma$, also $\gamma_a<u_a$ and $\gamma_b<u_b$. The remaining steps use only $\gamma\le\gamma_b\le\gamma_a\le u_a$ and $\gamma_b\le u_b$.

\paragraph{Step 2: Splitting the benefit.}
Write $V_t(\gamma)=\sum_{j\in S(\gamma)}U(t,j)$ for the value of the selection at anchor $\gamma$ to type $t$. Split agent $a$'s move at $\gamma_b$:
\[
B_a=\big[V_a(\gamma_b)-V_a(\gamma)\big]+\big[V_a(\gamma_a)-V_a(\gamma_b)\big],\qquad B_b=V_b(\gamma_b)-V_b(\gamma).
\]

\paragraph{Step 3: The move to $\gamma_b$ is worth more to $a$.}
The sets $S(\gamma_b)\setminus S(\gamma)$ and $S(\gamma)\setminus S(\gamma_b)$ have the same size; pair them by any bijection. For a pair with $j'$ leaving and $j$ entering, \cref{lem:swap_ideology} makes $g(t)=U(t,j)-U(t,j')$ nondecreasing under monotone differences, so $V_t(\gamma_b)-V_t(\gamma)$, the sum of $g(t)$ over the pairs, is nondecreasing in $t$. Since $u_a>u_b$, the first bracket is at least $B_b$. In the LFUM each $g$ is affine with slope $v_j-v_{j'}>0$, so the first bracket exceeds $B_b$ by $(u_a-u_b)\sum(v_j-v_{j'})$, which is positive whenever $b$'s joining changes the selection.

\paragraph{Step 4: The rest of $a$'s move.}
Since $\gamma_b\le\gamma_a\le u_a$ and $V_a$ is nondecreasing below $u_a$ (\cref{lem:single-peaked}), the second bracket is nonnegative. Since $\gamma\le\gamma_b\le u_b$, also $B_b\ge0$. Hence $B_a\ge B_b\ge0$.
\end{proof}

For median-anchored mechanisms, Step~1 is replaced by the following fact.

\begin{lemma}[The median with one report added]
\label{lem:median-add}
Let $Q$ be a pool with order statistics $u_{(1)}\le\dots\le u_{(n)}$ and let $x$ be a report added to it. Under the midpoint convention and under either middle-element convention of \cref{rem:even-n}, the median of $Q\cup\{x\}$ is nondecreasing in $x$ and lies weakly between the median of $Q$ and $x$.
\end{lemma}

\begin{proof}
Write $u_{(0)}=-\infty$ and $u_{(n+1)}=+\infty$. The $r$-th order statistic of $Q\cup\{x\}$ is $x$ clamped to $[u_{(r-1)},u_{(r)}]$: it equals $u_{(r-1)}$ if $x\le u_{(r-1)}$, equals $x$ if $u_{(r-1)}\le x\le u_{(r)}$, and equals $u_{(r)}$ if $x\ge u_{(r)}$. Each clamp is nondecreasing in $x$, so every middle element of the enlarged pool, and the midpoint of two of them, is nondecreasing in $x$. For $n=2m+1$ the median of $Q$ is $u_{(m+1)}$, and the two middle elements of the enlarged pool are $x$ clamped to $[u_{(m)},u_{(m+1)}]$ and to $[u_{(m+1)},u_{(m+2)}]$; for $x\le u_{(m+1)}$ the first lies in $[x,u_{(m+1)}]$ and the second equals $u_{(m+1)}$, and for $x\ge u_{(m+1)}$ the first equals $u_{(m+1)}$ and the second lies in $[u_{(m+1)},x]$. For $n=2m$ the median of $Q$ lies in $[u_{(m)},u_{(m+1)}]$ and the median of the enlarged pool is $x$ clamped to that interval, which lies between the median of $Q$ and $x$ in each of the three cases.
\end{proof}

With $\gamma_b$ and $\gamma_a$ the medians after $b$ and after $a$ joins, \cref{lem:median-add} gives $\gamma\le\gamma_b\le\gamma_a$, $\gamma_b\le u_b$ and $\gamma_a\le u_a$, which is all that Step~1 supplies, and Steps 2 to 4 apply unchanged, including the strict comparison of Step~3 in the LFUM. Unlike the mean, two joiners can move the median to the same order statistic.

\subsection{Geometric intuition: contour rotation}

At anchor $\gamma$ items are ranked by $U(\gamma,j) = q_j + \gamma v_j$. In the $(v, q)$ space, items with equal score lie on lines satisfying
\begin{equation}
q = c - \gamma v,
\label{eq:contour_line}
\end{equation}
for constant $c$. These \emph{iso-score contours} have slope $-\gamma$.

When the anchor shifts from $\gamma$ to $\gamma' > \gamma$, the contours rotate: their slopes change from $-\gamma$ to $-\gamma'$, becoming steeper. This rotation causes items to swap positions in the ranking, and the magnitude of rotation is $|\gamma' - \gamma|$: larger shifts induce more rotation, causing more swaps.

\begin{figure}[ht]
    \centering
    \begin{tikzpicture}[scale=1.2]
        \draw[->] (-0.5,0) -- (4,0) node[right] {$v$ (leaning)};
        \draw[->] (0,-0.5) -- (0,3.5) node[above] {$q$ (quality)};

        \fill[blue] (1.5, 2.5) circle (2pt) node[above left] {$A$};
        \fill[red] (3, 1.5) circle (2pt) node[above right] {$B$};
        \fill[gray] (0.8, 1.2) circle (2pt) node[left] {$C$};
        \fill[gray] (2.5, 2.8) circle (2pt) node[above] {$D$};

        \draw[thick, black] (0, 3) -- (4, 0.6) node[right] {$U(\gamma,\cdot) = c$ at $\gamma$};
        \draw[thick, purple, dashed] (0, 2.7) -- (4, 0.1) node[right, purple] {at $\gamma_b$};
        \draw[thick, orange, dotted] (0, 2.4) -- (4, -0.4) node[right, orange] {at $\gamma_a$};

        \draw[<->, purple] (3.5, 0.4) arc[start angle=-25, end angle=-35, radius=3.5];
        \node[purple] at (3.2, 0.2) {\small $\Delta\gamma_b$};

        \draw[<->, orange] (3.5, 0.4) arc[start angle=-25, end angle=-45, radius=3.5];
        \node[orange] at (3.0, -0.1) {\small $\Delta\gamma_a$};

        \draw[thick] (0.2, -1.2) rectangle (3.8, -2.4);
        \node[anchor=west] at (0.3, -1.4) {\small Under $\gamma$: $A$ and $B$ ranked equally};
        \node[anchor=west] at (0.3, -1.7) {\small Under $\gamma_b$: $B$ slightly above $A$};
        \node[anchor=west] at (0.3, -2.0) {\small Under $\gamma_a$: $B$ clearly above $A$};
        \node[anchor=west] at (0.3, -2.3) {\small More rotation $\Rightarrow$ more swaps};
    \end{tikzpicture}
\caption{Geometric intuition for participation incentives. Items lie in the $(v,q)$ space. Iso-score contours rotate when the anchor changes; the shift $\Delta\gamma_a > \Delta\gamma_b$ induces greater rotation, causing more pairs of items to swap rankings. Items with higher leaning (like $B$) rise under rightward shifts.}
    \label{fig:contour_rotation}
\end{figure}
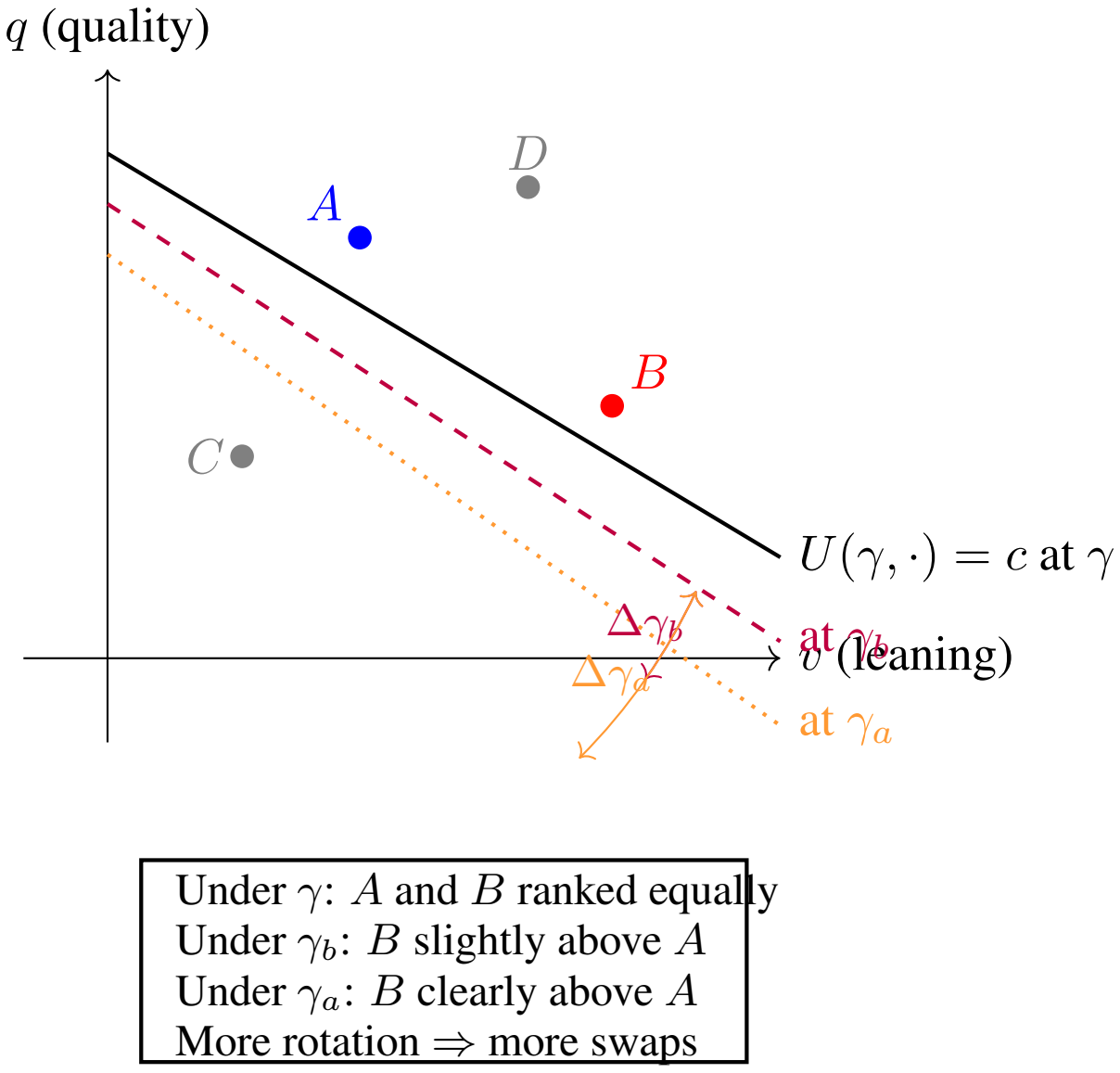

\Cref{fig:contour_rotation} illustrates the mechanism. Items $A$ and $B$ have the same score under anchor $\gamma$, but when a more extreme agent joins and shifts the anchor to $\gamma_a$, the contour rotates substantially, elevating item $B$ (with higher $v$) above item $A$. A less extreme agent shifting the anchor only to $\gamma_b$ induces a smaller rotation. The picture is for the mean, where the farther joiner moves the anchor farther. Under the median both joiners can move the anchor to the same point, the rotations then coincide, and the comparison of \cref{thm:participation-incentive} comes from Step~3 alone.

\subsection{Turnout equilibria}
\label{app:turnout}

Throughout this subsection the instance is linear, and $\gamma(P)$ is the anchor the mechanism computes from the pool $P$, the mean of the members' types or their median, with the median of an even pool the midpoint of its two middle types. For every agent $i$, member or not, write
\begin{equation}
B_i(P)=V_i\big(\gamma((P\setminus\{i\})\cup\{i\})\big)-V_i\big(\gamma(P\setminus\{i\})\big),
\label{eq:benefit-unified}
\end{equation}
the value of being counted with the other members of $P$ fixed. For $i\notin P$ this is \eqref{eq:participation-benefit}, and for $i\in P$ it is the benefit from being counted in \cref{def:turnout}. A sole rater stays, so $B_i(\{i\})\ge c$ by convention and a pool is never empty. A pool $P$ is a turnout equilibrium exactly when $i\in P$ if and only if $B_i(P)\ge c$. Let
\begin{equation}
W(\gamma)=\sum_{j\in S(\gamma)}v_j
\label{eq:leaning-selected}
\end{equation}
be the total leaning of the items selected at anchor $\gamma$. By \cref{lem:swap_ideology} it is nondecreasing in $\gamma$, and it is a step function whose steps are the anchors at which the selection changes. Below, $dW$ denotes the measure with $dW\big((\gamma,\gamma']\big)=W(\gamma')-W(\gamma)$.

\begin{lemma}[Value of an anchor move]
\label{lem:sweep}
For a type $u$ and anchors $\gamma<\gamma'$,
\[
V_u(\gamma')-V_u(\gamma)=\int_{(\gamma,\gamma']}(u-s)\,dW(s).
\]
\end{lemma}

\begin{proof}
As the anchor increases from $\gamma$ to $\gamma'$, the selection changes only at anchors $s$ where the items in the $k$\textsuperscript{th} and $(k{+}1)$\textsuperscript{th} positions tie, $q_j+sv_j=q_{j'}+sv_{j'}$, and there $j$ replaces $j'$ with $v_j>v_{j'}$ (\cref{lem:swap_ideology}). The change replaces $q_{j'}+uv_{j'}$ by $q_j+uv_j$ in $V_u$, a difference of $(q_j-q_{j'})+u(v_j-v_{j'})=(u-s)(v_j-v_{j'})$, and increases $W$ by $v_j-v_{j'}$. Summing over the changes along the path gives the integral.
\end{proof}

\begin{lemma}[Members farther from the anchor gain more from being counted]
\label{lem:insider}
Let $P$ be a pool with $|P|\ge2$ and anchor $\gamma=\gamma(P)$, mean or median, and let $a,b\in P$ with $u_a\ge u_b>\gamma$. Then $B_a(P)\ge B_b(P)\ge0$. The mirror statement holds for $u_a\le u_b<\gamma$.
\end{lemma}

\begin{proof}
Write $\gamma_{-a}=\gamma(P\setminus\{a\})$ and $\gamma_{-b}=\gamma(P\setminus\{b\})$. Under the mean, with $n=|P|$, $\gamma_{-a}=(n\gamma-u_a)/(n-1)$ and $\gamma_{-b}=(n\gamma-u_b)/(n-1)$, so $\gamma_{-a}\le\gamma_{-b}<\gamma<u_a$. Split
\[
B_a(P)=\big[V_a(\gamma)-V_a(\gamma_{-b})\big]+\big[V_a(\gamma_{-b})-V_a(\gamma_{-a})\big].
\]
The second bracket is nonnegative by \cref{lem:single-peaked}, since $\gamma_{-a}\le\gamma_{-b}\le u_a$. The first bracket and $B_b(P)=V_b(\gamma)-V_b(\gamma_{-b})$ are the values of the same upward move $\gamma_{-b}\to\gamma$ for the types $u_a\ge u_b$; by \cref{lem:sweep} the value of a fixed upward move is nondecreasing in the type, so the first bracket is at least $B_b(P)$, and $B_b(P)\ge0$ by \cref{lem:single-peaked} since $\gamma_{-b}<\gamma<u_b$.

Under the median, removing any member strictly above the median lands on the same anchor. Write $u_{(1)}\le\dots\le u_{(n)}$ for the order statistics of $P$. If $n=2m+1$, a member above $u_{(m+1)}$ occupies a position at least $m+2$ in every sorted order, so its removal leaves positions $1$ to $m+1$ unchanged and the median of the remaining even pool is determined by $u_{(m)}$ and $u_{(m+1)}$ under each convention, hence is at most $u_{(m+1)}$. If $n=2m$, a member above the median lies at a position at least $m+1$, its removal leaves positions $1$ to $m$ unchanged, and the median of the remaining odd pool is $u_{(m)}$. Hence $\gamma_{-a}=\gamma_{-b}\le\gamma<u_b\le u_a$, and $B_a(P)$ and $B_b(P)$ are the values of the same upward move $\gamma_{-a}\to\gamma$ for the types $u_a\ge u_b$, so the conclusion follows from \cref{lem:sweep} as before.
\end{proof}

The hypothesis $u_b>\gamma$ is needed for the median. In the pool $\{0,1,5\}$ with one change of selection at anchor $2$ and $k=1$, removing the member at $1$ moves the midpoint median to $2.5$ and its benefit is positive, while removing the member at $5$ moves it to $0.5$ and its benefit is zero.

\begin{proposition}[Boundary test]
\label{prop:turnout-check}
A pool $P$ is a turnout equilibrium if and only if, on each side of $\gamma(P)$, the member closest to $\gamma(P)$, when there is one, has $B_i(P)\ge c$ and the non-member farthest from $\gamma(P)$, when there is one, has $B_i(P)<c$, and every member at $\gamma(P)$ has $B_i(P)\ge c$.
\end{proposition}

\begin{proof}
Each condition is an instance of the definition, which gives necessity. For sufficiency fix one side. Every member on that side is at least as far from $\gamma(P)$ as the closest member, so its benefit is at least $c$ by \cref{lem:insider}; every non-member on that side is at most as far as the farthest non-member, so its benefit is below $c$ by \cref{thm:participation-incentive}, both applied to the pool $P$. A non-member at $\gamma(P)$ leaves the mean unchanged and, by \cref{lem:median-add}, leaves the median unchanged, so its benefit is $0<c$.
\end{proof}

The test decides whether a pool is an equilibrium from four benefit evaluations, or five when a member sits at $\gamma(P)$, as in a median pool of odd size, and makes it feasible to enumerate the pools of a given shape at $n=101$. It makes no comparison between a member and a non-member on the same side, where monotonicity fails. A member's benefit is measured over the move of the anchor when it leaves, which lies on the far side of $\gamma(P)$, and a non-member's over the move when it joins, which lies on its own side. Take $k=1$, items $(q,v)=(1,-1)$, $(0.4,1)$, $(-0.5,2)$, agents at $-1$, $1$, $1$, $1.5$, the mean anchor and $c=1$. The pool $\{-1,1,1\}$ has anchor $1/3$ and selects the second item; removing the agent at $-1$ moves the anchor to $1$ and the selection to the third item, a benefit of $1.9$; removing an agent at $1$ moves it to $0$ and the selection to the first item, a benefit of $1.4$; the agent at $1.5$ joining moves it to $0.625$ and changes nothing. The pool is an equilibrium in which agents at distance $2/3$ rate and an agent at distance $7/6$ on the same side does not.

\begin{proposition}[Turnout under the median]
\label{prop:turnout-median}
Let $f$ be median-anchored, $P$ a turnout equilibrium with $|P|$ even and anchor $\gamma$, and $u_-<\gamma<u_+$ its two middle members. Then every agent with $u_i\ge u_++c/\big(W(u_+)-W(\gamma)\big)$ and every agent with $u_i\le u_--c/\big(W(\gamma)-W(u_-)\big)$ is in $P$, with $c/0=\infty$.
\end{proposition}

\begin{proof}
Let $i\notin P$ with $u_i>u_+$. The pool $P\cup\{i\}$ has odd size and its median is $u_+$, so by \cref{lem:sweep} the benefit of $i$ is $\int_{(\gamma,u_+]}(u_i-s)\,dW(s)\ge(u_i-u_+)\big(W(u_+)-W(\gamma)\big)$. In equilibrium this is below $c$, so $u_i<u_++c/(W(u_+)-W(\gamma))$. The other side is the mirror image.
\end{proof}

\begin{proposition}[Turnout under the mean]
\label{prop:turnout-mean}
Let $f$ be mean-anchored, $P$ a turnout equilibrium with $N=|P|\ge2$ and anchor $\gamma$, $u_+$ the smallest member above $\gamma$, and $x_+=u_+-\gamma$. Then
\[
x_+\Big[W(\gamma)-W\Big(\gamma-\frac{x_+}{N-1}\Big)\Big]\ \ge\ \Big(1-\frac1N\Big)c ,
\]
so the selection changes at some anchor in $(\gamma-x_+/(N-1),\gamma]$. The mirror inequality holds for the largest member below $\gamma$.
\end{proposition}

\begin{proof}
Removing $u_+$ lowers the mean by $\ell=x_+/(N-1)$. By \cref{lem:sweep} its benefit is $\int_{(\gamma-\ell,\gamma]}(u_+-s)\,dW(s)\le(x_++\ell)\big(W(\gamma)-W(\gamma-\ell)\big)$, and $x_++\ell=x_+N/(N-1)$. In equilibrium the benefit is at least $c$.
\end{proof}

A turnout equilibrium need not exist. Take $k=1$, items $(0,0)$, $(2,1)$, $(0,2)$, whose selection changes at anchors $-2$ and $2$, agents at $-5$, $5.5$ and $6$, and $c=1$. Under the mean, each of the seven pools has a profitable deviation: from $\{-5\}$ the agent at $6$ joins (the anchor moves from $-5$ to $0.5$, benefit $8$); from $\{5.5\}$ or $\{6\}$ the agent at $-5$ joins (benefit $7$); from $\{-5,5.5\}$ the agent at $6$ joins and from $\{-5,6\}$ the agent at $5.5$ joins (benefits $4$ and $3.5$); from $\{5.5,6\}$ either member leaves, since its removal changes nothing; from $\{-5,5.5,6\}$ the agent at $-5$ leaves, since its removal moves the anchor from $13/6$ to $5.75$ and changes nothing. Under the midpoint median the two-member pools have the same anchors, the three-member pool has anchor $5.5$, and the same deviations apply. The agents at $5.5$ and $6$ make each other dispensable.

\paragraph{Beyond fixed costs.}
The protection of \cref{thm:median-sp} also ends where participation costs can themselves be manipulated. Mobilizing one tail can move the median away from the population's. An interested party can shift the anchor by manipulating the costs of different agents to change who finds it worth rating.

\section{Experimental Details}
\label{app:experiments}

\subsection{Data-generating process}
\label{app:experiments:dgp}

All experiments instantiate the LFUM (\cref{def:lfum}). The default DGP draws agent types $u_i \iid \mathcal{N}(\mu_u, 1)$ (with $\mu_u = 0$ unless varied) and item parameters $(q_j, v_j) \iid (\mathcal{N}(0,1), \mathcal{N}(0,1))$ independently. Continuous ratings are generated as $r_{ij} = q_j + u_i v_j + \varepsilon_{ij}$ with $\varepsilon_{ij} \sim \mathcal{N}(0, \Delta)$ and $\Delta = 0.25$ (standard deviation $0.5$); the theory treats the noise through the report kernel of \cref{app:noise}. The default sample sizes are $n = 101$ agents (odd, so the median results apply) and $m = 100$ items. Every experiment refers to this default and describes only the parameters that differ.

In the strategic experiments the reporting process deviates from truth in a controlled way: in spoofing experiments, an agent of type $u_i$ reports the ratings of some other type $u_i' \neq u_i$ (\cref{def:spoof}), and in participation experiments agents choose whether to report at all.

\subsection{Mechanisms and oracles}
\label{app:experiments:mechanisms}

We fit BMF with a \texttt{PyTorch} \citep{paszkePyTorchImperativeStyle2019} implementation that makes it straightforward to swap regularizers and explicit gauge constraints. The factors are initialized Xavier-uniform and the qualities and intercepts at zero, and the model is trained full-batch with Adam \citep{kingmaAdamMethodStochastic2017} at learning rate $0.05$ for at most $500$ epochs, stopping when the training loss improves by less than $10^{-5}$ for $10$ epochs; the objective is mean squared error with $L_2$ regularization weight $0.01$ unless stated. The \emph{re-anchored variants} apply the ex-post reparameterization of \cref{thm:meta} to the fitted parameters, moving the anchor to the mean or the median of the fitted types; the \emph{constrained variants} impose it during fitting instead: after $100$ warm-up epochs, every $10$ epochs and at the end, a gauge shift \eqref{eq:reparam} moves the mean or the median of the fitted types to $0$.

Outcomes are compared against three oracles with access to ground truth, one per objective of \cref{def:goals}: the \emph{quality oracle} selects the top items by true quality $q_j$; the \emph{average-utility oracle} by average utility $q_j + \bar u v_j$; and the \emph{median-utility oracle} by the median agent's utility $q_j + \tilde u v_j$, which for odd $n$ selects the Condorcet-consistent set. The quality oracle is unachievable from the ratings (\cref{cor:attainable}); the other two are the targets of the mean- and median-anchored mechanisms. The metrics below are normalized against the oracles.

\subsection{Estimating the realized anchor}
\label{app:experiments:anchor-estimation}

By \cref{prop:zerorisk} a zero-risk fit has $\hat q=q+\gamma v$ and $\hat u=c\,(u-\gamma)$; with access to the true simulation parameters we read the realized anchor $\gamma$ off either, in two ways: the \emph{item-based estimator} fits the regression $\hat{q}_j = \beta_0 + \beta_1 v_j + \epsilon_j$ and takes $\hat{\gamma}_{\text{item}} = \hat{\beta}_1$, capturing the covariation between fitted quality and item leaning; the \emph{user-based estimator} fits $\hat{u}_i = \beta_0 + \beta_1 u'_i + \epsilon_i$ on the \emph{reported} types $u'_i$ (equal to the true ones under truthful reporting) and takes $\hat{\gamma}_{\text{user}} = -\hat{\beta}_0/\hat\beta_1$, measuring the recentering of the fitted types. Regressing on the reports rather than the truth matters in the spoofing experiments, where the fit can only recenter what was reported. Under correct specification, the two agree, and we use them to track how far a manipulation has moved a mechanism's implicit anchor.

\subsection{Evaluation metrics}
\label{app:experiments:metrics}

For a mechanism $f$, let $S(f)$ be the top-$k$ items by its scores; we use $k=10$. Each objective of \cref{def:goals} has a metric, normalized against its oracle where applicable:
\begin{description}
\item[Objective Quality gap.] $\mathrm{OQ}_{\text{gap}}(f) = \big(\mathrm{OQ}(f^*_q) - \mathrm{OQ}(f)\big)/\mathrm{OQ}(f^*_q)$ with $\mathrm{OQ}(f) = \sum_{j \in S(f)} q_j$ and $f^*_q$ the quality oracle.
\item[Social Welfare gap.] $\mathrm{SW}_{\text{gap}}(f) = 1 - \mathrm{SW}(f)/\mathrm{SW}(f^*_{\text{avg}})$, with $\mathrm{SW}(f) = \sum_{i}\sum_{j \in S(f)} U(u_i,j)$ and $f^*_{\text{avg}}$ the average-utility oracle. The price of strategyproofness of \cref{app:misreport:posp} is the per-agent difference $\big(\mathrm{SW}(S(\bar u)) - \mathrm{SW}(S(\tilde u))\big)/n$, so it shares utility units with the single-spoofer manipulability in \cref{fig:trilemma}.
\item[Condorcet Compliance.] The fraction of selected--unselected pairs where a weak majority prefers the selected item,
  \[
  \mathrm{CC}(f) = \frac{1}{k(m-k)}
                  \sum_{j \in S(f)} \sum_{j' \notin S(f)}
                  \mathbf{1}\!\left[\,\big|\{i : U(u_i, j) \geq U(u_i, j')\}\big| > \tfrac{n}{2}\right],
  \]
with $\mathrm{CC}=1$ attained by the median-utility oracle for odd $n$.
\end{description}
Unless stated, metrics are means over $10$ replications with $\pm1$ standard-error bands.

\subsection{Experiment setups}
\label{app:experiments:setups}

\paragraph{E1: Ideological extremization (\cref{fig:extremization}).}
Starting from the default DGP with a symmetric population ($\mu_u = 0$, so the truthful mean and median nearly coincide and manipulation is the only mover of the anchor), a fixed coalition, the top half of the agents with positive type (about the top quartile), spoofs outward: each member reports as if at $u_i + w$, for $w\in\{0,0.5,\dots,3\}$. We fit the mean- and median-constrained factorizations and $L_2$-regularized BMF, with $L_2$ weights $0.01$ and $0.1$ pooled and $25$ replications for each, and record the three gaps; the bands in \cref{fig:extremization} are $95\%$ confidence intervals. The prediction of \cref{thm:mean-manipulable,thm:median-gsp}: the mean-constrained fit's anchor moves with the coalition's offset and its objectives degrade; BMF's anchor, a shrunk multiple of the reported mean \citep{paper1}, moves less; the median-constrained fit is unchanged.

\paragraph{E2: The price of strategyproofness (\cref{fig:trilemma}).}
Types are drawn from Gamma distributions with median $1$ and (shape, scale) equal to $(10,0.1)$, $(4,0.27)$, $(2,0.6)$, $(1,1.44)$, $(0.5,4.4)$, $(0.4,6.89)$ and $(0.3,13.67)$, which sweep the mean--median gap $\bar u-\tilde u$ from $0.03$ to $3.1$ with the median fixed. PoSP and the single-agent manipulability (the largest benefit one spoofed report can achieve) are computed exactly on the anchored selections $S(\gamma)$ and reported per agent; the open markers in \cref{fig:trilemma} report the same welfare difference for the fitted mean- and median-constrained factorizations. All of them use the same $70$ populations ($7$ skews, $10$ replications), shared across the constraint arms. The predictions: PoSP grows with the gap; the median's manipulability is zero (\cref{thm:median-gsp}) and the mean's is positive (\cref{thm:mean-manipulable}).

\begin{figure}[t]
\centering
\includegraphics{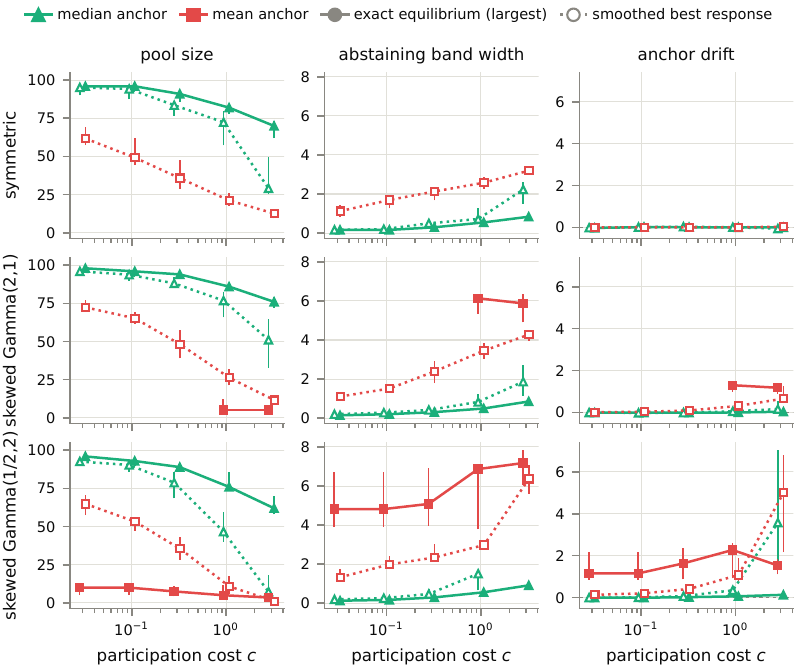}
\caption{Turnout equilibria at $n=101$ against the cost $c$, for three populations (rows): pool size, width $d_-+d_+$ of the abstaining band, and drift of the pool's anchor from the population's. Filled markers are the largest exact tail equilibrium of each instance; hollow markers are the smoothed best response at its last converged temperature, started from full participation. Bars are interquartile ranges over instances. A tail equilibrium exists in 2 of the 20 instances under the mean anchor in the symmetric population, 4 to 7 and 6 to 10 in the two skewed ones, and 6 to 20 under the median anchor; filled markers are shown only where at least 5 instances have one.}
\label{fig:turnout}
\end{figure}

\paragraph{E3: Turnout equilibria (\cref{fig:turnout}).}
Ratings are exact and the anchor is computed from the pool directly, with the conventions of \cref{app:turnout}: a sole rater stays, the median of an even pool is the midpoint of its two middle types, and ties are broken by item index. We take $n=101$, $m=100$, $k=10$ and the default item parameters, and three populations with median $0$: the standard normal, and Gamma distributions of shape $2$ and scale $1$ and of shape $1/2$ and scale $2$, shifted to median $0$, both with variance $2$ and the heavier tail on the right (mean minus median $0.32$ and $0.55$). Each population has $20$ instances, and the costs are $c\in\{0.03,0.1,0.3,1,3\}$. Simultaneous best response from full participation does not find equilibria: it converges in $2\%$ of runs under the mean and $0.3\%$ under the median, mostly alternating between full and empty turnout. We therefore enumerate the pools that are tail sets relative to their own anchor, including those with a member at the anchor, test each with \cref{prop:turnout-check}, and search locally for equilibria that are not tail sets.

Pools of a single rater, which the sole-rater convention makes equilibria whenever no one else gains by joining, occur only in the skewed populations and are excluded from the counts below and from \cref{fig:turnout}. Under the median a tail equilibrium exists in 6 to 9 of 20 instances at $c=0.03$ and in 19 or 20 at $c=3$. The largest such equilibrium in each instance has a median pool of $96$ to $98$ raters at $c=0.03$ and $62$ to $76$ at $c=3$, its abstaining band around the anchor widens from about $0.15$ to about $0.9$, and its anchor stays within $0.13$ of the population median. Under the mean a tail equilibrium exists in 2 of 20 symmetric instances and in 4 to 10 of 20 skewed ones. Its pool is a few raters from the tails, with a median of $4$ to $17$ and roughly independent of $c$, and in the skewed populations its anchor sits $1.2$ to $2.3$ into the heavier tail. For comparison, \cref{fig:turnout} also shows a smoothed best response, in which each agent rates with probability $\sigma\big((\mathbb E[B_i]-c)/\tau\big)$, $\sigma$ the logistic function, and the temperature $\tau$ is lowered from $4c$ to $0.01c$. It converges at high temperature and, as $\tau$ falls, either reaches a pure equilibrium, almost always a tail equilibrium, or stops converging. \Cref{prop:turnout-median,prop:turnout-mean} hold at all $1{,}451$ equilibria found, and the boundary test agrees with the definition on every pool checked, about $1.3$ million.

\paragraph{E4: Constrained anchoring (\cref{fig:anchoring}).}
On the populations of E2, with draws shared across arms, we fit the mean- and median-constrained factorizations and, as the third arm, re-anchor an unconstrained fit ex post at the neutral type, using the true parameters to locate it (\cref{prop:zerorisk}); ratings carry the default noise, so no arm attains zero risk. All three metrics are reported as gaps, so zero means the objective is attained. The prediction of \cref{prop:dictionary,thm:meta}: each variant attains its own objective up to the noise, at every skew, while the neutral target is met only with the oracle.

\subsection{Spoofing on binary and coded reports}
\label{app:experiments:discrete}

We repeat the experiment of \cref{fig:extremization} with reports that are categorical. The setup is the same: $n=101$ raters, $m=100$ items, noise of standard deviation $0.5$, and the top half of the positive types spoofing outward by $w=3$, with $25$ replications paired across arms. The reports are continuous, binary (a coin whose probability is logistic in the noisy utility), or three-level (the noisy utility cut at two thresholds that give shares of about $33\%$, $2\%$ and $65\%$ for the three levels, close to those of Community Notes). Each is a monotone report kernel (\cref{def:kernel}). We fit them with the deployed estimator, which is squared loss with penalties $0.03$ on the factors and $0.15$ on the intercepts as in the open-source scorer, and with a fit matched to the report model (\cref{prop:minrisk}), log loss for the coin and an ordered probit for the code. \Cref{tab:discrete} reports how far the anchor moves between $w=0$ and $w=3$.

\begin{table}[ht]
\centering
\caption{Movement of the anchor under a coalition spoofing outward by $w=3$, by type of report; positive values are toward the coalition. The coalition is the top half of the positive types, about $25$ of $101$ raters. Standard errors are at most $0.02$.}
\label{tab:discrete}
\begin{tabular}{@{}lcccc@{}}
\toprule
 & \multicolumn{2}{c}{Mean anchor, deployed fit} & \multicolumn{2}{c}{Median anchor} \\
\cmidrule(lr){2-3}\cmidrule(lr){4-5}
Reports & coalition & one rater & deployed fit & matched fit \\
\midrule
Continuous & $0.83$ & $0.033$ & $0.004$ & same fit \\
Binary & $0.25$ & $0.004$ & $-0.04$ & $-0.05$ \\
Three-level & $0.13$ & $0.000$ & $-0.11$ & $-0.002$ (penalty $0.01$); $-0.05$ (deployed) \\
\bottomrule
\end{tabular}
\end{table}

A single rater's exaggeration does not move the mean anchor on coded reports, because its reports already sit at the top or the bottom code. A coalition still moves it, and its effect grows faster than linearly with its size: on the three-level code it is $0.03$ at $13$ spoofers and $0.13$ at $25$, about a sixth of the effect on continuous reports. The median-constrained anchor is never pulled toward the coalition, at any coalition size. The unconstrained deployed fit moves most on coded reports, by $0.24$ against $0.06$ on continuous ones.

\paragraph{Drift of the median anchor under the deployed fit.} On categorical reports the median-constrained anchor moves away from the coalition by $0.04$ to $0.11$. This drift comes from the link. The deployed estimator fits the linear family with the identity link, and on reports whose mean function $\phi$ is not affine it projects the expected reports $M(E)$ onto a family that does not contain them. Under a coalition $K$ shifting its types by $\delta>0$ the column means move by $\Delta_j=\frac1n\sum_{i\in K}\big[\phi(q_j+(u_i+\delta)v_j)-\phi(q_j+u_iv_j)\big]$, which has the sign of $v_j$ on every item but saturates where $|v_j|$ is large, whereas for the identity link it is the shift $(|K|\delta/n)\,v_j$, which the median constraint removes exactly. A population computation with no sampling and no penalty reproduces the drift ($-0.13$ on the three-level code). The matched ordered-probit fit removes it at a light penalty, and at the deployed penalty $-0.05$ remains.

\paragraph{Selection quality at the Community Notes shares.} At these shares the reports carry little information about the order of the items, since $65\%$ of truthful reports are the top code. The top-$10$ welfare gap is then $0.19$ already at $w=0$ and about $0.28$ for every anchor at $w=3$. The gap therefore does not distinguish the anchors, although the anchors themselves move as in \cref{tab:discrete}. With cuts at the terciles the ordering of \cref{fig:extremization} returns, with gaps of $0.11$ under the median, $0.16$ under the mean and $0.17$ for the unconstrained fit.

\subsection{Evidence from Community Notes data}
\label{app:cn}

\Cref{thm:participation-incentive} predicts that raters farther from the anchor gain more from rating. We test the implication that they rate more on the public Community Notes data (snapshot of 23 September 2026, ratings of notes created since 14 April 2025). Partisan rating on the platform is documented \citep{allenBirdsFeatherDont2022,prollochsCommunityBasedFactChecking2022}; the test here is of the gradient in distance from the anchor. We fit the scorer's one-factor model (helpful $=1$, somewhat helpful $=0.5$, not helpful $=0$, with its $L_2$ weights) to the ratings of one six-month window, 26 September 2025 to 25 March 2026, and count each rater's ratings in the next six months. Regularization shrinks the factors of light raters toward zero, and that alone makes activity rise with distance from the center: with the factor and the activity taken from the same window, the Spearman correlation between them is $0.43$. We remove this confound by re-estimating each rater's factor from exactly $K$ random ratings of the first window, with the note parameters fitted on the other half of the raters; on synthetic data in which activity does not depend on type, this estimator shows no gradient.

\begin{table}[ht]
\centering
\caption{Rating activity in the later window against distance from the median factor, per side of the median: Spearman correlation and the ratio of mean activity between the top and bottom quintiles of distance, with 95\% bootstrap intervals. Global: all ratings, $K=20$, $266{,}793$ raters. US politics: notes matched by a keyword list, a topic-specific factor with its own median, topic ratings only, $K=10$, $70{,}064$ raters.}
\label{tab:cn}
\begin{tabular}{@{}llll@{}}
\toprule
Sample & Side & Spearman $\rho$ & Top/bottom quintile \\
\midrule
Global & left & $0.062$ $[0.057,0.068]$ & $1.26\times$ $[1.22,1.33]$ \\
Global & right & $0.085$ $[0.081,0.090]$ & $1.53\times$ $[1.47,1.58]$ \\
US politics & Democrat-leaning & $0.053$ $[0.043,0.063]$ & $1.44\times$ $[1.32,1.56]$ \\
US politics & Republican-leaning & $0.070$ $[0.061,0.079]$ & $1.51\times$ $[1.42,1.58]$ \\
\bottomrule
\end{tabular}
\end{table}

\begin{figure}[ht]
\centering
\includegraphics{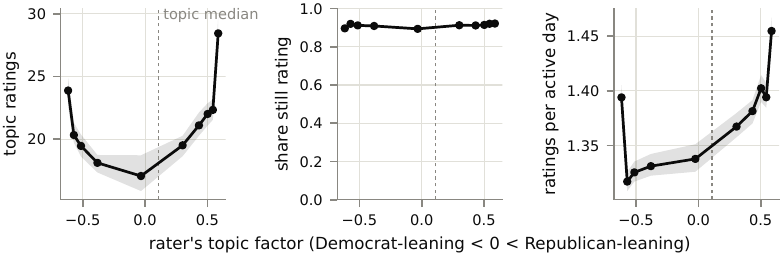}
\caption{Community Notes, US-politics notes: activity in the later window against the rater's topic factor (fixed $K=10$, cross-fitted; $70{,}064$ raters; ten quantile bins with 95\% confidence intervals). Left: mean number of topic ratings; middle: probability of rating the topic at all; right: ratings per active day. The dashed line is the topic median.}
\label{fig:cn}
\end{figure}

Activity rises with distance from the median on both sides (\cref{tab:cn,fig:cn}), more steeply on the right-leaning side. The gradient is in how much raters rate: the probability of rating at all in the later window hardly varies with distance ($\rho\le0.015$). It survives stratifying by enrollment state and by the information in each rater's sampled notes. Two caveats limit the reading. The data are observational, so the gradient is consistent with the participation incentive without establishing it. And a rater who reports as a more extreme type (\cref{sec:misreport}) produces the same pattern in the fitted factors, since only reported types are observed.

\subsection{Re-anchoring on Community Notes data}
\label{app:cn-reanchor}

We replicate the deployed core scorer on the public data and move its anchor. The data are the snapshot of 23 September 2026, with $64.5$M ratings of notes created since April 2025 by raters in the core modeling groups. The replica follows the open-source scorer: two rounds of biased matrix factorization with the scorer's loss and regularization, separated by its rater-helpfulness filter; notes scored against the frozen rater parameters; and the scorer's status rules. A note is rated helpful if $\hat q_j\ge0.40$ and $|\hat v_j|<0.5$. Against the deployed core status of $716{,}857$ notes, $79\%$ of the notes the replica rates helpful are helpful in the deployed core (Cohen's $\kappa=0.57$), and the deployed decision boundary in the replica's coordinates is $\hat q_j-0.04\,\hat v_j\ge\theta$. The deployed anchor is therefore within $0.04$ of the replica's.

\paragraph{Moving the anchor.} We rank by $\hat q_j+a(\hat u)\,\hat v_j$ (\cref{thm:meta}) and treat the notes proposed for one post as one instance. At the median of the fitted rater factors ($a=-0.060$) the shown note changes on $5{,}951$ of the $35{,}917$ posts with a shown note ($16.6\%$), and at the mean ($a=-0.020$) on $1{,}864$ ($5.2\%$). Most changes are notes that cross the threshold. Among the $3{,}762$ posts with several helpful candidates, a reordering of competing notes changes the shown note on $99$ ($2.6\%$). The changes go in one direction. The re-anchored score is $\hat q_j+a\,\hat v_j$, and $99.8\%$ of the notes that gain helpful status have $\hat v_j$ on the side toward which the anchor moved. On posts about US politics the shown note changes on $25\%$ of posts.

\paragraph{Robustness.} Refitting the notes at the new anchor changes $17.2\%$ of posts, and imposing the median during the fit changes $7{,}504$ ($20.9\%$). With the threshold calibrated to the deployed share of helpful notes the figure is $14.3\%$. The estimate of the median depends on who counts as the median rater. Regularization shrinks light raters toward the default anchor and heavy raters lean right; as a result the per-rater median lies left of the default and the rating-weighted median right of it ($a=+0.051$, $4{,}690$ posts). Under the anchor-invariant penalty of \cref{app:fitting:invariant} the move between anchors is exact on these data (largest change in a prediction $5\times10^{-14}$). That fit has no default anchor to compare with. Its median and mean are $0.014$ apart, and moving from one to the other changes the shown note on $1{,}574$ of $36{,}105$ posts ($4.4\%$), against $11.3\%$ in the deployed fit, where the two are $0.040$ apart.

\paragraph{The core and the final status.} The deployed system applies further scorers and rules after the core. We took the public status history of 5 November 2026 and the $716{,}857$ notes created before 1 September 2026 that appear both there and in the replica's snapshot. The core status and the final status agree on $96.9\%$ of these notes (Cohen's $\kappa=0.83$). Of the notes the core rates helpful, $98.3\%$ keep that status; the $1{,}129$ that lose it are revoked by stability and override rules, and none by a later scorer. The later stages mostly add notes, about a quarter of the final helpful ones, most of them through a scorer of a different form. When the core shows a note on a post, the final status shows the same note on $97.9\%$ of those posts.

These comparisons are static. The ratings were given under the deployed anchor, the data carry no true quality or type, and we inject no spoofers. Whether the full system with its safeguards can be manipulated is the question of \citet{selvamGamingConsensusCoordinated2026}.

\end{document}